\documentclass[ reprint, aip, amsmath,amssymb]{revtex4-1}

\usepackage{graphicx}
\usepackage{color}
\usepackage[usenames,dvipsnames]{xcolor}
\usepackage[colorlinks=true,allcolors=blue]{hyperref}
\usepackage{amsmath}
\usepackage{amsfonts}
\usepackage{amssymb}
\usepackage{varioref}
\usepackage{float}
\usepackage{dcolumn}   
\usepackage{subfigure}
\usepackage{bm}
\usepackage{multirow}
\usepackage[normalem]{ulem}
\usepackage{epstopdf}
\usepackage{tabularx}
\usepackage[utf8]{inputenc}
\usepackage[T1]{fontenc}
\usepackage{mathptmx}
\usepackage{etoolbox}

\begin{document}

\title[]{Complex asymmetric oscillations in an active filament induced by curvature-dependent stiffness}
\author{Shalabh K. Anand}
\email{shalabh.anand@uibk.ac.at}
\affiliation{Institut f\"ur Theoretische Physik, Universit\"at Innsbruck, Technikerstrasse 21A, A-6020, Innsbruck, Austria}
\author{Sunil P. Singh}
\email{spsingh@iiserb.ac.in}
\affiliation{Department of Physics, IISER Bhopal, Bhopal, Madhya Pradesh 462 066, India}

\begin{abstract}
Life at the microscale often involves beating, swirling, and waving motions driven by filamentous protrusions such as cilia and flagella, whose asymmetric oscillations are key to their propulsion. However, existing models typically reproduce asymmetric beating phenomenologically rather than allowing it to emerge naturally from filament mechanics. We present a minimal two-dimensional active filament model with curvature-dependent rigidity and follower forces that generates spontaneous asymmetric beating. The curvature-dependent stiffness introduces an intrinsic structural asymmetry, leading to biased waveforms and directional oscillatory dynamics. We show that the stiffness imbalance in the filament induces asymmetric residence times on both sides of the stroke, thereby introducing multiple higher harmonics. Our results identify curvature-dependent rigidity as a minimal physical mechanism for spontaneous left-right symmetry breaking in active filaments, providing a generic route to mimic asymmetric beating and establishing a basic framework for understanding ciliary dynamics and metachronal synchronization.
\end{abstract}
\maketitle



\section{Introduction}
Active matter encompasses systems of self-driven particles that operate far from thermal equilibrium and convert internally supplied energy into mechanical work~\cite{Bechinger2016,Jlicher2007,Ramaswamy2010,Marchetti2013,Cates2012}. Examples span a wide range of living systems~\cite{}, from cytoskeletal networks to motile microorganisms~\cite{Winkler2020,Cammann2025,Poon2025,Sanchez2011}, and have inspired cross-disciplinary efforts to engineer synthetic analogs. These engineered systems are used both to investigate fundamental nonequilibrium physics~\cite{anand2024active} and to develop applications in biology~\cite{Needleman2017,Lipowsky2005,Ghosh2020,Barrett2025}, statistical physics~\cite{Cates2012}, and robotics~\cite{KeiCheang2014,Wang2012,Erkoc2019}. Within this broad landscape, microswimmers~\cite{Anand2021}, organisms or synthetic particles that swim by generating flows at micrometer scales, occupy a central position.

Locomotion at low Reynolds number is constrained by the time-reversibility of the Stokes equations~\cite{brennen1977fluid,ringers2023novel,bondoc2023methods,lauga2009hydrodynamics,elgeti2010hydrodynamics}. In this regime, reciprocal deformations do not produce net motion (the Scallop theorem), so propulsion requires broken temporal or spatial symmetry in the actuation~\cite{purcell2014life,hickey2023nonreciprocal}. Accordingly, microswimmers rely on nonreciprocal, asymmetric beating patterns to move and steer~\cite{Sanchez2011,Shields2010,Sawamoto2006,Nonaka2002,Fulford1986}. Such asymmetries are a hallmark of nonequilibrium biological dynamics in general, appearing in circadian rhythms~\cite{teplenin2026atypical,savino1989evidence}, calcium signaling~\cite{balaji2017calcium,sneyd2017dynamical}, cell-cycle oscillators~\cite{gonze2013modeling,ananthasubramaniam2014positive}, and crucially in the waveform of the cilia and flagella~\cite{geyer2016independent,eshel1987new,gong2020steering}. The beating of the flagellar and ciliary is the basis for propulsion and navigation in various organisms~\cite{berg2003rotary,boggon2025embodied,wan2024mechanisms,yamada2019mechanisms,Mitchell2007,Wakefield2018}, including the alga {\it Chlamydomonas reinhardtii}~\cite{goldstein2015green,wan2016coordinated}, the bacterium {\it Escherichia coli}, and animal sperm cells.~\cite{saggiorato2017human,geyer2016independent,Veraszt2017,Cavalier-Smith2013,gong2021reconstruction}. The rich emergent behaviors arising from these beats, synchronization, pattern formation, and complex trajectories~\cite{eshel1987new,gong2020steering,geyer2016independent,cammann2025form,poon2025dynamics}, have helped define the frontier of active and living matter research~\cite{Gueron1997,Elgeti2013,Faubel2016,Meunier2016,Brooks2014,Poon2023,yadav2024wave}. Motivated by these observations, numerous synthetic systems have been designed to mimic flagellar dynamics~\cite{moreau2024minimal,tiwari2020periodic,nishiguchi2018flagellar,zheng2023self,xu2024constrained,Dreyfus2005,alvarez2014computational} and filamentous active systems~\cite{Caprini2025spontaneous,anand2024computer} to test hypotheses about their underlying principles.

On the theoretical side, models of semiflexible filaments driven by active forces~\cite{winkler2020physics,eisenstecken2016conformational,kaiser2014unusual,ghosh2014dynamics,Ma2014,ganai2014chromosome,anand2020conformation} have become a powerful framework for studying flagella-like and other filamentous systems~\cite{cammann2025form,heeremans2022chromatographic,biswas2017linking,maurya2025characteristic,vliegenthart2020filamentous,anand2026polymer}. A widely used approach prescribes tangential “follower” forces along a filament~\cite{isele2015self,anand2018structure}, which can reproduce individual oscillations~\cite{anand2019beating,chelakkot2014flagellar,fatehiboroujeni2018nonlinear,philipps2022tangentially,saintillan2018extensile} as well as collective phenomena such as phase locking and metachronal waves~\cite{elgeti2013emergence,chelakkot2021synchronized,kharayat2025kinetically,chakrabarti2019spontaneous}. In many implementations, however, the asymmetry required for sustained propulsion or biased waveform selection is introduced phenomenologically, for example, by imposing spatially varying forcing profiles~\cite{hickey2023nonreciprocal} or asymmetric motor kinetics~\cite{chakrabarti2019spontaneous, pearl2026posture}, rather than emerging from the mechanics of the filament itself.

Recent experimental and theoretical work points to intrinsic structural anisotropies, arising from spatial variations in bending stiffness, internal friction, or motor organization along a filament~\cite{clarke2025structural,han2018spontaneous,clarke2024bifurcations,chakrabarti2019spontaneous,sartori2016dynamic,Ding2014,woodhams2022generation}, as potential sources of spontaneously broken symmetry. These built-in heterogeneities can bias waveform selection, set oscillation handedness, and influence synchronization without the need for externally imposed asymmetry. Yet minimal computational models that systematically incorporate such anisotropies and cleanly isolate their role in generating asymmetric oscillations remain scarce.

This gap motivates a central question: Can a minimal mechanical model of an active filament, endowed only with plausible structural anisotropy, reproduce intrinsically asymmetric oscillations without ad hoc symmetry breaking? Answering this question is essential for connecting theory with experiment and for clarifying how internal architecture governs the dynamics of active filaments. Progress on this front would illuminate a unifying physical mechanism across biological cilia and flagella and guide the design of synthetic microswimmers and robotic actuators that exploit structural anisotropy to achieve robust, controllable motion.

Here, we introduce a minimal two-dimensional filament model with curvature-dependent rigidity and follower forces. We show that curvature-dependent stiffness is sufficient to generate spontaneous asymmetric oscillations. We systematically characterize the resulting asymmetric waveforms, conformations, and dynamical states across a broad range of active force strengths and stiffness-asymmetry parameters.

The manuscript is organized as follows: The details of the simulation methodology are presented in Section~\ref{sec-model}; the simulation results are discussed in the various subsections of Section~\ref{sec-results}. We conclude the findings with outlook and discussion in Section~\ref{sec-summary}.

\begin{figure}
    \centering
    \includegraphics[width=0.7\linewidth]{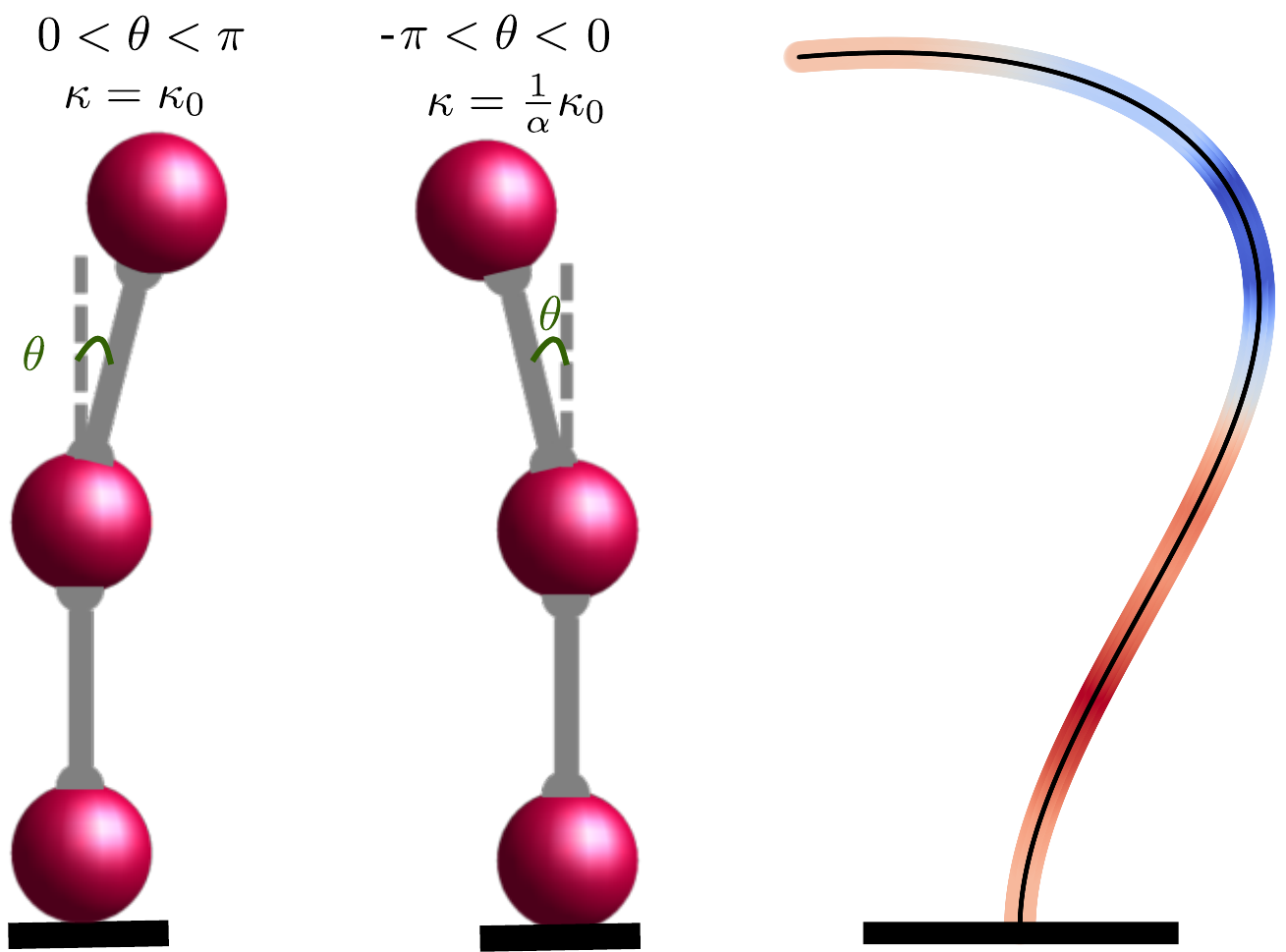}
    \caption{A schematic of an active filament model for the curvature-dependent rigidity. Here, the bending parameter is $\kappa_0$ when $0<\theta<\pi$, and $\kappa_0/\alpha$ for $-\pi<\theta<0$ as shown in figure.  We also show a schematic of the filament with the curvature-dependent asymmetry.}
    \label{fig:model}
\end{figure} 
\section{Model}\label{sec-model}
We consider a filament in two dimensions using the bead-spring model, in which monomers are connected by  springs~\cite{isele2015self,anand2025spiral,chelakkot2014flagellar,anand2026selfalignment}. The positions of the monomers are represented by $\bm{r}_{i}$, where $i$ stands for the monomer index. The interaction energy consists of the total contributions from the spring potential $U_s(r)$, bending potential $U_b$, and Weeks-Chandler-Anderson (WCA) potential $U_{WCA}(r)$, i.e., $U_{t} = U_s + U_b + U_{WCA}$. 

The spring potential for the neighboring monomers is given as,
\begin{equation}
    \centering
    U_{s}(r) = \sum_{i=1}^{N-1} \frac{1}{2}k_{s}\Big(\bm{R}_{i}-\ell_{0}\Big)^{2}.
    \label{Eq:spring_potential}
\end{equation}
Here, $k_{s}$ is the spring constant,  $\bm{R}_{i} = \bm{r}_{i+1}-\bm{r}_{i}$ is the monomer distance between the $i^{th}$ and $(i+1)^{th}$ monomers, and $\ell_{0}$ is the rest length of the spring between two successive monomers $i$ and $i+1$.

We define the signed turning angle $\theta_i$ at internal vertex $i\in{2,\dots,N-1}$ from the two adjacent bonds $\bm{R}_{i-1}$ and $\bm{R}_i$ using the 2D $\mathrm{atan2}$ convention,
\begin{equation}
\theta_i = \mathrm{atan2}\left( \bm{R}_{i-1}\times\bm{R}_i,\bm{R}_{i-1}\cdot\bm{R}_i \right),
\end{equation}
where $\bm{a}\times\bm{b}$ denotes the scalar out-of-plane z-component of the 2D cross product and $\bm{a}\cdot\bm{b}$ the dot product, so that $\theta_i\in(-\pi,\pi]$. The bending energy penalizes deviations of $\theta_i$ from a preferred angle $\theta_0$,
\begin{equation}
U_b = \frac{1}{2}\sum_{i=2}^{N-1} \kappa_i \big(\theta_i-\theta_0\big)^2,
\label{eq:Ub}
\end{equation}
with a curvature-dependent stiffness that breaks mirror symmetry:
\begin{equation}
\kappa_i =
\begin{cases}
\kappa_0, & \theta_i > 0, \\
\kappa_0/\alpha, & \theta_i < 0,
\end{cases}
\qquad \alpha \ge 1.
\label{eq:kappa_piecewise}
\end{equation}
Thus, bending of the filament for $\theta_i<0$ is effectively softer by a factor $\alpha$, introducing an intrinsic structural asymmetry in bending of the filament.


The excluded volume interactions among the non-bonded  monomers of the filament are included by the Weeks-Chandler-Anderson (WCA) potential
\begin{equation}
    \centering
    U_{WCA}(r) = 4 \epsilon \Big[ \Big(\frac{\sigma}{r_{ij}} \Big)^{12} - \Big(\frac{\sigma}{r_{ij}} \Big)^{6} \Big] + \epsilon
\end{equation}
for the inter-monomer distance $\bm{r}_{ij}<2^{1/6}\sigma$ and $U_{WCA}=0$ for $\bm{r}_{ij}>2^{1/6}\sigma$. Here, $\epsilon$ is the interaction strength and $\sigma$ is the diameter of the monomers. We use Brownian dynamics simulations to simulate monomer dynamics in the filament. The equation of motion for the monomers is written as,
\begin{equation}
    \centering
    \gamma \dot{\bm{r}_{i}} = -\sum_{j\neq i}\nabla_{i}U_{ij} + \bm{F}_{i}^{r}(t) + \frac{1}{2} f_{a} (\bm{t}_{i}+\bm{t}_{i+1}).
    \label{Eq:eq_motion}
\end{equation}
Here, $\gamma$ is the substrate friction coefficient, $U_{ij}$ is the sum of all interaction potentials, i.e. $U_{ij} = U_{s}^{ij} + U_{b}^{ij} + U_{WCA}^{ij}$, and $\bm{t}_i$ is the unit bond vector connecting monomers $i$ and $i-1$ as $\bm{t}_i = (\bm{r}_{i-1}-\bm{r}_{i})/(|\bm{r}_{i-1}-\bm{r}_{i}|)$. This fixes the direction of the active forces on the bonds to the local tangent of the filament and distributes them equally among adjacent neighbors. The thermal noise $\bm{F}_{i}^{r}(t)$ is random Gaussian white noise with zero mean and
\begin{align}
\langle F^{\,r}_{i\alpha}(t)\,F^{\,r}_{j\beta}(t')\rangle &= 2D_t\,\delta_{ij}\delta_{\alpha\beta}\,\delta(t-t'), 
\end{align}
where $\alpha,\beta\in\{x,y\}$ and $D_t=\mu k_B T$ is the translational diffusion coefficient, related to  bath temperature $T$ through the Stokes-Einstein relation. Here, $k_B$ represents the Boltzmann constant.

We consider the following boundary conditions at the fixed end of the filament as follows 
(i) Clamped: position and orientation of the first two consecutive monomers are held fixed.
(ii) Pinned: position of the first monomer is held fixed, which allows the rotation of the filament.
The strength of the active force is parameterized by a dimensionless parameter, the P\'eclet number (Pe)
\begin{equation}
\mathrm{Pe} = \frac{f_a \sigma}{k_B T},
\end{equation}
which compares the scale of active force to thermal fluctuations.

Simulation lengths are measured in units of $\sigma$, energy in $k_B T$, and time in $\tau=\sigma^2/D_t$, where $D_t=\mu k_B T$ is the single-monomer diffusion coefficient with mobility $\mu=1/\gamma$. Unless stated otherwise, we use $N=20$, $k_s=1000k_B T/\sigma^2$, $\kappa_0=100k_B T/\sigma$, $\ell_0=\sigma$, and $\epsilon/k_B T=1$. The curvature-contrast parameter spans $\alpha\in[1,10]$. All the simulations are performed in two dimensions by integrating Eq.~\eqref{Eq:eq_motion} via the Euler–Maruyama scheme with time steps $\Delta t \in [10^{-5},10^{-4}]\tau$, chosen to ensure numerical stability. Hydrodynamic interactions are neglected for simplicity. After discarding transients, observables are computed in the steady state and averaged over 20 independent realizations. A schematic of the simulation model and boundary conditions is illustrated in Fig.~\ref{fig:model}.

\section{Results}\label{sec-results}
Compressive tangential active forces drive self-sustained oscillations in elastic filaments\cite{chelakkot2014flagellar}. In a pinned geometry (free to rotate at the base), these forces produce rotational oscillations, whereas in a clamped geometry (base fixed in position and orientation) they generate planar beating, consistent with prior studies~\cite{chelakkot2014flagellar,anand2019beating}. Introducing a curvature-dependent bending modulus fundamentally reshapes these dynamics in both settings by biasing the filament’s response toward bends of one sign or magnitude. Below we focus on the clamped case, where the consequences of such intrinsic asymmetry are especially transparent; the pinned case is discussed briefly at the end.

\subsection{Clamped filament}

\subsubsection{Waveforms \& End Trajectory}
\begin{figure}
    \centering
    \includegraphics[width=\columnwidth]{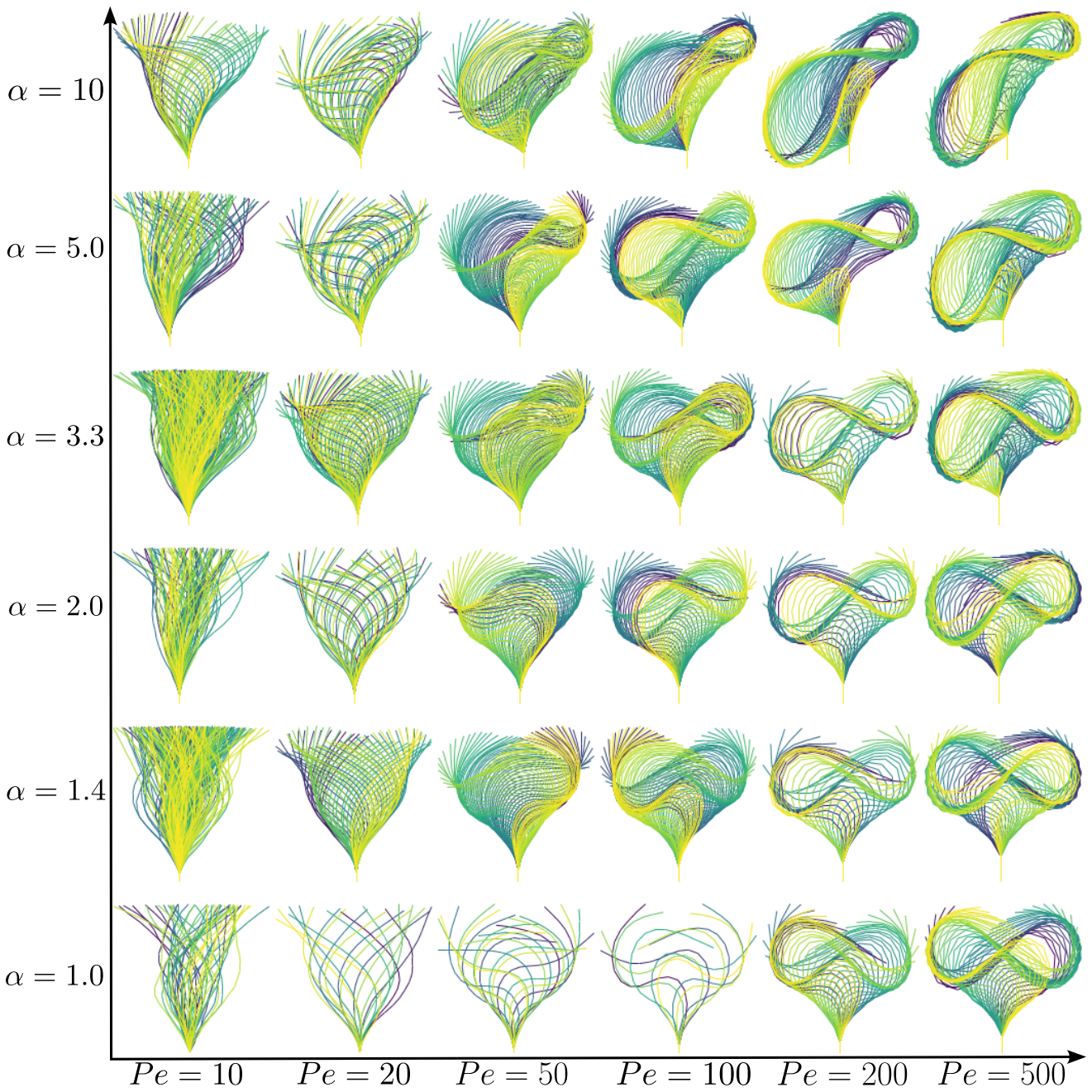} 
    \caption{Snapshot of the phase diagram of waveforms for a clamped filament as a function of the bending-asymmetry parameter $\alpha \in (1,10)$ and the P\'eclet number $Pe \in (10,500)$.}
    \label{fig:waveform_clamped}
\end{figure}

A clamped active filament with curvature-dependent bending stiffness displays a spectrum of beating patterns across the $(\alpha, Pe)$ parameter space, a subset of which is shown in Fig.~\ref{fig:waveform_clamped}. At low $Pe$, the active forcing is insufficient to overcome elastic restoring and viscous damping, and the filament exhibits small fluctuations around its straight equilibrium shape. As $Pe$ increases, the system undergoes a transition to sustained oscillations. For $\alpha=1$, the resulting periodic motion is symmetric: the free end traces a “butterfly"-like pattern centered on the clamped axis, with equal amplitude excursions during the two half-strokes and no net bias in the waveform.

As $\alpha$ is increased above $1$, the curvature-dependent modulus introduces a mechanical bias that progressively breaks the symmetry. The filament now bends more readily in one direction than the other, leading to unequal stroke amplitudes and a systematic tilt in the free-end trajectory. In the strong-asymmetry regime (e.g., $\alpha = 10$), the waveform becomes markedly one-sided: excursions are amplified toward the “softer” side of bending and suppressed on the “stiffer” side. The resulting free-end trace is a tilted, asymmetric beat with a clear directional preference, reflecting both enhanced curvature on one half-cycle and attenuated curvature on the opposite half-cycle.

Taken together, these snapshots of the filaments show that curvature-dependent stiffness not only shifts the onset and character of oscillations with increasing activity, but also provides a minimal, intrinsic mechanism for generating biased, asymmetric waveforms in the clamped geometry.

\begin{figure}
    \centering
    \includegraphics[width=0.49\linewidth]{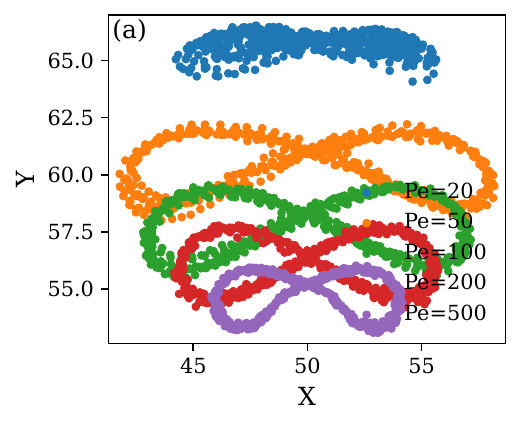}
    \includegraphics[width=0.49\linewidth]{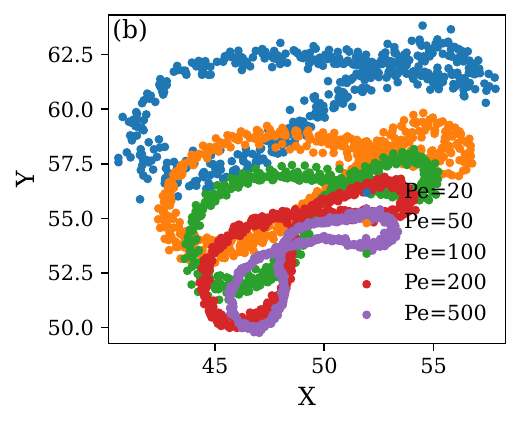} \\
    \includegraphics[width=0.48\linewidth]{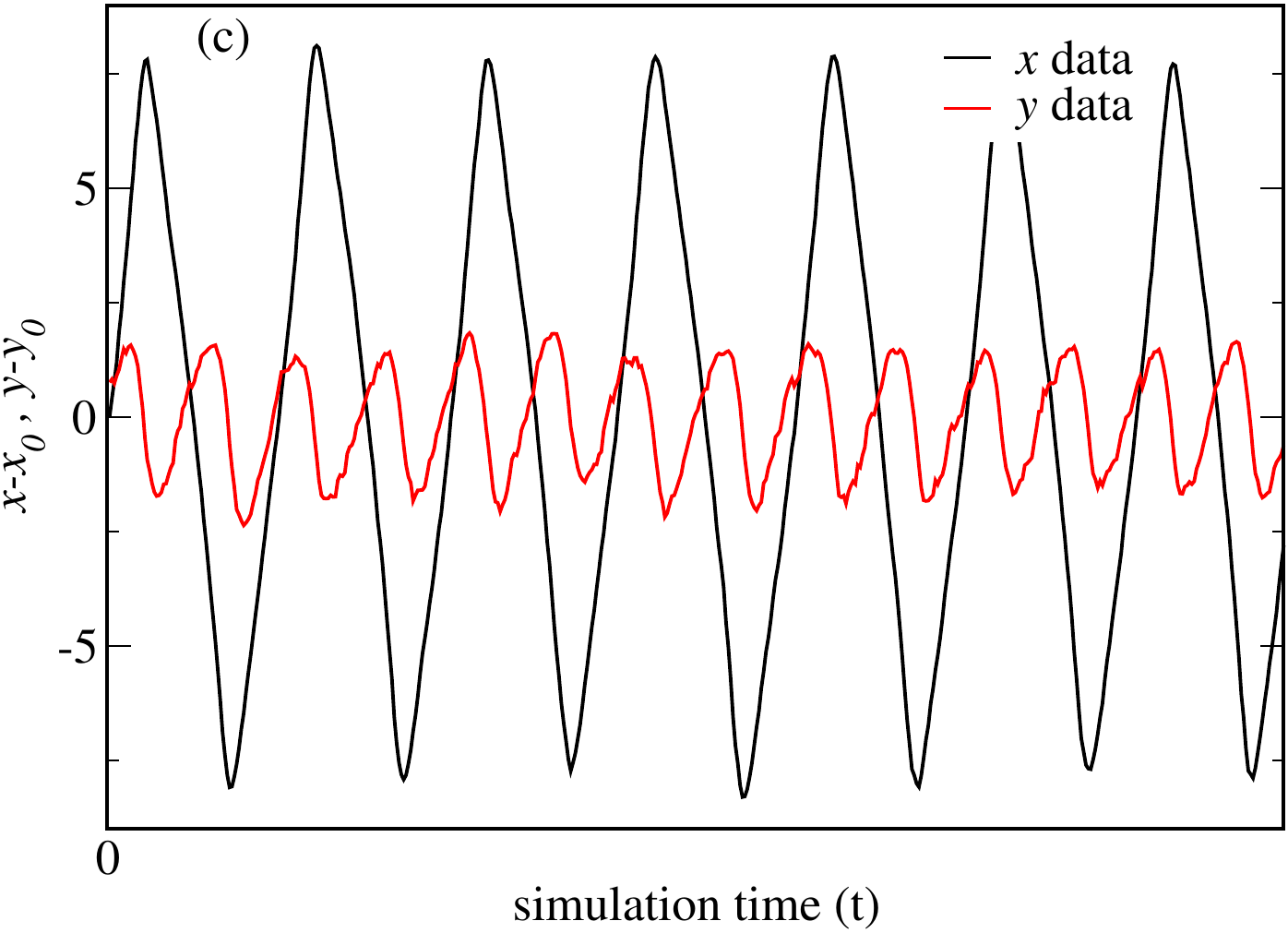}
    \includegraphics[width=0.48\linewidth]{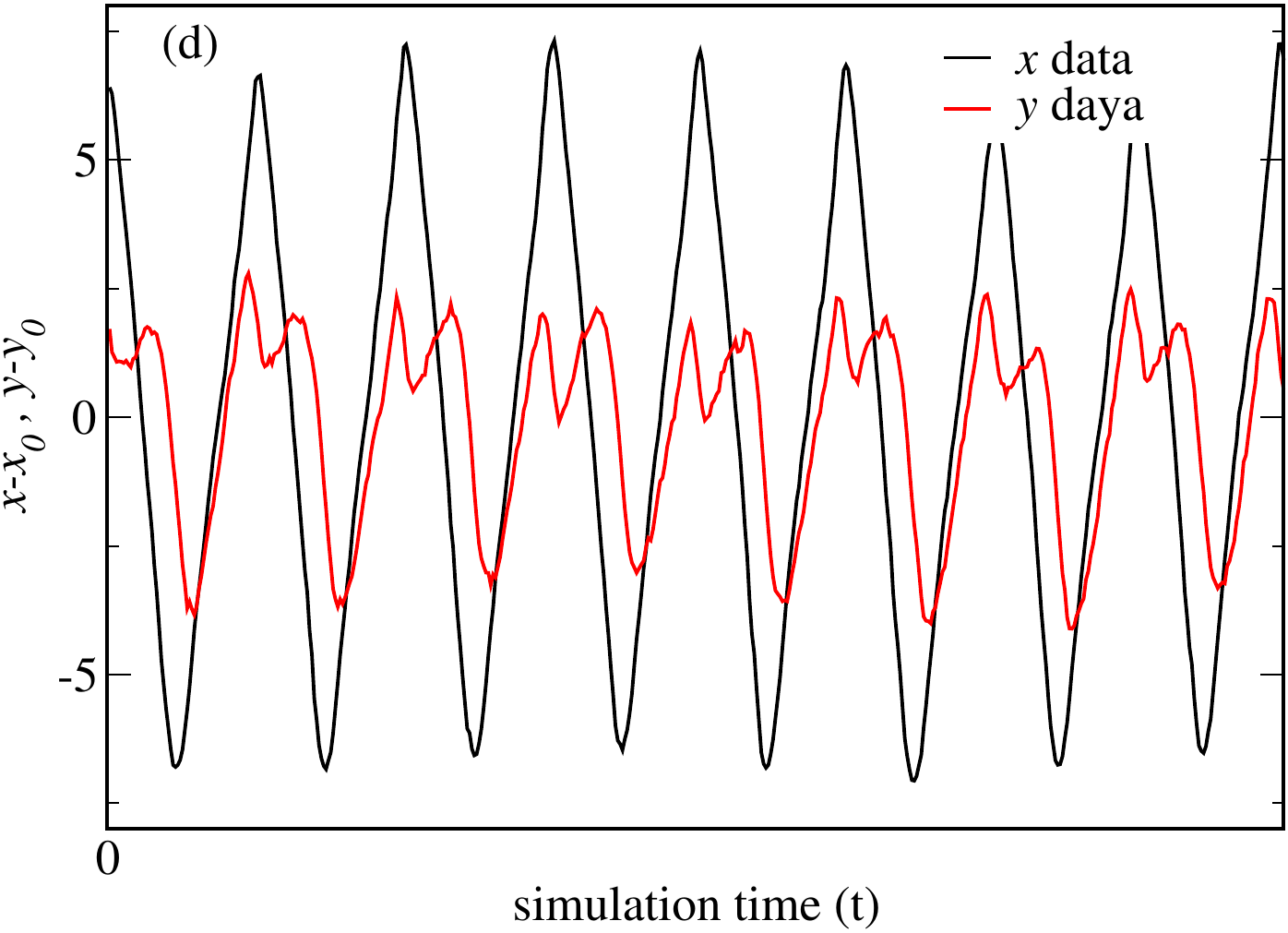}
    \caption{The trajectory of free end monomer in $xy$-plane at  $\kappa_0=100$: (a) symmetric beating  $\alpha=1.0$ and (b) asymmetric beating  $\alpha=10$. Time-series of $x$ and $y$ coordinate of free-end monomer for c) $\alpha=1$ and d) $10$ at $Pe=50$.}
    \label{fig:clamped-trajectory}
\end{figure}

The free-end trajectories shown in ~\autoref{fig:clamped-trajectory}-(a) and (b) offer further insight into the waveform asymmetry. For $\alpha = 1$, the free-end trajectory traces the familiar butterfly-shaped loop, consistent with earlier studies~\cite{chelakkot2014flagellar,anand2019beating}, and exhibits equal-amplitude excursions during the two half-strokes.  The curvature-dependent stiffness ($\alpha > 1$) increases the filament’s susceptibility to bend on one side while resisting curvature on the other. This mechanical bias produces a systematic tilt in the trajectory and a pronounced lobe asymmetry. For $\alpha = 10$ (\autoref{fig:clamped-trajectory}-(b)), the right side lobe is compressed into a much smaller loop, whereas the left lobe is enlarged, indicating unequal stroke amplitudes.

The strength of activity further amplifies these asymmetries. As $Pe$ increases, the tilt angle grows, and the loop becomes progressively distorted, signaling a stronger imbalance between the effective “soft” and “stiff” bending directions. Together, $\alpha$ and $Pe$ act cooperatively: $\alpha$ sets the intrinsic bias in curvature response, while $Pe$ controls how strongly that bias is expressed in the nonlinear oscillatory state. The resulting free-end trajectories therefore provide a compact, quantitative signature of symmetry breaking in the clamped filament’s motion.

Building on the free-end trajectories described above, the emergence of tilted, unequal “butterfly” lobes can be understood through a Lissajous-figure perspective that links shape to the underlying time series of the tip coordinates ($x(t),y(t)$). At fixed activity $Pe$, varying the asymmetry parameter $\alpha$ reshapes the oscillations of $x$ and $y$, which in turn deforms the composite trajectory traced in the $x-y$ plane.

In the clamped filament with curvature-independent stiffness ($\alpha=1$), the dynamics organize around a near $1:2$ frequency relationship between the orthogonal components: $x(t) \approx a \sin(\Omega t)$ and $y(t) \approx b \sin(2\Omega t + \phi)$. Because $y(t)$ oscillates at roughly twice the frequency of $x(t)$, the tip sweeps the phase plane twice per $x$-cycle (\autoref{fig:clamped-trajectory}c), producing the characteristic two-lobed, “butterfly” like loop. Thus, the power spectra of $x(t)$ show a dominant peak at $\Omega$, while $y(t)$ is dominated by $2\Omega$ (with a phase offset $\phi$ setting the lobe orientation).

The curvature-dependent stiffness ($\alpha>1$) biases bending toward one side of the waveform, which effectively rectifies portions of the motion and distorts the $y$-component (\autoref{fig:clamped-trajectory}d for $\alpha=10$). In spectral terms, $y(t)$ acquires additional content at the fundamental and higher harmonics. Empirically, the power spectrum of $y(t)$ shows a new peak at $\Omega$ whose amplitude is smaller than, but comparable to, the original $2\Omega$ peak, together with weaker higher harmonics. A minimal representation is $x(t) \approx a \sin(\Omega t)$, $y(t) \approx b \sin(2\Omega t + \phi) + b_1 \sin(\Omega t + \phi_1) + ...$, where $b_1/b$ grows with $\alpha$ and $Pe$. The added $\Omega$ component and higher harmonics break the half-cycle symmetry: one half-stroke (toward the “soft” bending side) attains larger curvature and displacement, while the opposite half-stroke (toward the “stiff” side) is suppressed. Geometrically, this produces a tilted loop with unequal lobes. The compression of one lobe and the expansion of the other, as shown in \autoref{fig:clamped-trajectory}(b), are consistent with the waveform characteristics identified earlier in the phase diagram.

Increasing $Pe$ amplifies nonlinearities and strengthens the spectral leakage from $2\Omega$ into $\Omega$ and higher harmonics, thereby enhancing the tilt and lobe asymmetry. In short, $\alpha$ sets the intrinsic bias by altering the filament’s mechanical response, while $Pe$ controls how strongly that bias is expressed in the oscillatory state. The Lissajous viewpoint thus provides a concise mechanistic link between curvature-dependent stiffness, spectral content of the tip motion, and the observed deformation of free-end trajectories.

\subsubsection{ Asymmetricity score}
We quantify the geometric asymmetry of the free-end trajectory using principal component analysis (PCA), which provides an orthonormal basis aligned with the principal directions of variation in the planar tip motion~\cite{Jolliffe2006,Werner2014,Stephens2008,Ma2014}. Concretely, we assemble the centered tip positions into a data matrix and project them onto the first two principal components, yielding a two-dimensional representation $\mathbf{q}_i = (u_i,v_i)$ that captures the loop shape and its tilt. In this PCA frame, mirror symmetry corresponds to invariance under reflection about one of the principal axes. We therefore assess asymmetry by reflecting the trajectory about the PC1 or PC2 axis and comparing the original and reflected point sets.

Let $Q={\mathbf{q}_i}$ denote the PCA-transformed trajectory points, and define reflections about the principal axes by
\begin{equation}
R_H(u,v) = (u,-v), \qquad R_V(u,v) = (-u,v).
\end{equation}
For a given reflection $R\in{R_H,R_V}$, we compute a directed nearest-neighbor root-mean-square (RMS) distance between $Q$ and its reflected image $R(Q)$,
\begin{equation}
A_R = \left[ \frac{1}{N} \sum_{i=1}^{N} \min_{j} ,\big| \mathbf{q}_i - R(\mathbf{q}_j) \big|^2 \right]^{1/2},
\end{equation}
which vanishes if and only if the trajectory is perfectly symmetric under $R$. 


\begin{figure}
    \centering
    \includegraphics[width=0.8\columnwidth]{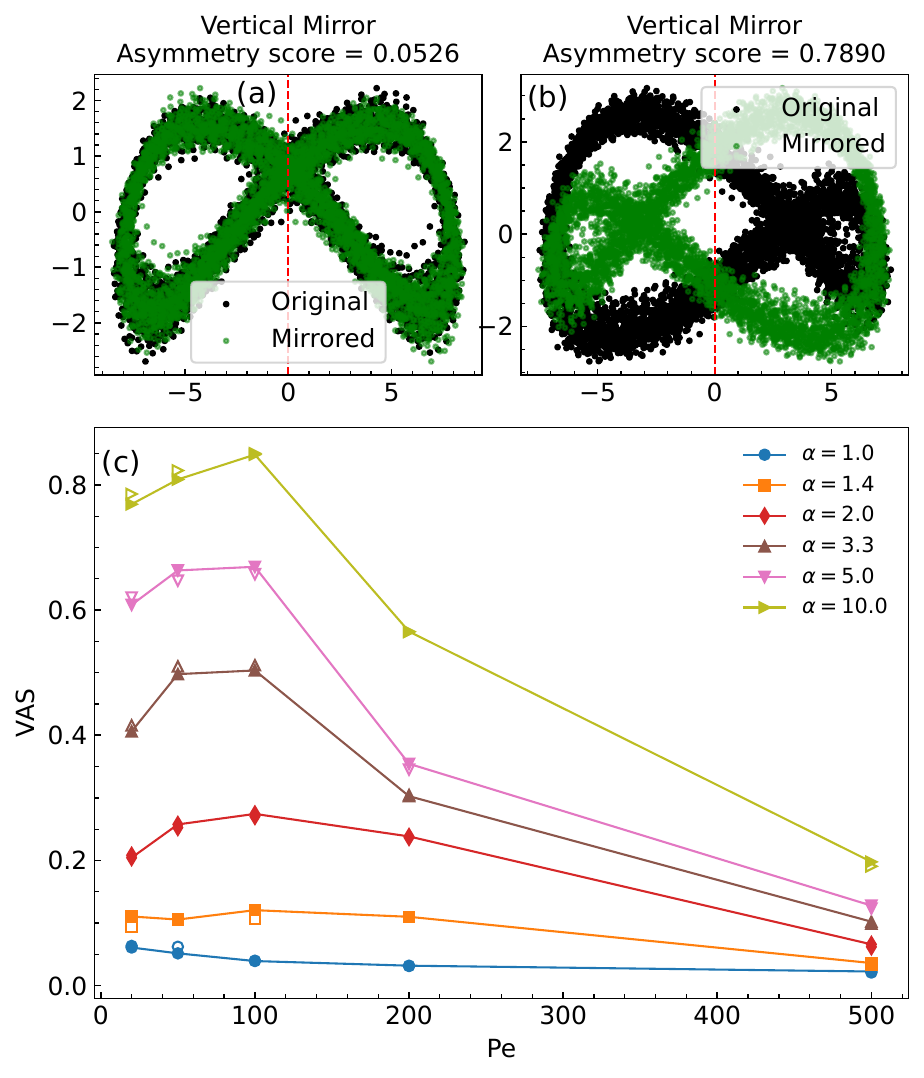}
    \caption{Original and mirrored data for (a) $\alpha=1$ and b) $10$ from the vertical mirror. c) Vertical asymmetry as a function of $\alpha$ for different strengths of active forces. Open symbols in c correspond to the simulations with bending stiffness $\kappa$ defined in Eq.15.}
    \label{fig:mirroring}
\end{figure}

We focus on vertical mirror symmetry because horizontal asymmetry is intrinsically induced by the clamped boundary. To quantify vertical asymmetry, we use the PCA frame introduced above and define the vertical asymmetry score (VAS) as the mean-squared nearest-neighbor distance between the original trajectory and its reflection about the first or second principal axis, specifically the vertical axis in the PCA plane:
\begin{equation}
\mathrm{VAS} = \frac{1}{N}\sum_{i=1}^N \min_j \big| \mathbf{q}_i - R_V(\mathbf{q}_j)\big|^2,
\quad
R_V(u,v)=(-u,v).
\end{equation}
Figures~\ref{fig:mirroring}(a,b) display the original (black) and vertically mirrored (orange) trajectories for $\alpha=1.0$ and $\alpha=10$, respectively. For $\alpha=1.0$, the VAS is negligible and remains close to zero for all $Pe$, consistent with the symmetric, butterfly-like loop. In contrast, VAS grows with increasing asymmetry (larger $\alpha$), reflecting the progressive tilt and lobe inequality introduced by curvature-dependent stiffness. Figure~\ref{fig:mirroring}(c) shows VAS versus $Pe$ for several $\alpha$: at fixed $\alpha$, VAS typically increases with $Pe$ at low-to-moderate activity as nonlinearities amplify the bias, but then decreases at higher $Pe$, indicating a partial restoration of mirror symmetry when active forcing becomes sufficiently strong. We anticipate that VAS will approach zero in the limit of very large $Pe$, where the dynamics are dominated by high-tension states that suppress curvature bias in the closed orbit. For completeness, we also analyze horizontal mirroring in supplementary text~\cite{note1}.

\subsubsection{Higher harmonic modes}
\begin{figure}
    \centering
    \includegraphics[width=0.49\columnwidth]{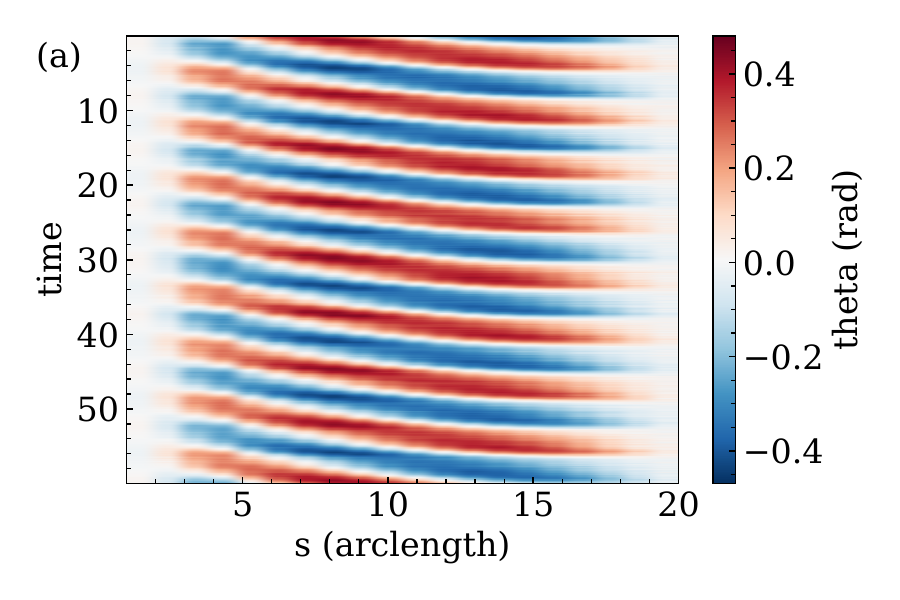}
    \includegraphics[width=0.49\columnwidth]{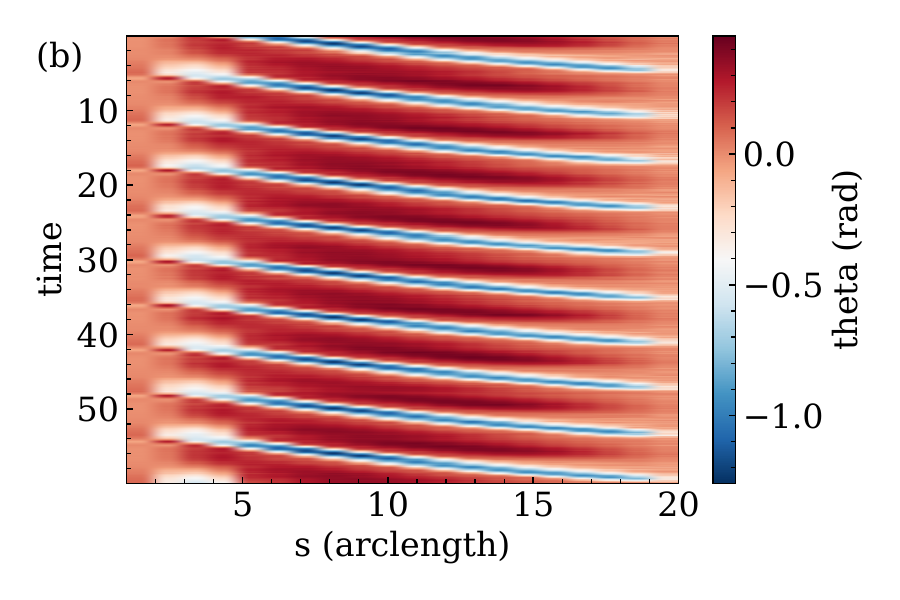}
    \includegraphics[width=0.49\columnwidth]{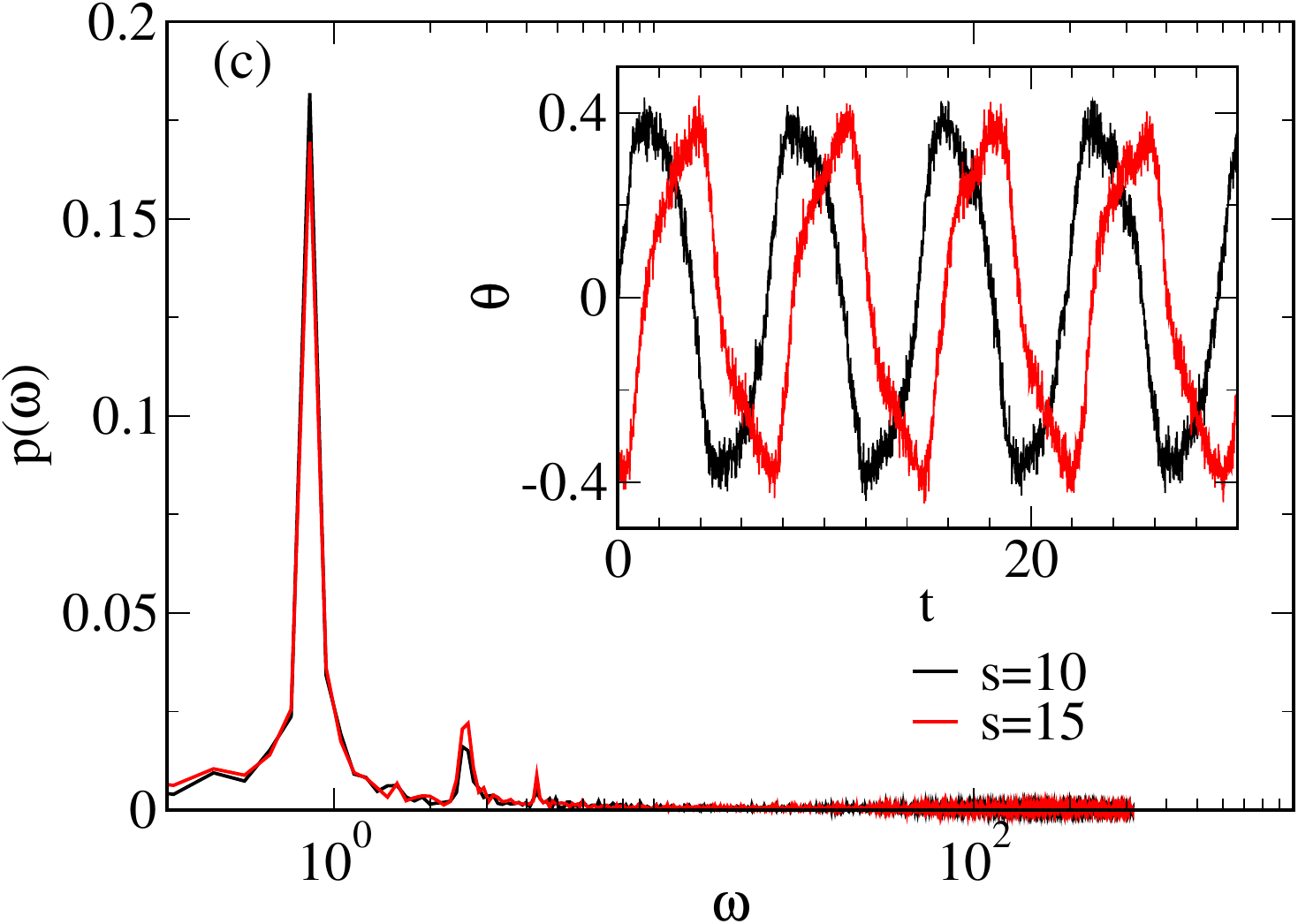}
    \includegraphics[width=0.49\columnwidth]{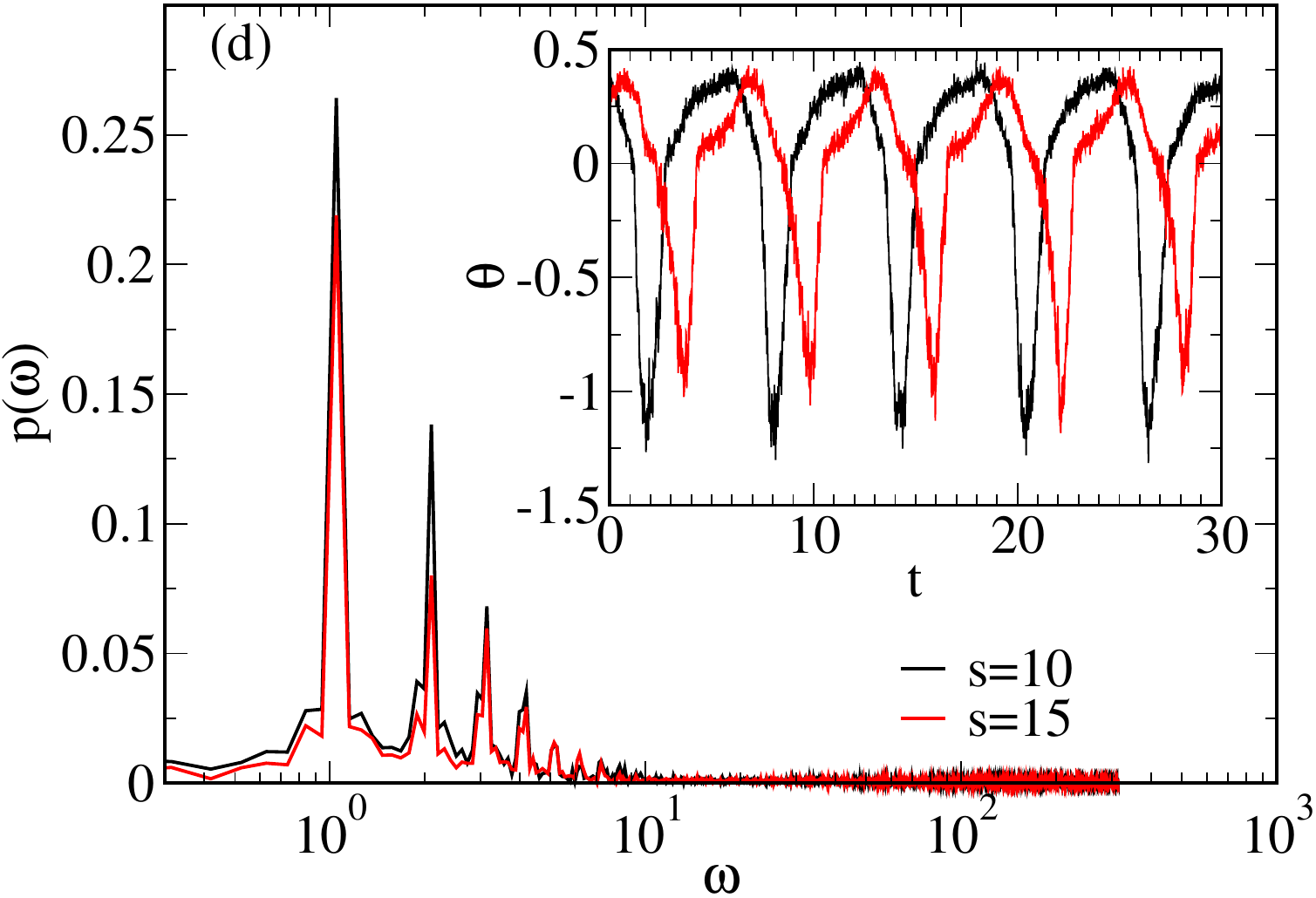}
    \caption{Comparison of the Kymograph using curvature as the parameter for a) $\alpha=1.0$ and b) $\alpha=10$ at $Pe=50$. Power spectrum of time series data of $\theta$ at $s=10$ and $15$, measured from the clamped end of the filament for c) $\alpha=1.0$ and d) $\alpha=10$. The insets of c) and d) correspond to the time series data used for the power spectrum in the main panel.}
    \label{fig:be-kymo}
\end{figure}

The variation in the filament's curvature along the arc length ($s$) manifests as a propagating bending wave. We further examine how shape asymmetry influences the propagation of this wave. Figures~\ref{fig:be-kymo}(a) and (b) illustrate its spatiotemporal evolution through kymographs for $\alpha=1$ and $\alpha=10$, respectively, at $Pe=50$. For strong bending asymmetry ($\alpha=10$), the kymograph reveals that the spatial extent of the positive-$\theta$ (red) region exceeds that of the negative-$\theta$ (blue) region, in contrast to the nearly symmetric pattern for $\alpha=1$. This spatiotemporal asymmetry suggests the presence of higher harmonic contributions to the bending dynamics.

We quantify these features through frequency-domain analysis of the local tangent time series. Figures~\ref{fig:be-kymo}(c) and (d) show the power spectra of $\theta(t)$ evaluated at $s=10$ and $s=15$ for $\alpha=1$ and $\alpha=10$, respectively, with the corresponding time traces in the insets. For $\alpha=1$, the fundamental mode at $\omega_0 \simeq 1$ dominates the spectrum, with a weak contribution from the second harmonic. In contrast, for $\alpha=10$, higher harmonics ($2\omega_0$, $3\omega_0$, $\ldots$) carry substantial spectral weight, reflecting pronounced deviations from sinusoidal beating due to strong bending asymmetry. The emergence of asymmetric and sharp features in the time traces further reveals nonlinear waveform distortions, similar to those observed in the beating dynamics of sperm and cilia~\cite{saggiorato2017human}. 

\begin{figure}[h]
    \centering
    \includegraphics[width=0.98\linewidth]{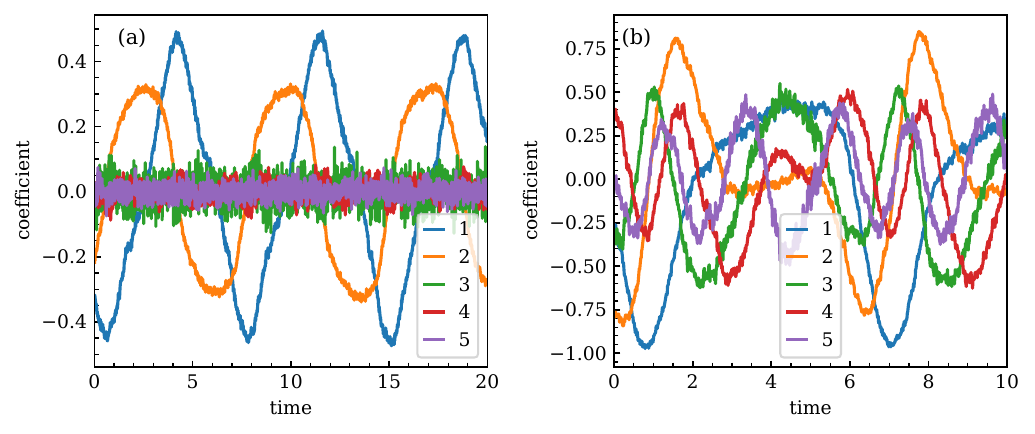}
    \includegraphics[width=0.98\linewidth]{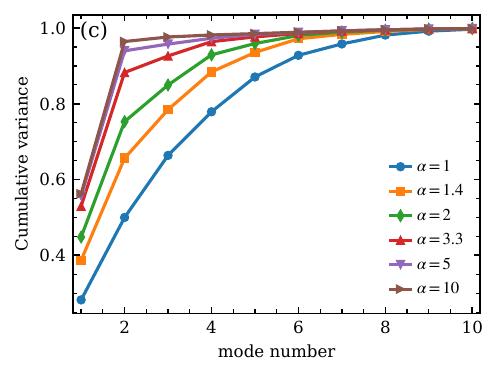}
    \caption{Time series of mode amplitude $\chi(t)$ for multiple mode numbers at a) $\alpha=1$ and b) $10$. c) The cumulative variance of the principal components for different values of $\alpha$ as a function of the mode number at $Pe=50$.}
    \label{fig:temp-modes}
\end{figure}

Now we characterize the modal structure of the oscillatory behavior using principal component analysis (PCA), which decomposes the local tangent field into dominant normal modes. This approach quantifies the contributions of distinct modes and measures the emergence of higher harmonics. Accordingly, the local tangent can be expressed as,
\begin{align}
\theta(s,t) = \sum_{n} \Gamma_n(s),\chi_n(t).
\end{align}
Here, the temporal amplitudes $\chi_n(t)$ represent the time-dependent contribution of each mode. These amplitudes are plotted in Fig.~\ref{fig:temp-modes}(a) and (b) for $\alpha=1$ and $\alpha=10$, respectively. In the weakly nonlinear regime $(\alpha = 1)$, the curvature time series is nearly sinusoidal and dominated by a single fundamental frequency, resulting in only two leading PCA modes, capturing more than $90\%$ of the variance. In contrast, for strong bending asymmetry ($ \alpha = 10$), nonlinear waveform distortions generate higher temporal harmonics, each associated with distinct spatiotemporal deformation patterns. The number of relevant modes across all asymmetry parameters $\alpha$ for $Pe=50$ discussed in this manuscript is shown in Fig.~\ref{fig:temp-modes}c. These contributions manifest as additional PCA modes with significant variance, providing a direct, spatially resolved signature of nonlinear harmonic generation.

\begin{figure}
    \centering
    \includegraphics[width=\linewidth]{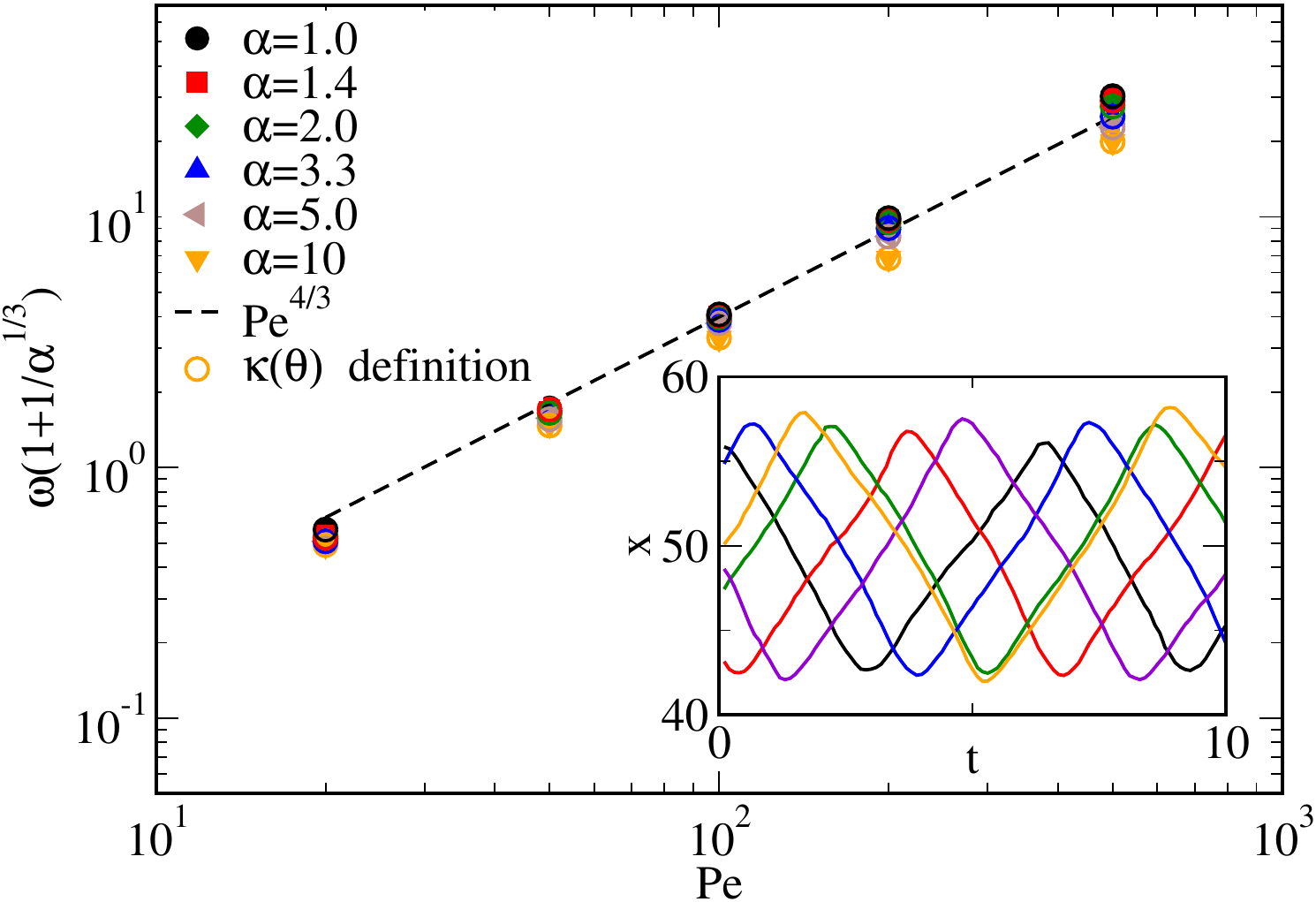}
    \caption{ The scaled oscillation frequency  $\omega (1+1/\alpha^{1/3})$ extracted from the power spectral density of the time series of the $x$-coordinate of the free-end monomer for a clamped filament.  The dashed line shows the power behavior of the oscillation frequency $\omega \sim Pe^{4/3}$. The time series of the free-end monomer in the clamped case is shown in the inset.  
  }
    \label{fig:freq-clamped}
\end{figure}

\subsubsection{Dynamics of the filament}
Now we present the effect of stiffness asymmetry on the filament's oscillation frequency ($\omega$). To probe this, we estimate the dominant frequency from the power spectrum of the free-end displacement, using the Fourier transform of the time series $x(t)$ of the end monomer. The dominant frequency extracted in this way is reported in Fig.~\ref{fig:freq-clamped} across activity levels $Pe$ and stiffness-asymmetry parameters $\alpha$.

The frequency is weakly sensitive to the asymmetry parameter $\alpha$, indicating that curvature-dependent stiffness primarily deforms the waveform without appreciably shifting the oscillation rate. The power-law dependence of the frequency on the $Pe$ remains nearly unchanged with varying $\alpha$. The power-law scaling is consistent with prior work~\cite{chelakkot2014flagellar,anand2019beating}, 
\begin{equation}
\omega \sim Pe^{4/3},
\end{equation}
over the broad range of activities presented. This indicates that the oscillation frequency is predominantly set by the active–elastic balance and hydrodynamic dissipation that govern the onset of Hopf-like bifurcation and nonlinear limit cycles, whereas the curvature-dependent asymmetry primarily biases the waveform shape and geometry of the tip trajectory without altering the underlying temporal scale.

We present a scaling argument to establish the dependence of the oscillation frequency on the P\'eclet number and bending asymmetry parameter $\alpha$. Following earlier work~\cite{chelakkot2014flagellar}, balancing the bending and active forces per unit length yields $f_a\approx\kappa_0/\ell_\kappa^3$. For asymmetric bending, the two characteristic bending length scales are $\ell_{\kappa_0}^L\approx(\kappa_0/f_a)^{1/3}$ and $\ell_{\kappa_0}^R\approx(\kappa_0/\alpha f_a)^{1/3}$. The corresponding bending relaxation times can be written as 

\begin{eqnarray}
\tau_L \approx \gamma \frac{(\ell_{\kappa_0}^L)^4}{\kappa_0}
\approx \gamma \frac{\kappa_0^{1/3}}{f_a^{4/3}}, \
\tau_R \approx \gamma \alpha \frac{(\ell_{\kappa_0}^R)^4}{\kappa_0}
\approx \gamma \frac{\kappa_0^{1/3}}{ \alpha^{1/3} f_a^{4/3}}.
\label{eq:relax}
\end{eqnarray}

Assuming that the oscillation period scales with the sum of these relaxation times, $\omega\sim(\tau_L+\tau_R)^{-1}$, and using $f_a\sim Pe$, we obtain

\begin{eqnarray}
\omega \sim \frac{Pe^{4/3} }{\gamma\kappa_0^{1/3} \left(c_1+\frac{c_2}{\alpha^{1/3}}\right)},
\label{eq:freq}
\end{eqnarray}

where $c_1$ and $c_2$ are some constants. Thus, bending asymmetry modifies the frequency prefactor while preserving the activity-dependent scaling exponent (4/3) reported in previous work~\cite{chelakkot2014flagellar}. For simplicity, we set $c_1=c_2=1$ and scale $\omega$ by multiplying  $(1+1/\alpha^{1/3})$. The rescaled results exhibit a weak dependence on $\alpha$ as displayed in the \autoref{fig:freq-clamped}.

\begin{figure}
    \centering
    \includegraphics[width=1.0\columnwidth]{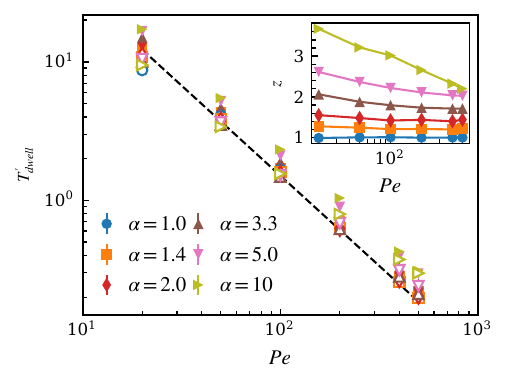}
    \caption{Dwelling time averaged over intermediate arc length as a function of $Pe$. Filled symbols indicate positive curvature, and hollow symbols indicate negative curvature. The dotted line shows the power-law behavior of the dwelling time, $Pe^{-4/3}$.  The ratio of the dwelling time $z$ increases with the asymmetry of the filament $\alpha$ in the inset.}
    \label{fig:dwelling}
\end{figure}

Moreover, the curvature oscillations at a given arc length in Fig.~\ref{fig:be-kymo}-d reveal sharp and narrow negative excursions, whereas the positive excursions are considerably broader. This indicates that though the frequency of oscillation is weakly dependent on $\alpha$, the filament spends more time in the positive-curvature state while traversing the negative-curvature state rapidly. This suggests an inherent asymmetry in the dynamics too. We quantify this using the average dwell times $T_{\mathrm{dwell}}^{\mathrm{av}}$ of positive (filled symbols) and negative (hollow symbols) curvature excursions of the filament between $s=7$ and $15$ in Fig.~\ref{fig:dwelling}. We also present average dwell time as a function of contour length $s$ in the supplementary text~\cite{note1}. We compute the time taken in each $+ve$ and $-ve$ cycle in the curvature time-series data. To avoid the fluctuations, we ignore the data with time-window $\delta t<0.05$. We vary $\delta t$ in the range of $[0.01,0.1]$, and the calculated values remain insensitive within $1-3$\% quantitative change. We calculate the average time in each curvature and present it as the average dwelling time. As per Eq.~\ref{eq:relax}, we scale the dwell time for negative curvature as $T_{dwell}' = T_{dwell}^{av,-}\alpha^{1/3}$, while presenting the positive one as it is, i.e., $T_{dwell}'=T_{dwell}^{av,+}$. The average time decays with $Pe$ at any fixed $\alpha$ due to fast movement at higher activity. It follows a nearly linear behavior. The inset of Fig.~\ref{fig:dwelling}-b displays the ratio of times, $z = T_{\mathrm{dwell}}^{\mathrm{av,+}}/T_{\mathrm{dwell}}^{\mathrm{av,-}}$, quantifying the temporal asymmetry in the parameter space. We further compute the difference in energy dissipation between positive and negative curvatures, which suggests a higher dissipation in the positive curvature regime than its negative counterpart (see supplementary text~\cite{note1}).

\begin{figure}
    \centering
    \includegraphics[width=\linewidth]{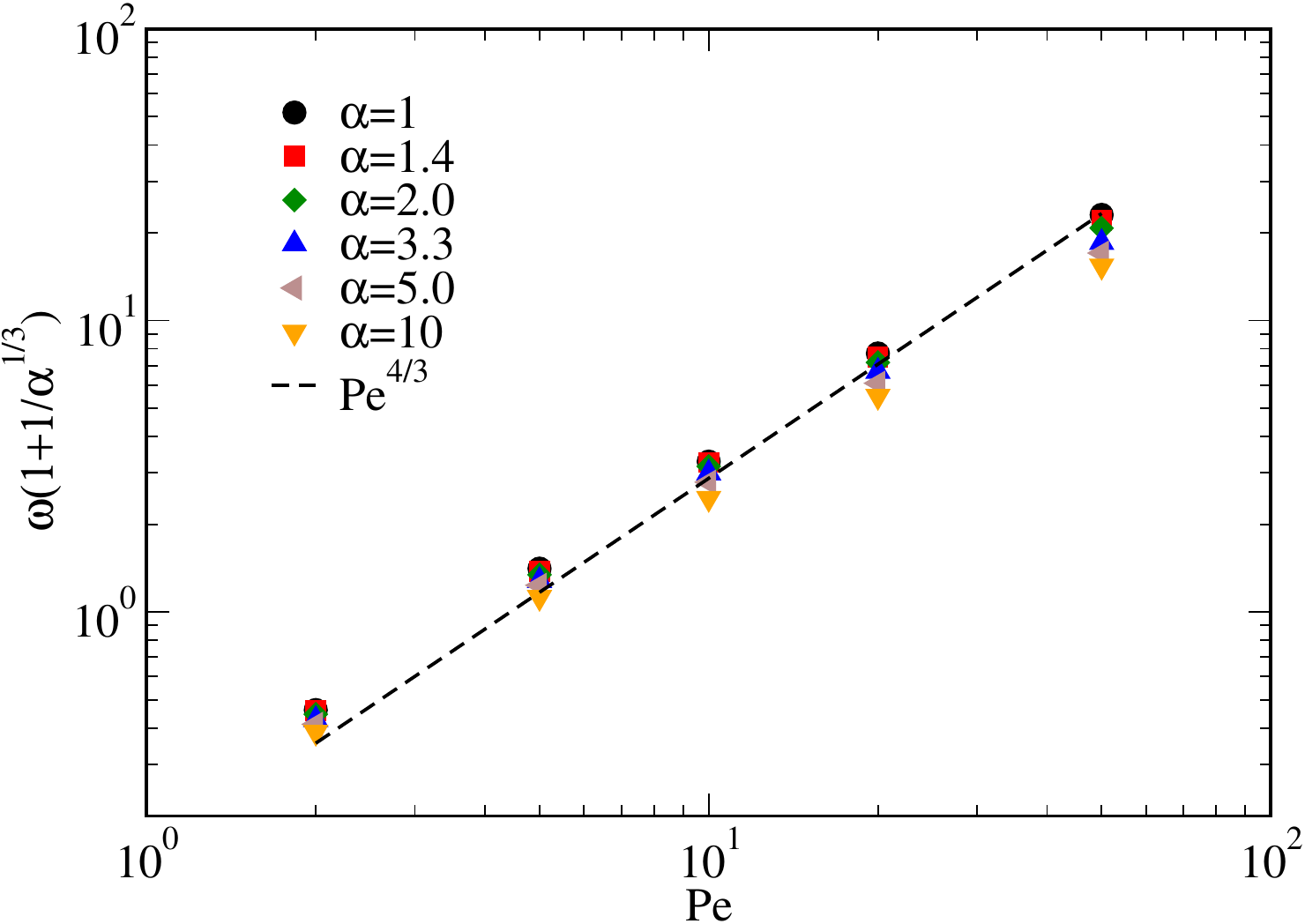}
    \includegraphics[width=\linewidth]{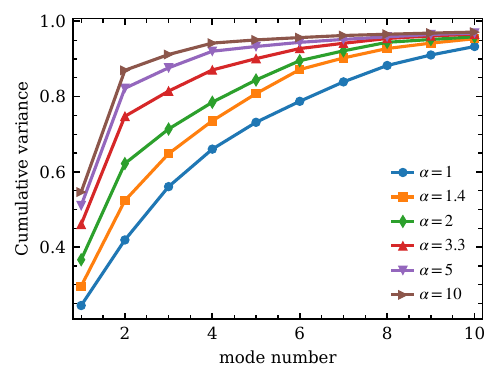}
    \caption{a) The oscillation frequency extracted from the power spectral density of the time series of the $x$-coordinate of the free-end monomer for a clamped filament for $N=50$. b) The cumulative variance of the principal components for different values of $\alpha$ as a function of the mode number at $Pe=50$ and $N=50$. }
    \label{fig:n50}
\end{figure}
\subsubsection{Robustness of the results}
We assessed the robustness of our conclusions to variations in filament length by repeating the analysis for a longer chain ($N=50$). Figure~\ref{fig:n50}(a) shows the oscillation frequency extracted using the same Fourier analysis-based protocol employed for $N=20$. The scaling of the dominant frequency with activity is unchanged, and its weak dependence on the stiffness-asymmetry parameter $\alpha$ persists: data for different $\alpha$ collapse onto the same power law $\omega \sim Pe^{4/3}$, with negligible shifts in prefactor. We further examined waveform asymmetry and the effective dimensionality of the motion. Consistent with the $N=20$ results, increasing $\alpha$ enriches the oscillation by activating additional modes, whether quantified spectrally (via higher harmonics beyond the dominant peak) or geometrically (via the number of principal components required to capture a fixed fraction of variance in the tip trajectory). In summary, both the frequency scaling and the qualitative progression toward more asymmetric, multi-mode beating with increasing $\alpha$ are insensitive to chain length over the range tested.

\begin{figure}
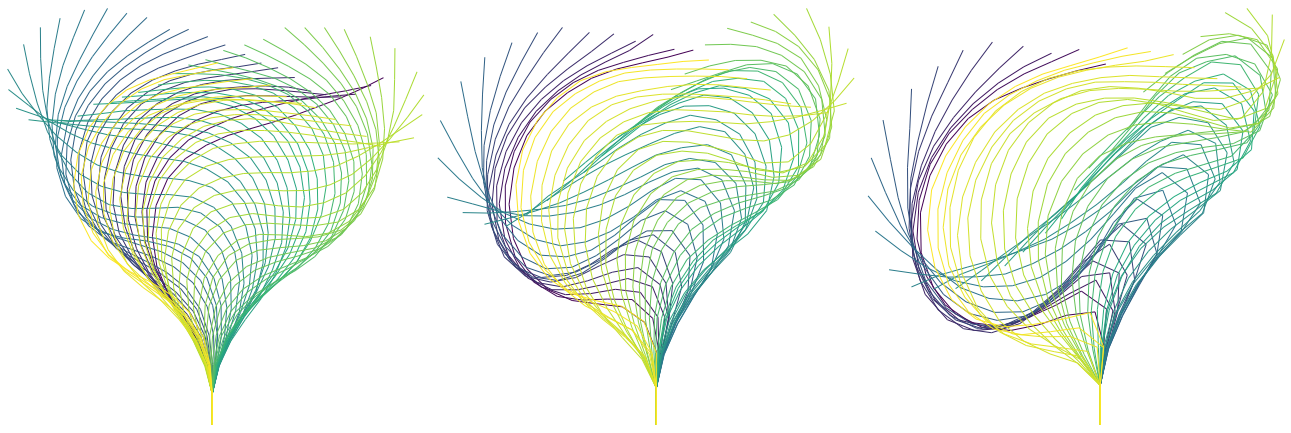

    \centering
    \includegraphics[width=0.32\linewidth]{waveform_ktheta1e-0_f5.pdf}
    \includegraphics[width=0.32\linewidth]{waveform_ktheta3e-1_f5.pdf}
    \includegraphics[width=0.32\linewidth]{waveform_ktheta1e-1_f5.pdf}
    \caption{Waveforms attained by a clamped filament for the bending parameter $\kappa(\theta)$ defined as in equation~\ref{kappa-eqn} at a) $\alpha=1$ and b) $3.3$ and c) $10$ for $Pe=50$.}
    \label{fig:ktheta}
\end{figure}
We further provide an estimate of the extent to which our findings depend on the implementation of local curvature-dependent bending stiffness. In the main simulations, the bending modulus switches sharply between $\kappa_0$ and $\kappa_0/\alpha$ as the local curvature changes sign, without explicitly accounting for $\partial\kappa/\partial \theta$ in the force calculation. To ensure that these results are not artifacts of a discontinuous stiffness law, we performed additional simulations using a smooth, angle-dependent modulus,
\begin{equation}
\kappa(\theta) = \kappa_0 \left[ \frac{1-\tanh(\theta/\Delta)}{2\alpha} + \frac{1+\tanh(\theta/\Delta)}{2} \right],
\label{kappa-eqn}
\end{equation}
which permits inclusion of $\partial \kappa(\theta)/\partial \theta$ consistently. Here, the parameter $\Delta$ controls the sharpness of the transition between the two stiffness plateaus as $\theta$ varies. We have varied $\Delta$ in the range of $0.01-0.05$, and the findings are independent of the choice. The resulting frequencies for $\alpha=1-10$ (open circles in Fig.\ref{fig:freq-clamped}) overlap with those obtained using the sharp-switching model, reaffirming the same $\omega \sim Pe^{4/3}$ scaling and the negligible dependence on $\alpha$. Moreover, the waveforms at $Pe=50$ for $\alpha=1.0$, $3.3$, and $10.0$ shown in Fig.~\ref{fig:ktheta} display the same monotonic increase in asymmetry with $\alpha$ observed previously. We compare the VAS (in \autoref{fig:mirroring}) and HAS (in supplementary text) from this protocol as open symbols, which closely align with the previous values. In summary, these calculations demonstrate the robustness of our model against variations in filament length and the specific functional form of the curvature-dependent bending stiffness.

\subsection{Pinned filament}
\begin{figure}
    \centering
   
    \includegraphics[width=0.45\linewidth]{pinned_waveform_kr1e-0_f2.pdf}
     \includegraphics[width=0.45\linewidth]{pinned_waveform_kr1e-1_f2.pdf}
    \includegraphics[width=\linewidth]{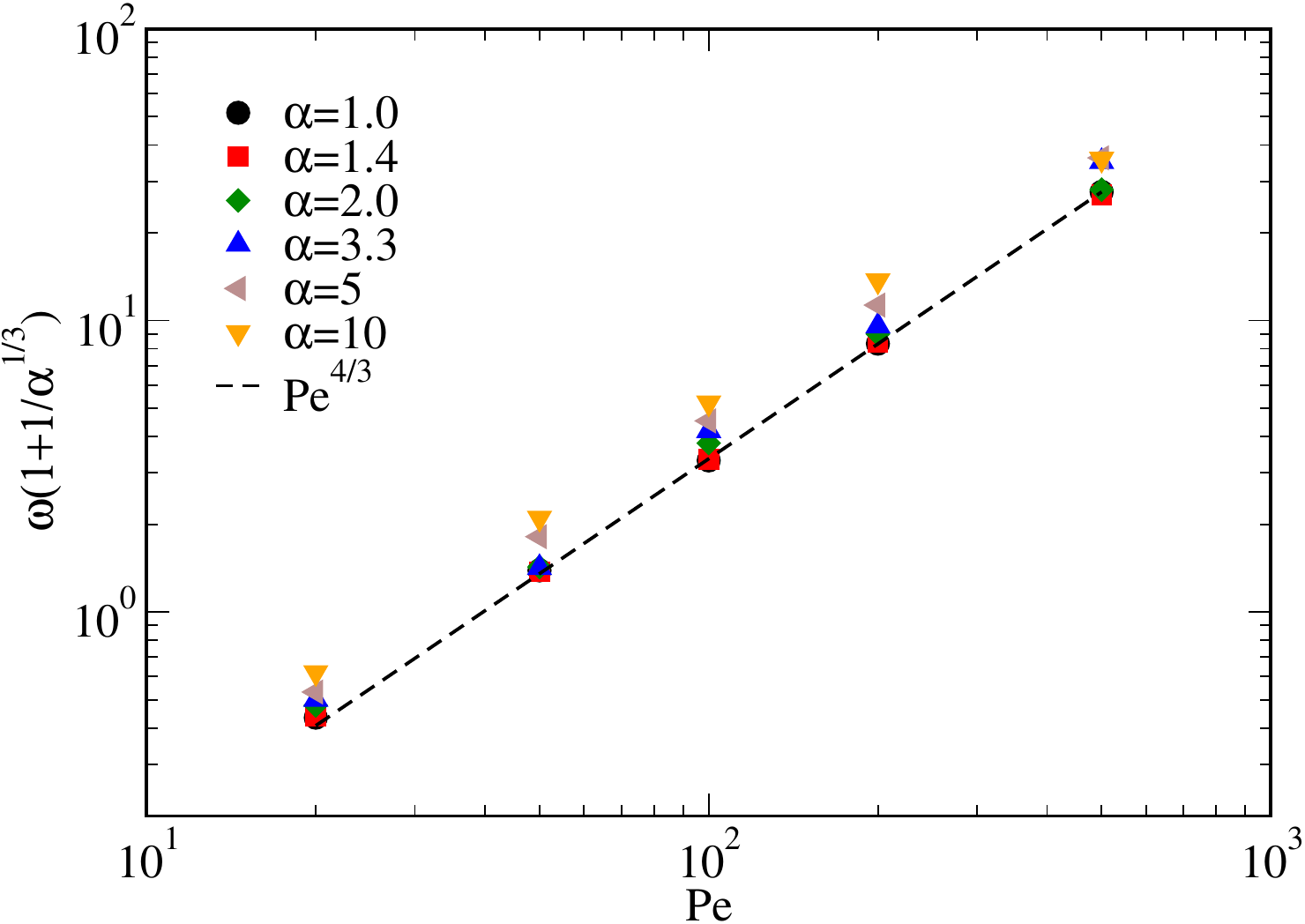}
    \caption{Waveforms attained by a pinned filament at a) $\alpha=1.0$ and b) $10.0$. c) Frequency of oscillation computed from the time series of the x-coordinate of the terminal monomer of the filament.}
    \label{fig:pinned}
\end{figure}
We extend our study to the pinned boundary condition, in which one end monomer is fixed in space, so that the filament can rotate about the pinned point but will not translate. \autoref{fig:pinned} (a,b) show representative waveforms at $Pe=20$ for $\alpha=10$ and $\alpha=1$, respectively. Increasing $\alpha$ (stronger curvature-dependent asymmetry) effectively softens bending on one side of curvature and stiffens it on the other side, which enhances wrapping of the filament around the pinned point and increases the angular excursion of its tip. The filament can rotate clockwise or counterclockwise with equal probability across realizations for $\alpha=1$. However,  for large $\alpha$, we do not observe a deterministic selection of rotation sense; instead, the direction remains stochastic across runs, though the trajectories exhibit markedly greater wrapping consistent with the underlying stiffness asymmetry.

The rotational frequency, extracted from the power spectrum of the $x$-component of the free-end trajectory (\autoref{fig:pinned}c), follows the same activity-dependent scaling as in the clamped case, $\omega \sim Pe^{4/3}$, with a weak increase in the absolute value of $\omega$ as $\alpha$ increases. Thus, curvature-dependent bending stiffness modifies the geometry of the rotating filament while preserving the activity–frequency scaling.


\section{Summary \& outlook}\label{sec-summary}
Hair-like filamentous appendages such as cilia and flagella are central to propulsion, navigation, and transport across biological systems~\cite{Ito2019,cortese2021control,guo2021intracellular,vilfan2019flagella,ravichandran2017enhanced,zidovska2013micron,Wan2020}, and their beats frequently display pronounced asymmetries~\cite{geyer2016independent}. Motivated by these observations, we investigated a minimal two-dimensional model of an active semiflexible filament driven by tangential follower force, with one end either clamped or pinned. The key aspect is a curvature-dependent bending stiffness that biases the response to bends of opposite sign. This minimal asymmetry, when coupled to activity, is sufficient to generate a broad spectrum of oscillatory states ranging from symmetric to strongly asymmetric waveforms. As the stiffness contrast (parameterized by $\alpha$) is increased, the filament exhibits:
(i) increasingly tilted and lobe-unequal tip trajectories,
(ii) stronger waveform rectification,
(iii) enhanced higher-harmonic content and nonlinear mode coupling in both curvature and tip motion.
 Yet, despite substantial shape deformation, the dominant oscillation frequency remains largely unchanged and collapses onto a universal activity scaling, $\omega \sim Pe^{4/3}$, 
with only weak or negligible dependence on $\alpha$ across the clamped and pinned geometries, is and robust to filament length and to the specific form of the curvature-stiffness rule. Furthermore, the principal component analysis of the curvature and end-bead trajectory confirms that asymmetry activates additional dynamical modes at larger $\alpha$, providing a signature of symmetry breaking.

Together, these results offer a unified physical picture: curvature-dependent stiffness introduces a minimal internal anisotropy that biases nonlinear limit cycles without significantly altering the primary timescale governed by the active-elastic-viscous balance. This mechanism provides a simple mechanical route to intrinsically asymmetric beating and offers design principles for synthetic microswimmers and soft robotic actuators. Interestingly, intrinsic curvature, introduced through a nonzero preferred angle $\theta_0$ between adjacent bonds, does not generate asymmetric waveforms (see a few waveforms and free-end trajectories in supplementary text~\cite{note1}). Unlike curvature-dependent bending stiffness, intrinsic curvature induces geometric asymmetry while preserving the dynamical symmetry of the beating motion.  

Beyond single-filament dynamics, curvature-biased oscillations are expected to influence collective behaviors such as hydrodynamic synchronization, phase locking, and metachronal pattern formation in arrays of active filaments. Although the long-range hydrodynamics are omitted here for simplicity, fluid-mediated coupling can qualitatively reorganize phase relationships and wave propagation~\cite{Pooley2007,Yang2008,Brumley2014}. 
The present mechanism identifies internal structural asymmetry as a tunable mechanical parameter that could modulate phase response curves and collective synchronization dynamics, potentially enabling the selection and stabilization of desired metachronal wavelengths and propagation directions.

We modeled stiffness asymmetry using a curvature-dependent bending stiffness; however, experimental observations suggest that mechanical anisotropy may also arise from spatial variations in material properties, internal friction, or the organization of molecular motors along the filament. Several extensions are natural:
(a) Spatially varying anisotropy: impose longitudinal gradients or patterned domains in stiffness and assess their impact on waveform selection, steering, and synchronization.
(b) Three-dimensional beating: extend to 3D filaments to examine chiral waveforms, out-of-plane instabilities, and the emergence of metachronal waves in carpets~\cite{elgeti2013emergence,rode2021multi}.
(c) Fluid–structure coupling: incorporate full hydrodynamic interactions to quantify changes in frequency, efficiency, and coupling ranges.
(d) Activity–curvature feedback: replace fixed follower forces with activity that depends on local curvature or strain, to test whether feedback can reinforce or counteract structural asymmetry.
(e) Noise and control: study robustness to intrinsic noise and explore open-loop or feedback control of waveform asymmetry for steering and pumping tasks.

While curvature-dependent stiffness has begun to be explored in laboratory analogs~\cite{moreau2024minimal}, more controllable platforms would enable systematic tests of the predicted waveform bias and higher-harmonic content. Potential routes include:
patterned composite filaments with asymmetric cross-sections,
magneto-elastic or photoresponsive beams with curvature-sensitive actuation,
and biohybrid constructs with engineered motor distributions.
Such systems could validate the predicted invariance of frequency scaling under stiffness asymmetry and map out the transition from symmetric to strongly biased beats.
These views also connect to curvature-sensitive activity and geometric feedback in active filaments, suggesting a broader framework in which internal architecture and activity–geometry coupling co-determine waveform selection and stability.

A broader and practically important direction is to quantify the impact of asymmetric waveforms on transport and energetic performance. Microswimmers and ciliary arrays operate in complex environments; thus it is natural to ask whether curvature-induced waveform bias enhances:
(a) swimming speed and maneuverability in confinement or heterogeneous media,
(b) energetic efficiency or cost of transport,
(c) pumping and mixing in microfluidic settings,
(d) navigation and taxis (rheo-, chemo-, or visco-taxis) via asymmetric strokes.

Our results predict that structural asymmetry primarily reshapes the limit cycle while preserving its timescale, implying that any gains in performance will come from geometric effects (stroke asymmetry and higher-harmonic content) rather than from frequency changes. Systematic studies that couple the present model with hydrodynamics and environmental complexity could reveal operating regimes in which asymmetry confers measurable advantages in delivery, mixing, and targeted transport.

In summary, curvature-dependent stiffness provides a minimal, mechanistic pathway to intrinsically asymmetric beating and higher-harmonic coupling in active filaments, one that is robust across boundary conditions and implementation details. By bridging single-filament dynamics with collective behavior and performance metrics, this framework offers testable predictions and actionable design principles for biological inference and for the engineering of synthetic active matter.

\section{Acknowledgments}
SKA acknowledges the support of the University of Innsbruck's research computing services LEO HPC. We used an academic large language model (OpenAI ChatGPT) to assist with language editing of the manuscript.


\begin{thebibliography}{115}%
	\makeatletter
	\providecommand \@ifxundefined [1]{%
		\@ifx{#1\undefined}
	}%
	\providecommand \@ifnum [1]{%
		\ifnum #1\expandafter \@firstoftwo
		\else \expandafter \@secondoftwo
		\fi
	}%
	\providecommand \@ifx [1]{%
		\ifx #1\expandafter \@firstoftwo
		\else \expandafter \@secondoftwo
		\fi
	}%
	\providecommand \natexlab [1]{#1}%
	\providecommand \enquote  [1]{``#1''}%
	\providecommand \bibnamefont  [1]{#1}%
	\providecommand \bibfnamefont [1]{#1}%
	\providecommand \citenamefont [1]{#1}%
	\providecommand \href@noop [0]{\@secondoftwo}%
	\providecommand \href [0]{\begingroup \@sanitize@url \@href}%
	\providecommand \@href[1]{\@@startlink{#1}\@@href}%
	\providecommand \@@href[1]{\endgroup#1\@@endlink}%
	\providecommand \@sanitize@url [0]{\catcode `\\12\catcode `\$12\catcode `\&12\catcode `\#12\catcode `\^12\catcode `\_12\catcode `\%12\relax}%
	\providecommand \@@startlink[1]{}%
	\providecommand \@@endlink[0]{}%
	\providecommand \url  [0]{\begingroup\@sanitize@url \@url }%
	\providecommand \@url [1]{\endgroup\@href {#1}{\urlprefix }}%
	\providecommand \urlprefix  [0]{URL }%
	\providecommand \Eprint [0]{\href }%
	\providecommand \doibase [0]{http://dx.doi.org/}%
	\providecommand \selectlanguage [0]{\@gobble}%
	\providecommand \bibinfo  [0]{\@secondoftwo}%
	\providecommand \bibfield  [0]{\@secondoftwo}%
	\providecommand \translation [1]{[#1]}%
	\providecommand \BibitemOpen [0]{}%
	\providecommand \bibitemStop [0]{}%
	\providecommand \bibitemNoStop [0]{.\EOS\space}%
	\providecommand \EOS [0]{\spacefactor3000\relax}%
	\providecommand \BibitemShut  [1]{\csname bibitem#1\endcsname}%
	\let\auto@bib@innerbib\@empty
	\bibitem [{\citenamefont {Bechinger}\ \emph {et~al.}(2016)\citenamefont {Bechinger}, \citenamefont {Leonardo}, \citenamefont {Löwen}, \citenamefont {Reichhardt}, \citenamefont {Volpe},\ and\ \citenamefont {Volpe}}]{Bechinger2016}%
	\BibitemOpen
	\bibfield  {author} {\bibinfo {author} {\bibfnamefont {C.}~\bibnamefont {Bechinger}}, \bibinfo {author} {\bibfnamefont {R.~D.}\ \bibnamefont {Leonardo}}, \bibinfo {author} {\bibfnamefont {H.}~\bibnamefont {Löwen}}, \bibinfo {author} {\bibfnamefont {C.}~\bibnamefont {Reichhardt}}, \bibinfo {author} {\bibfnamefont {G.}~\bibnamefont {Volpe}}, \ and\ \bibinfo {author} {\bibfnamefont {G.}~\bibnamefont {Volpe}},\ }\bibfield  {title} {\enquote {\bibinfo {title} {Active particles in complex and crowded environments},}\ }\href {\doibase 10.1103/REVMODPHYS.88.045006/FIGURES/33/MEDIUM} {\bibfield  {journal} {\bibinfo  {journal} {Reviews of Modern Physics}\ }\textbf {\bibinfo {volume} {88}},\ \bibinfo {pages} {045006} (\bibinfo {year} {2016})}\BibitemShut {NoStop}%
	\bibitem [{\citenamefont {Jülicher}\ \emph {et~al.}(2007)\citenamefont {Jülicher}, \citenamefont {Kruse}, \citenamefont {Prost},\ and\ \citenamefont {Joanny}}]{Jlicher2007}%
	\BibitemOpen
	\bibfield  {author} {\bibinfo {author} {\bibfnamefont {F.}~\bibnamefont {Jülicher}}, \bibinfo {author} {\bibfnamefont {K.}~\bibnamefont {Kruse}}, \bibinfo {author} {\bibfnamefont {J.}~\bibnamefont {Prost}}, \ and\ \bibinfo {author} {\bibfnamefont {J.~F.}\ \bibnamefont {Joanny}},\ }\bibfield  {title} {\enquote {\bibinfo {title} {Active behavior of the cytoskeleton},}\ }\href {\doibase 10.1016/J.PHYSREP.2007.02.018} {\bibfield  {journal} {\bibinfo  {journal} {Physics Reports}\ }\textbf {\bibinfo {volume} {449}},\ \bibinfo {pages} {3--28} (\bibinfo {year} {2007})}\BibitemShut {NoStop}%
	\bibitem [{\citenamefont {Ramaswamy}(2010)}]{Ramaswamy2010}%
	\BibitemOpen
	\bibfield  {author} {\bibinfo {author} {\bibfnamefont {S.}~\bibnamefont {Ramaswamy}},\ }\bibfield  {title} {\enquote {\bibinfo {title} {The mechanics and statistics of active matter},}\ }\href {\doibase 10.1146/ANNUREV-CONMATPHYS-070909-104101/CITE/REFWORKS} {\bibfield  {journal} {\bibinfo  {journal} {Annual Review of Condensed Matter Physics}\ }\textbf {\bibinfo {volume} {1}},\ \bibinfo {pages} {323--345} (\bibinfo {year} {2010})}\BibitemShut {NoStop}%
	\bibitem [{\citenamefont {Marchetti}\ \emph {et~al.}(2013)\citenamefont {Marchetti}, \citenamefont {Joanny}, \citenamefont {Ramaswamy}, \citenamefont {Liverpool}, \citenamefont {Prost}, \citenamefont {Rao},\ and\ \citenamefont {Simha}}]{Marchetti2013}%
	\BibitemOpen
	\bibfield  {author} {\bibinfo {author} {\bibfnamefont {M.~C.}\ \bibnamefont {Marchetti}}, \bibinfo {author} {\bibfnamefont {J.~F.}\ \bibnamefont {Joanny}}, \bibinfo {author} {\bibfnamefont {S.}~\bibnamefont {Ramaswamy}}, \bibinfo {author} {\bibfnamefont {T.~B.}\ \bibnamefont {Liverpool}}, \bibinfo {author} {\bibfnamefont {J.}~\bibnamefont {Prost}}, \bibinfo {author} {\bibfnamefont {M.}~\bibnamefont {Rao}}, \ and\ \bibinfo {author} {\bibfnamefont {R.~A.}\ \bibnamefont {Simha}},\ }\bibfield  {title} {\enquote {\bibinfo {title} {Hydrodynamics of soft active matter},}\ }\href {\doibase 10.1103/REVMODPHYS.85.1143/FIGURES/34/MEDIUM} {\bibfield  {journal} {\bibinfo  {journal} {Reviews of Modern Physics}\ }\textbf {\bibinfo {volume} {85}},\ \bibinfo {pages} {1143--1189} (\bibinfo {year} {2013})}\BibitemShut {NoStop}%
	\bibitem [{\citenamefont {Cates}(2012)}]{Cates2012}%
	\BibitemOpen
	\bibfield  {author} {\bibinfo {author} {\bibfnamefont {M.~E.}\ \bibnamefont {Cates}},\ }\bibfield  {title} {\enquote {\bibinfo {title} {Diffusive transport without detailed balance in motile bacteria: does microbiology need statistical physics?}}\ }\href {\doibase 10.1088/0034-4885/75/4/042601} {\bibfield  {journal} {\bibinfo  {journal} {Reports on Progress in Physics}\ }\textbf {\bibinfo {volume} {75}},\ \bibinfo {pages} {042601} (\bibinfo {year} {2012})}\BibitemShut {NoStop}%
	\bibitem [{\citenamefont {Winkler}\ and\ \citenamefont {Gompper}(2020{\natexlab{a}})}]{Winkler2020}%
	\BibitemOpen
	\bibfield  {author} {\bibinfo {author} {\bibfnamefont {R.~G.}\ \bibnamefont {Winkler}}\ and\ \bibinfo {author} {\bibfnamefont {G.}~\bibnamefont {Gompper}},\ }\bibfield  {title} {\enquote {\bibinfo {title} {The physics of active polymers and filaments},}\ }\href {\doibase 10.1063/5.0011466/957885} {\bibfield  {journal} {\bibinfo  {journal} {Journal of Chemical Physics}\ }\textbf {\bibinfo {volume} {153}},\ \bibinfo {pages} {40901} (\bibinfo {year} {2020}{\natexlab{a}})}\BibitemShut {NoStop}%
	\bibitem [{\citenamefont {Cammann}\ \emph {et~al.}(2025{\natexlab{a}})\citenamefont {Cammann}, \citenamefont {Laeverenz-Schlogelhofer}, \citenamefont {Wan},\ and\ \citenamefont {Mazza}}]{Cammann2025}%
	\BibitemOpen
	\bibfield  {author} {\bibinfo {author} {\bibfnamefont {J.}~\bibnamefont {Cammann}}, \bibinfo {author} {\bibfnamefont {H.}~\bibnamefont {Laeverenz-Schlogelhofer}}, \bibinfo {author} {\bibfnamefont {K.~Y.}\ \bibnamefont {Wan}}, \ and\ \bibinfo {author} {\bibfnamefont {M.~G.}\ \bibnamefont {Mazza}},\ }\bibfield  {title} {\enquote {\bibinfo {title} {Form and function in biological filaments: A physicist's review},}\ }\href {\doibase 10.1098/RSTA.2024.0253/234914} {\bibfield  {journal} {\bibinfo  {journal} {Philosophical Transactions of the Royal Society A: Mathematical, Physical and Engineering Sciences}\ }\textbf {\bibinfo {volume} {383}} (\bibinfo {year} {2025}{\natexlab{a}}),\ 10.1098/RSTA.2024.0253/234914}\BibitemShut {NoStop}%
	\bibitem [{\citenamefont {Poon}, \citenamefont {Jékely},\ and\ \citenamefont {Wan}(2025)}]{Poon2025}%
	\BibitemOpen
	\bibfield  {author} {\bibinfo {author} {\bibfnamefont {R.~N.}\ \bibnamefont {Poon}}, \bibinfo {author} {\bibfnamefont {G.}~\bibnamefont {Jékely}}, \ and\ \bibinfo {author} {\bibfnamefont {K.~Y.}\ \bibnamefont {Wan}},\ }\bibfield  {title} {\enquote {\bibinfo {title} {Dynamics and emergence of metachronal waves in the ciliary band of a metazoan larva},}\ }\href {\doibase 10.1126/SCIADV.ADW4067/SUPPL_FILE/SCIADV.ADW4067_MOVIES_S1_TO_S5.ZIP} {\bibfield  {journal} {\bibinfo  {journal} {Science Advances}\ }\textbf {\bibinfo {volume} {11}},\ \bibinfo {pages} {1--12} (\bibinfo {year} {2025})}\BibitemShut {NoStop}%
	\bibitem [{\citenamefont {Sanchez}\ \emph {et~al.}(2011)\citenamefont {Sanchez}, \citenamefont {Welch}, \citenamefont {Nicastro},\ and\ \citenamefont {Dogic}}]{Sanchez2011}%
	\BibitemOpen
	\bibfield  {author} {\bibinfo {author} {\bibfnamefont {T.}~\bibnamefont {Sanchez}}, \bibinfo {author} {\bibfnamefont {D.}~\bibnamefont {Welch}}, \bibinfo {author} {\bibfnamefont {D.}~\bibnamefont {Nicastro}}, \ and\ \bibinfo {author} {\bibfnamefont {Z.}~\bibnamefont {Dogic}},\ }\bibfield  {title} {\enquote {\bibinfo {title} {Cilia-like beating of active microtubule bundles},}\ }\href {\doibase 10.1126/science.1203963} {\bibfield  {journal} {\bibinfo  {journal} {Science}\ }\textbf {\bibinfo {volume} {333}},\ \bibinfo {pages} {456--459} (\bibinfo {year} {2011})}\BibitemShut {NoStop}%
	\bibitem [{\citenamefont {Anand}, \citenamefont {Lee},\ and\ \citenamefont {Bertrand}(2024)}]{anand2024active}%
	\BibitemOpen
	\bibfield  {author} {\bibinfo {author} {\bibfnamefont {S.~K.}\ \bibnamefont {Anand}}, \bibinfo {author} {\bibfnamefont {C.~F.}\ \bibnamefont {Lee}}, \ and\ \bibinfo {author} {\bibfnamefont {T.}~\bibnamefont {Bertrand}},\ }\bibfield  {title} {\enquote {\bibinfo {title} {Active jamming at criticality},}\ }\href@noop {} {\bibfield  {journal} {\bibinfo  {journal} {Physical Review Research}\ }\textbf {\bibinfo {volume} {6}},\ \bibinfo {pages} {L022018} (\bibinfo {year} {2024})}\BibitemShut {NoStop}%
	\bibitem [{\citenamefont {Needleman}\ and\ \citenamefont {Dogic}(2017)}]{Needleman2017}%
	\BibitemOpen
	\bibfield  {author} {\bibinfo {author} {\bibfnamefont {D.}~\bibnamefont {Needleman}}\ and\ \bibinfo {author} {\bibfnamefont {Z.}~\bibnamefont {Dogic}},\ }\bibfield  {title} {\enquote {\bibinfo {title} {Active matter at the interface between materials science and cell biology},}\ }\href {\doibase 10.1038/natrevmats.2017.48} {\bibfield  {journal} {\bibinfo  {journal} {Nature Reviews Materials 2017 2:9}\ }\textbf {\bibinfo {volume} {2}},\ \bibinfo {pages} {17048--} (\bibinfo {year} {2017})}\BibitemShut {NoStop}%
	\bibitem [{\citenamefont {Lipowsky}\ and\ \citenamefont {Klumpp}(2005)}]{Lipowsky2005}%
	\BibitemOpen
	\bibfield  {author} {\bibinfo {author} {\bibfnamefont {R.}~\bibnamefont {Lipowsky}}\ and\ \bibinfo {author} {\bibfnamefont {S.}~\bibnamefont {Klumpp}},\ }\bibfield  {title} {\enquote {\bibinfo {title} {‘life is motion’: multiscale motility of molecular motors},}\ }\href {\doibase 10.1016/J.PHYSA.2004.12.034} {\bibfield  {journal} {\bibinfo  {journal} {Physica A: Statistical Mechanics and its Applications}\ }\textbf {\bibinfo {volume} {352}},\ \bibinfo {pages} {53--112} (\bibinfo {year} {2005})}\BibitemShut {NoStop}%
	\bibitem [{\citenamefont {Ghosh}\ \emph {et~al.}(2020)\citenamefont {Ghosh}, \citenamefont {Xu}, \citenamefont {Gupta},\ and\ \citenamefont {Gracias}}]{Ghosh2020}%
	\BibitemOpen
	\bibfield  {author} {\bibinfo {author} {\bibfnamefont {A.}~\bibnamefont {Ghosh}}, \bibinfo {author} {\bibfnamefont {W.}~\bibnamefont {Xu}}, \bibinfo {author} {\bibfnamefont {N.}~\bibnamefont {Gupta}}, \ and\ \bibinfo {author} {\bibfnamefont {D.~H.}\ \bibnamefont {Gracias}},\ }\bibfield  {title} {\enquote {\bibinfo {title} {Active matter therapeutics},}\ }\href {\doibase 10.1016/J.NANTOD.2019.100836} {\bibfield  {journal} {\bibinfo  {journal} {Nano Today}\ }\textbf {\bibinfo {volume} {31}},\ \bibinfo {pages} {100836} (\bibinfo {year} {2020})}\BibitemShut {NoStop}%
	\bibitem [{\citenamefont {Barrett}\ \emph {et~al.}(2025)\citenamefont {Barrett}, \citenamefont {Anand}, \citenamefont {Thome}, \citenamefont {Kodjabachian}, \citenamefont {Merkel},\ and\ \citenamefont {Lenne}}]{Barrett2025}%
	\BibitemOpen
	\bibfield  {author} {\bibinfo {author} {\bibfnamefont {K.}~\bibnamefont {Barrett}}, \bibinfo {author} {\bibfnamefont {S.}~\bibnamefont {Anand}}, \bibinfo {author} {\bibfnamefont {V.}~\bibnamefont {Thome}}, \bibinfo {author} {\bibfnamefont {L.}~\bibnamefont {Kodjabachian}}, \bibinfo {author} {\bibfnamefont {M.}~\bibnamefont {Merkel}}, \ and\ \bibinfo {author} {\bibfnamefont {P.~F.}\ \bibnamefont {Lenne}},\ }\bibfield  {title} {\enquote {\bibinfo {title} {Epithelial-mesenchymal interface guides cell shapes and axis elongation in embryonic explants},}\ }\href {\doibase 10.1242/DEV.204344/VIDEO-11} {\bibfield  {journal} {\bibinfo  {journal} {Development (Cambridge)}\ }\textbf {\bibinfo {volume} {152}} (\bibinfo {year} {2025}),\ 10.1242/DEV.204344/VIDEO-11}\BibitemShut {NoStop}%
	\bibitem [{\citenamefont {Cheang}\ \emph {et~al.}(2014)\citenamefont {Cheang}, \citenamefont {Lee}, \citenamefont {Julius},\ and\ \citenamefont {Kim}}]{KeiCheang2014}%
	\BibitemOpen
	\bibfield  {author} {\bibinfo {author} {\bibfnamefont {U.~K.}\ \bibnamefont {Cheang}}, \bibinfo {author} {\bibfnamefont {K.}~\bibnamefont {Lee}}, \bibinfo {author} {\bibfnamefont {A.~A.}\ \bibnamefont {Julius}}, \ and\ \bibinfo {author} {\bibfnamefont {M.~J.}\ \bibnamefont {Kim}},\ }\bibfield  {title} {\enquote {\bibinfo {title} {Multiple-robot drug delivery strategy through coordinated teams of microswimmers},}\ }\href {\doibase 10.1063/1.4893695/1078238} {\bibfield  {journal} {\bibinfo  {journal} {Applied Physics Letters}\ }\textbf {\bibinfo {volume} {105}} (\bibinfo {year} {2014}),\ 10.1063/1.4893695/1078238}\BibitemShut {NoStop}%
	\bibitem [{\citenamefont {Wang}\ and\ \citenamefont {Gao}(2012)}]{Wang2012}%
	\BibitemOpen
	\bibfield  {author} {\bibinfo {author} {\bibfnamefont {J.}~\bibnamefont {Wang}}\ and\ \bibinfo {author} {\bibfnamefont {W.}~\bibnamefont {Gao}},\ }\bibfield  {title} {\enquote {\bibinfo {title} {Nano/microscale motors: Biomedical opportunities and challenges},}\ }\href {\doibase 10.1021/NN3028997} {\bibfield  {journal} {\bibinfo  {journal} {ACS Nano}\ }\textbf {\bibinfo {volume} {6}},\ \bibinfo {pages} {5745--5751} (\bibinfo {year} {2012})}\BibitemShut {NoStop}%
	\bibitem [{\citenamefont {Erkoc}\ \emph {et~al.}(2019)\citenamefont {Erkoc}, \citenamefont {Yasa}, \citenamefont {Ceylan}, \citenamefont {Yasa}, \citenamefont {Alapan},\ and\ \citenamefont {Sitti}}]{Erkoc2019}%
	\BibitemOpen
	\bibfield  {author} {\bibinfo {author} {\bibfnamefont {P.}~\bibnamefont {Erkoc}}, \bibinfo {author} {\bibfnamefont {I.~C.}\ \bibnamefont {Yasa}}, \bibinfo {author} {\bibfnamefont {H.}~\bibnamefont {Ceylan}}, \bibinfo {author} {\bibfnamefont {O.}~\bibnamefont {Yasa}}, \bibinfo {author} {\bibfnamefont {Y.}~\bibnamefont {Alapan}}, \ and\ \bibinfo {author} {\bibfnamefont {M.}~\bibnamefont {Sitti}},\ }\bibfield  {title} {\enquote {\bibinfo {title} {Mobile microrobots for active therapeutic delivery},}\ }\href {\doibase 10.1002/ADTP.201800064;REQUESTEDJOURNAL:JOURNAL:23663987;WGROUP:STRING:PUBLICATION} {\bibfield  {journal} {\bibinfo  {journal} {Advanced Therapeutics}\ }\textbf {\bibinfo {volume} {2}},\ \bibinfo {pages} {1800064} (\bibinfo {year} {2019})}\BibitemShut {NoStop}%
	\bibitem [{\citenamefont {Anand}\ and\ \citenamefont {Singh}(2021)}]{Anand2021}%
	\BibitemOpen
	\bibfield  {author} {\bibinfo {author} {\bibfnamefont {S.}~\bibnamefont {Anand}}\ and\ \bibinfo {author} {\bibfnamefont {S.}~\bibnamefont {Singh}},\ }\bibfield  {title} {\enquote {\bibinfo {title} {Migration of active filaments under poiseuille flow in a microcapillary tube},}\ }\href {\doibase 10.1140/epje/s10189-021-00153-3} {\bibfield  {journal} {\bibinfo  {journal} {European Physical Journal E}\ }\textbf {\bibinfo {volume} {44}} (\bibinfo {year} {2021}),\ 10.1140/epje/s10189-021-00153-3}\BibitemShut {NoStop}%
	\bibitem [{\citenamefont {Brennen}\ and\ \citenamefont {Winet}(1977)}]{brennen1977fluid}%
	\BibitemOpen
	\bibfield  {author} {\bibinfo {author} {\bibfnamefont {C.}~\bibnamefont {Brennen}}\ and\ \bibinfo {author} {\bibfnamefont {H.}~\bibnamefont {Winet}},\ }\bibfield  {title} {\enquote {\bibinfo {title} {Fluid mechanics of propulsion by cilia and flagella},}\ }\href@noop {} {\  (\bibinfo {year} {1977})}\BibitemShut {NoStop}%
	\bibitem [{\citenamefont {Ringers}\ \emph {et~al.}(2023)\citenamefont {Ringers}, \citenamefont {Bialonski}, \citenamefont {Ege}, \citenamefont {Solovev}, \citenamefont {Hansen}, \citenamefont {Jeong}, \citenamefont {Friedrich},\ and\ \citenamefont {Jurisch-Yaksi}}]{ringers2023novel}%
	\BibitemOpen
	\bibfield  {author} {\bibinfo {author} {\bibfnamefont {C.}~\bibnamefont {Ringers}}, \bibinfo {author} {\bibfnamefont {S.}~\bibnamefont {Bialonski}}, \bibinfo {author} {\bibfnamefont {M.}~\bibnamefont {Ege}}, \bibinfo {author} {\bibfnamefont {A.}~\bibnamefont {Solovev}}, \bibinfo {author} {\bibfnamefont {J.~N.}\ \bibnamefont {Hansen}}, \bibinfo {author} {\bibfnamefont {I.}~\bibnamefont {Jeong}}, \bibinfo {author} {\bibfnamefont {B.~M.}\ \bibnamefont {Friedrich}}, \ and\ \bibinfo {author} {\bibfnamefont {N.}~\bibnamefont {Jurisch-Yaksi}},\ }\bibfield  {title} {\enquote {\bibinfo {title} {Novel analytical tools reveal that local synchronization of cilia coincides with tissue-scale metachronal waves in zebrafish multiciliated epithelia},}\ }\href@noop {} {\bibfield  {journal} {\bibinfo  {journal} {Elife}\ }\textbf {\bibinfo {volume} {12}},\ \bibinfo {pages} {e77701} (\bibinfo {year} {2023})}\BibitemShut {NoStop}%
	\bibitem [{\citenamefont {Bondoc-Naumovitz}\ \emph {et~al.}(2023)\citenamefont {Bondoc-Naumovitz}, \citenamefont {Laeverenz-Schlogelhofer}, \citenamefont {Poon}, \citenamefont {Boggon}, \citenamefont {Bentley}, \citenamefont {Cortese},\ and\ \citenamefont {Wan}}]{bondoc2023methods}%
	\BibitemOpen
	\bibfield  {author} {\bibinfo {author} {\bibfnamefont {K.~G.}\ \bibnamefont {Bondoc-Naumovitz}}, \bibinfo {author} {\bibfnamefont {H.}~\bibnamefont {Laeverenz-Schlogelhofer}}, \bibinfo {author} {\bibfnamefont {R.~N.}\ \bibnamefont {Poon}}, \bibinfo {author} {\bibfnamefont {A.~K.}\ \bibnamefont {Boggon}}, \bibinfo {author} {\bibfnamefont {S.~A.}\ \bibnamefont {Bentley}}, \bibinfo {author} {\bibfnamefont {D.}~\bibnamefont {Cortese}}, \ and\ \bibinfo {author} {\bibfnamefont {K.~Y.}\ \bibnamefont {Wan}},\ }\bibfield  {title} {\enquote {\bibinfo {title} {Methods and measures for investigating microscale motility},}\ }\href@noop {} {\bibfield  {journal} {\bibinfo  {journal} {Integrative and Comparative Biology}\ }\textbf {\bibinfo {volume} {63}},\ \bibinfo {pages} {1485--1508} (\bibinfo {year} {2023})}\BibitemShut {NoStop}%
	\bibitem [{\citenamefont {Lauga}\ and\ \citenamefont {Powers}(2009)}]{lauga2009hydrodynamics}%
	\BibitemOpen
	\bibfield  {author} {\bibinfo {author} {\bibfnamefont {E.}~\bibnamefont {Lauga}}\ and\ \bibinfo {author} {\bibfnamefont {T.~R.}\ \bibnamefont {Powers}},\ }\bibfield  {title} {\enquote {\bibinfo {title} {The hydrodynamics of swimming microorganisms},}\ }\href@noop {} {\bibfield  {journal} {\bibinfo  {journal} {Reports on progress in physics}\ }\textbf {\bibinfo {volume} {72}},\ \bibinfo {pages} {096601} (\bibinfo {year} {2009})}\BibitemShut {NoStop}%
	\bibitem [{\citenamefont {Elgeti}, \citenamefont {Kaupp},\ and\ \citenamefont {Gompper}(2010)}]{elgeti2010hydrodynamics}%
	\BibitemOpen
	\bibfield  {author} {\bibinfo {author} {\bibfnamefont {J.}~\bibnamefont {Elgeti}}, \bibinfo {author} {\bibfnamefont {U.~B.}\ \bibnamefont {Kaupp}}, \ and\ \bibinfo {author} {\bibfnamefont {G.}~\bibnamefont {Gompper}},\ }\bibfield  {title} {\enquote {\bibinfo {title} {Hydrodynamics of sperm cells near surfaces},}\ }\href@noop {} {\bibfield  {journal} {\bibinfo  {journal} {Biophysical journal}\ }\textbf {\bibinfo {volume} {99}},\ \bibinfo {pages} {1018--1026} (\bibinfo {year} {2010})}\BibitemShut {NoStop}%
	\bibitem [{\citenamefont {Purcell}(2014)}]{purcell2014life}%
	\BibitemOpen
	\bibfield  {author} {\bibinfo {author} {\bibfnamefont {E.~M.}\ \bibnamefont {Purcell}},\ }\bibfield  {title} {\enquote {\bibinfo {title} {Life at low reynolds number},}\ }in\ \href@noop {} {\emph {\bibinfo {booktitle} {Physics and our world: reissue of the proceedings of a symposium in honor of Victor F Weisskopf}}}\ (\bibinfo {organization} {World Scientific},\ \bibinfo {year} {2014})\ pp.\ \bibinfo {pages} {47--67}\BibitemShut {NoStop}%
	\bibitem [{\citenamefont {Hickey}, \citenamefont {Golestanian},\ and\ \citenamefont {Vilfan}(2023)}]{hickey2023nonreciprocal}%
	\BibitemOpen
	\bibfield  {author} {\bibinfo {author} {\bibfnamefont {D.~J.}\ \bibnamefont {Hickey}}, \bibinfo {author} {\bibfnamefont {R.}~\bibnamefont {Golestanian}}, \ and\ \bibinfo {author} {\bibfnamefont {A.}~\bibnamefont {Vilfan}},\ }\bibfield  {title} {\enquote {\bibinfo {title} {Nonreciprocal interactions give rise to fast cilium synchronization in finite systems},}\ }\href@noop {} {\bibfield  {journal} {\bibinfo  {journal} {Proceedings of the National Academy of Sciences}\ }\textbf {\bibinfo {volume} {120}},\ \bibinfo {pages} {e2307279120} (\bibinfo {year} {2023})}\BibitemShut {NoStop}%
	\bibitem [{\citenamefont {Shields}\ \emph {et~al.}(2010)\citenamefont {Shields}, \citenamefont {Fiser}, \citenamefont {Evans}, \citenamefont {Falvo}, \citenamefont {Washburn},\ and\ \citenamefont {Superfine}}]{Shields2010}%
	\BibitemOpen
	\bibfield  {author} {\bibinfo {author} {\bibfnamefont {A.~R.}\ \bibnamefont {Shields}}, \bibinfo {author} {\bibfnamefont {B.~L.}\ \bibnamefont {Fiser}}, \bibinfo {author} {\bibfnamefont {B.~A.}\ \bibnamefont {Evans}}, \bibinfo {author} {\bibfnamefont {M.~R.}\ \bibnamefont {Falvo}}, \bibinfo {author} {\bibfnamefont {S.}~\bibnamefont {Washburn}}, \ and\ \bibinfo {author} {\bibfnamefont {R.}~\bibnamefont {Superfine}},\ }\bibfield  {title} {\enquote {\bibinfo {title} {Biomimetic cilia arrays generate simultaneous pumping and mixing regimes},}\ }\href {\doibase 10.1073/pnas.1005127107} {\bibfield  {journal} {\bibinfo  {journal} {Proceedings of the National Academy of Sciences of the United States of America}\ }\textbf {\bibinfo {volume} {107}},\ \bibinfo {pages} {15670--15675} (\bibinfo {year} {2010})}\BibitemShut {NoStop}%
	\bibitem [{\citenamefont {Sawamoto}\ \emph {et~al.}(2006)\citenamefont {Sawamoto}, \citenamefont {Wichterle}, \citenamefont {Gonzalez-Perez}, \citenamefont {Cholfin}, \citenamefont {Yamada}, \citenamefont {Spassky}, \citenamefont {Murcia}, \citenamefont {Garcia-Verdugo}, \citenamefont {Marin}, \citenamefont {Rubenstein}, \citenamefont {Tessier-Lavigne}, \citenamefont {Okano},\ and\ \citenamefont {Alvarez-Buylla}}]{Sawamoto2006}%
	\BibitemOpen
	\bibfield  {author} {\bibinfo {author} {\bibfnamefont {K.}~\bibnamefont {Sawamoto}}, \bibinfo {author} {\bibfnamefont {H.}~\bibnamefont {Wichterle}}, \bibinfo {author} {\bibfnamefont {O.}~\bibnamefont {Gonzalez-Perez}}, \bibinfo {author} {\bibfnamefont {J.~A.}\ \bibnamefont {Cholfin}}, \bibinfo {author} {\bibfnamefont {M.}~\bibnamefont {Yamada}}, \bibinfo {author} {\bibfnamefont {N.}~\bibnamefont {Spassky}}, \bibinfo {author} {\bibfnamefont {N.~S.}\ \bibnamefont {Murcia}}, \bibinfo {author} {\bibfnamefont {J.~M.}\ \bibnamefont {Garcia-Verdugo}}, \bibinfo {author} {\bibfnamefont {O.}~\bibnamefont {Marin}}, \bibinfo {author} {\bibfnamefont {J.~L.}\ \bibnamefont {Rubenstein}}, \bibinfo {author} {\bibfnamefont {M.}~\bibnamefont {Tessier-Lavigne}}, \bibinfo {author} {\bibfnamefont {H.}~\bibnamefont {Okano}}, \ and\ \bibinfo {author} {\bibfnamefont {A.}~\bibnamefont {Alvarez-Buylla}},\ }\bibfield  {title} {\enquote {\bibinfo {title} {New neurons follow the flow of cerebrospinal fluid in the adult brain},}\ }\href
	{\doibase 10.1126/science.1119133} {\bibfield  {journal} {\bibinfo  {journal} {Science}\ }\textbf {\bibinfo {volume} {311}},\ \bibinfo {pages} {629--632} (\bibinfo {year} {2006})}\BibitemShut {NoStop}%
	\bibitem [{\citenamefont {Nonaka}\ \emph {et~al.}(2002)\citenamefont {Nonaka}, \citenamefont {Shiratori}, \citenamefont {Saijoh},\ and\ \citenamefont {Hamada}}]{Nonaka2002}%
	\BibitemOpen
	\bibfield  {author} {\bibinfo {author} {\bibfnamefont {S.}~\bibnamefont {Nonaka}}, \bibinfo {author} {\bibfnamefont {H.}~\bibnamefont {Shiratori}}, \bibinfo {author} {\bibfnamefont {Y.}~\bibnamefont {Saijoh}}, \ and\ \bibinfo {author} {\bibfnamefont {H.}~\bibnamefont {Hamada}},\ }\bibfield  {title} {\enquote {\bibinfo {title} {Determination of left–right patterning of the mouse embryo by artificial nodal flow},}\ }\href {\doibase 10.1038/nature00849} {\bibfield  {journal} {\bibinfo  {journal} {Nature 2002 418:6893}\ }\textbf {\bibinfo {volume} {418}},\ \bibinfo {pages} {96--99} (\bibinfo {year} {2002})}\BibitemShut {NoStop}%
	\bibitem [{\citenamefont {Fulford}\ and\ \citenamefont {Blake}(1986)}]{Fulford1986}%
	\BibitemOpen
	\bibfield  {author} {\bibinfo {author} {\bibfnamefont {G.~R.}\ \bibnamefont {Fulford}}\ and\ \bibinfo {author} {\bibfnamefont {J.~R.}\ \bibnamefont {Blake}},\ }\bibfield  {title} {\enquote {\bibinfo {title} {Muco-ciliary transport in the lung},}\ }\href {\doibase 10.1016/S0022-5193(86)80098-4} {\bibfield  {journal} {\bibinfo  {journal} {Journal of Theoretical Biology}\ }\textbf {\bibinfo {volume} {121}},\ \bibinfo {pages} {381--402} (\bibinfo {year} {1986})}\BibitemShut {NoStop}%
	\bibitem [{\citenamefont {Teplenin}\ \emph {et~al.}(2026)\citenamefont {Teplenin}, \citenamefont {Kudryashova}, \citenamefont {Majumder}, \citenamefont {de~Vries}, \citenamefont {Panfilov}, \citenamefont {Pijnappels},\ and\ \citenamefont {De~Coster}}]{teplenin2026atypical}%
	\BibitemOpen
	\bibfield  {author} {\bibinfo {author} {\bibfnamefont {A.~S.}\ \bibnamefont {Teplenin}}, \bibinfo {author} {\bibfnamefont {N.~N.}\ \bibnamefont {Kudryashova}}, \bibinfo {author} {\bibfnamefont {R.}~\bibnamefont {Majumder}}, \bibinfo {author} {\bibfnamefont {A.~A.}\ \bibnamefont {de~Vries}}, \bibinfo {author} {\bibfnamefont {A.~V.}\ \bibnamefont {Panfilov}}, \bibinfo {author} {\bibfnamefont {D.~A.}\ \bibnamefont {Pijnappels}}, \ and\ \bibinfo {author} {\bibfnamefont {T.}~\bibnamefont {De~Coster}},\ }\bibfield  {title} {\enquote {\bibinfo {title} {Atypical collective oscillatory activity in cardiac tissue uncovered by optogenetics},}\ }\href@noop {} {\bibfield  {journal} {\bibinfo  {journal} {eLife}\ }\textbf {\bibinfo {volume} {14}},\ \bibinfo {pages} {RP107072} (\bibinfo {year} {2026})}\BibitemShut {NoStop}%
	\bibitem [{\citenamefont {Savino}\ \emph {et~al.}(1989)\citenamefont {Savino}, \citenamefont {Romanelli}, \citenamefont {Gonz{\'a}lez}, \citenamefont {Piro},\ and\ \citenamefont {Valentinuzzi}}]{savino1989evidence}%
	\BibitemOpen
	\bibfield  {author} {\bibinfo {author} {\bibfnamefont {G.~V.}\ \bibnamefont {Savino}}, \bibinfo {author} {\bibfnamefont {L.}~\bibnamefont {Romanelli}}, \bibinfo {author} {\bibfnamefont {D.~L.}\ \bibnamefont {Gonz{\'a}lez}}, \bibinfo {author} {\bibfnamefont {O.}~\bibnamefont {Piro}}, \ and\ \bibinfo {author} {\bibfnamefont {M.~E.}\ \bibnamefont {Valentinuzzi}},\ }\bibfield  {title} {\enquote {\bibinfo {title} {Evidence for chaotic behavior in driven ventricles},}\ }\href@noop {} {\bibfield  {journal} {\bibinfo  {journal} {Biophysical journal}\ }\textbf {\bibinfo {volume} {56}},\ \bibinfo {pages} {273--280} (\bibinfo {year} {1989})}\BibitemShut {NoStop}%
	\bibitem [{\citenamefont {Balaji}\ \emph {et~al.}(2017)\citenamefont {Balaji}, \citenamefont {Bielmeier}, \citenamefont {Harz}, \citenamefont {Bates}, \citenamefont {Stadler}, \citenamefont {Hildebrand},\ and\ \citenamefont {Classen}}]{balaji2017calcium}%
	\BibitemOpen
	\bibfield  {author} {\bibinfo {author} {\bibfnamefont {R.}~\bibnamefont {Balaji}}, \bibinfo {author} {\bibfnamefont {C.}~\bibnamefont {Bielmeier}}, \bibinfo {author} {\bibfnamefont {H.}~\bibnamefont {Harz}}, \bibinfo {author} {\bibfnamefont {J.}~\bibnamefont {Bates}}, \bibinfo {author} {\bibfnamefont {C.}~\bibnamefont {Stadler}}, \bibinfo {author} {\bibfnamefont {A.}~\bibnamefont {Hildebrand}}, \ and\ \bibinfo {author} {\bibfnamefont {A.-K.}\ \bibnamefont {Classen}},\ }\bibfield  {title} {\enquote {\bibinfo {title} {Calcium spikes, waves and oscillations in a large, patterned epithelial tissue},}\ }\href@noop {} {\bibfield  {journal} {\bibinfo  {journal} {Scientific reports}\ }\textbf {\bibinfo {volume} {7}},\ \bibinfo {pages} {42786} (\bibinfo {year} {2017})}\BibitemShut {NoStop}%
	\bibitem [{\citenamefont {Sneyd}\ \emph {et~al.}(2017)\citenamefont {Sneyd}, \citenamefont {Han}, \citenamefont {Wang}, \citenamefont {Chen}, \citenamefont {Yang}, \citenamefont {Tanimura}, \citenamefont {Sanderson}, \citenamefont {Kirk},\ and\ \citenamefont {Yule}}]{sneyd2017dynamical}%
	\BibitemOpen
	\bibfield  {author} {\bibinfo {author} {\bibfnamefont {J.}~\bibnamefont {Sneyd}}, \bibinfo {author} {\bibfnamefont {J.~M.}\ \bibnamefont {Han}}, \bibinfo {author} {\bibfnamefont {L.}~\bibnamefont {Wang}}, \bibinfo {author} {\bibfnamefont {J.}~\bibnamefont {Chen}}, \bibinfo {author} {\bibfnamefont {X.}~\bibnamefont {Yang}}, \bibinfo {author} {\bibfnamefont {A.}~\bibnamefont {Tanimura}}, \bibinfo {author} {\bibfnamefont {M.~J.}\ \bibnamefont {Sanderson}}, \bibinfo {author} {\bibfnamefont {V.}~\bibnamefont {Kirk}}, \ and\ \bibinfo {author} {\bibfnamefont {D.~I.}\ \bibnamefont {Yule}},\ }\bibfield  {title} {\enquote {\bibinfo {title} {On the dynamical structure of calcium oscillations},}\ }\href@noop {} {\bibfield  {journal} {\bibinfo  {journal} {Proceedings of the National Academy of Sciences}\ }\textbf {\bibinfo {volume} {114}},\ \bibinfo {pages} {1456--1461} (\bibinfo {year} {2017})}\BibitemShut {NoStop}%
	\bibitem [{\citenamefont {Gonze}(2013)}]{gonze2013modeling}%
	\BibitemOpen
	\bibfield  {author} {\bibinfo {author} {\bibfnamefont {D.}~\bibnamefont {Gonze}},\ }\bibfield  {title} {\enquote {\bibinfo {title} {Modeling the effect of cell division on genetic oscillators},}\ }\href@noop {} {\bibfield  {journal} {\bibinfo  {journal} {Journal of Theoretical Biology}\ }\textbf {\bibinfo {volume} {325}},\ \bibinfo {pages} {22--33} (\bibinfo {year} {2013})}\BibitemShut {NoStop}%
	\bibitem [{\citenamefont {Ananthasubramaniam}\ and\ \citenamefont {Herzel}(2014)}]{ananthasubramaniam2014positive}%
	\BibitemOpen
	\bibfield  {author} {\bibinfo {author} {\bibfnamefont {B.}~\bibnamefont {Ananthasubramaniam}}\ and\ \bibinfo {author} {\bibfnamefont {H.}~\bibnamefont {Herzel}},\ }\bibfield  {title} {\enquote {\bibinfo {title} {Positive feedback promotes oscillations in negative feedback loops},}\ }\href@noop {} {\bibfield  {journal} {\bibinfo  {journal} {PloS one}\ }\textbf {\bibinfo {volume} {9}},\ \bibinfo {pages} {e104761} (\bibinfo {year} {2014})}\BibitemShut {NoStop}%
	\bibitem [{\citenamefont {Geyer}\ \emph {et~al.}(2016)\citenamefont {Geyer}, \citenamefont {Sartori}, \citenamefont {Friedrich}, \citenamefont {J{\"u}licher},\ and\ \citenamefont {Howard}}]{geyer2016independent}%
	\BibitemOpen
	\bibfield  {author} {\bibinfo {author} {\bibfnamefont {V.~F.}\ \bibnamefont {Geyer}}, \bibinfo {author} {\bibfnamefont {P.}~\bibnamefont {Sartori}}, \bibinfo {author} {\bibfnamefont {B.~M.}\ \bibnamefont {Friedrich}}, \bibinfo {author} {\bibfnamefont {F.}~\bibnamefont {J{\"u}licher}}, \ and\ \bibinfo {author} {\bibfnamefont {J.}~\bibnamefont {Howard}},\ }\bibfield  {title} {\enquote {\bibinfo {title} {Independent control of the static and dynamic components of the chlamydomonas flagellar beat},}\ }\href@noop {} {\bibfield  {journal} {\bibinfo  {journal} {Current Biology}\ }\textbf {\bibinfo {volume} {26}},\ \bibinfo {pages} {1098--1103} (\bibinfo {year} {2016})}\BibitemShut {NoStop}%
	\bibitem [{\citenamefont {Eshel}\ and\ \citenamefont {Brokaw}(1987)}]{eshel1987new}%
	\BibitemOpen
	\bibfield  {author} {\bibinfo {author} {\bibfnamefont {D.}~\bibnamefont {Eshel}}\ and\ \bibinfo {author} {\bibfnamefont {C.~J.}\ \bibnamefont {Brokaw}},\ }\bibfield  {title} {\enquote {\bibinfo {title} {New evidence for a “biased baseline” mechanism for calcium-regulated asymmetry of flagellar bending},}\ }\href@noop {} {\bibfield  {journal} {\bibinfo  {journal} {Cell motility and the cytoskeleton}\ }\textbf {\bibinfo {volume} {7}},\ \bibinfo {pages} {160--168} (\bibinfo {year} {1987})}\BibitemShut {NoStop}%
	\bibitem [{\citenamefont {Gong}\ \emph {et~al.}(2020)\citenamefont {Gong}, \citenamefont {Rode}, \citenamefont {Kaupp}, \citenamefont {Gompper}, \citenamefont {Elgeti}, \citenamefont {Friedrich},\ and\ \citenamefont {Alvarez}}]{gong2020steering}%
	\BibitemOpen
	\bibfield  {author} {\bibinfo {author} {\bibfnamefont {A.}~\bibnamefont {Gong}}, \bibinfo {author} {\bibfnamefont {S.}~\bibnamefont {Rode}}, \bibinfo {author} {\bibfnamefont {U.~B.}\ \bibnamefont {Kaupp}}, \bibinfo {author} {\bibfnamefont {G.}~\bibnamefont {Gompper}}, \bibinfo {author} {\bibfnamefont {J.}~\bibnamefont {Elgeti}}, \bibinfo {author} {\bibfnamefont {B.~M.}\ \bibnamefont {Friedrich}}, \ and\ \bibinfo {author} {\bibfnamefont {L.}~\bibnamefont {Alvarez}},\ }\bibfield  {title} {\enquote {\bibinfo {title} {The steering gaits of sperm},}\ }\href@noop {} {\bibfield  {journal} {\bibinfo  {journal} {Philosophical Transactions of the Royal Society B}\ }\textbf {\bibinfo {volume} {375}},\ \bibinfo {pages} {20190149} (\bibinfo {year} {2020})}\BibitemShut {NoStop}%
	\bibitem [{\citenamefont {Berg}(2003)}]{berg2003rotary}%
	\BibitemOpen
	\bibfield  {author} {\bibinfo {author} {\bibfnamefont {H.~C.}\ \bibnamefont {Berg}},\ }\bibfield  {title} {\enquote {\bibinfo {title} {The rotary motor of bacterial flagella},}\ }\href@noop {} {\bibfield  {journal} {\bibinfo  {journal} {Annual review of biochemistry}\ }\textbf {\bibinfo {volume} {72}},\ \bibinfo {pages} {19--54} (\bibinfo {year} {2003})}\BibitemShut {NoStop}%
	\bibitem [{\citenamefont {Boggon}\ \emph {et~al.}(2025)\citenamefont {Boggon}, \citenamefont {Hastewell}, \citenamefont {Dunkel},\ and\ \citenamefont {Wan}}]{boggon2025embodied}%
	\BibitemOpen
	\bibfield  {author} {\bibinfo {author} {\bibfnamefont {A.~K.}\ \bibnamefont {Boggon}}, \bibinfo {author} {\bibfnamefont {A.~D.}\ \bibnamefont {Hastewell}}, \bibinfo {author} {\bibfnamefont {J.}~\bibnamefont {Dunkel}}, \ and\ \bibinfo {author} {\bibfnamefont {K.~Y.}\ \bibnamefont {Wan}},\ }\bibfield  {title} {\enquote {\bibinfo {title} {Embodied behavioural complexity in a ciliated microorganism},}\ }\href@noop {} {\bibfield  {journal} {\bibinfo  {journal} {bioRxiv}\ ,\ \bibinfo {pages} {2025--08}} (\bibinfo {year} {2025})}\BibitemShut {NoStop}%
	\bibitem [{\citenamefont {Wan}\ and\ \citenamefont {Poon}(2024)}]{wan2024mechanisms}%
	\BibitemOpen
	\bibfield  {author} {\bibinfo {author} {\bibfnamefont {K.~Y.}\ \bibnamefont {Wan}}\ and\ \bibinfo {author} {\bibfnamefont {R.~N.}\ \bibnamefont {Poon}},\ }\bibfield  {title} {\enquote {\bibinfo {title} {Mechanisms and functions of multiciliary coordination},}\ }\href@noop {} {\bibfield  {journal} {\bibinfo  {journal} {Current Opinion in Cell Biology}\ }\textbf {\bibinfo {volume} {86}},\ \bibinfo {pages} {102286} (\bibinfo {year} {2024})}\BibitemShut {NoStop}%
	\bibitem [{\citenamefont {Yamada}\ and\ \citenamefont {Sixt}(2019)}]{yamada2019mechanisms}%
	\BibitemOpen
	\bibfield  {author} {\bibinfo {author} {\bibfnamefont {K.~M.}\ \bibnamefont {Yamada}}\ and\ \bibinfo {author} {\bibfnamefont {M.}~\bibnamefont {Sixt}},\ }\bibfield  {title} {\enquote {\bibinfo {title} {Mechanisms of 3d cell migration},}\ }\href@noop {} {\bibfield  {journal} {\bibinfo  {journal} {Nature Reviews molecular cell biology}\ }\textbf {\bibinfo {volume} {20}},\ \bibinfo {pages} {738--752} (\bibinfo {year} {2019})}\BibitemShut {NoStop}%
	\bibitem [{\citenamefont {Mitchell}(2007)}]{Mitchell2007}%
	\BibitemOpen
	\bibfield  {author} {\bibinfo {author} {\bibfnamefont {D.~R.}\ \bibnamefont {Mitchell}},\ }\bibfield  {title} {\enquote {\bibinfo {title} {The evolution of eukaryotic cilia and flagella as motile and sensory organelles},}\ }\href {\doibase 10.1007/978-0-387-74021-8_11} {\bibfield  {journal} {\bibinfo  {journal} {Advances in Experimental Medicine and Biology}\ }\textbf {\bibinfo {volume} {607}},\ \bibinfo {pages} {130--140} (\bibinfo {year} {2007})}\BibitemShut {NoStop}%
	\bibitem [{\citenamefont {Wakefield}, \citenamefont {Moores},\ and\ \citenamefont {Wan}(2018)}]{Wakefield2018}%
	\BibitemOpen
	\bibfield  {author} {\bibinfo {author} {\bibfnamefont {J.~G.}\ \bibnamefont {Wakefield}}, \bibinfo {author} {\bibfnamefont {C.~A.}\ \bibnamefont {Moores}}, \ and\ \bibinfo {author} {\bibfnamefont {K.~Y.}\ \bibnamefont {Wan}},\ }\bibfield  {title} {\enquote {\bibinfo {title} {Coordination of eukaryotic cilia and flagella},}\ }\href {\doibase 10.1042/EBC20180029} {\bibfield  {journal} {\bibinfo  {journal} {Essays in Biochemistry}\ }\textbf {\bibinfo {volume} {62}},\ \bibinfo {pages} {829--838} (\bibinfo {year} {2018})}\BibitemShut {NoStop}%
	\bibitem [{\citenamefont {Goldstein}(2015)}]{goldstein2015green}%
	\BibitemOpen
	\bibfield  {author} {\bibinfo {author} {\bibfnamefont {R.~E.}\ \bibnamefont {Goldstein}},\ }\bibfield  {title} {\enquote {\bibinfo {title} {Green algae as model organisms for biological fluid dynamics},}\ }\href@noop {} {\bibfield  {journal} {\bibinfo  {journal} {Annual review of fluid mechanics}\ }\textbf {\bibinfo {volume} {47}},\ \bibinfo {pages} {343--375} (\bibinfo {year} {2015})}\BibitemShut {NoStop}%
	\bibitem [{\citenamefont {Wan}\ and\ \citenamefont {Goldstein}(2016)}]{wan2016coordinated}%
	\BibitemOpen
	\bibfield  {author} {\bibinfo {author} {\bibfnamefont {K.~Y.}\ \bibnamefont {Wan}}\ and\ \bibinfo {author} {\bibfnamefont {R.~E.}\ \bibnamefont {Goldstein}},\ }\bibfield  {title} {\enquote {\bibinfo {title} {Coordinated beating of algal flagella is mediated by basal coupling},}\ }\href@noop {} {\bibfield  {journal} {\bibinfo  {journal} {Proceedings of the National Academy of Sciences}\ }\textbf {\bibinfo {volume} {113}},\ \bibinfo {pages} {E2784--E2793} (\bibinfo {year} {2016})}\BibitemShut {NoStop}%
	\bibitem [{\citenamefont {Saggiorato}\ \emph {et~al.}(2017)\citenamefont {Saggiorato}, \citenamefont {Alvarez}, \citenamefont {Jikeli}, \citenamefont {Kaupp}, \citenamefont {Gompper},\ and\ \citenamefont {Elgeti}}]{saggiorato2017human}%
	\BibitemOpen
	\bibfield  {author} {\bibinfo {author} {\bibfnamefont {G.}~\bibnamefont {Saggiorato}}, \bibinfo {author} {\bibfnamefont {L.}~\bibnamefont {Alvarez}}, \bibinfo {author} {\bibfnamefont {J.~F.}\ \bibnamefont {Jikeli}}, \bibinfo {author} {\bibfnamefont {U.~B.}\ \bibnamefont {Kaupp}}, \bibinfo {author} {\bibfnamefont {G.}~\bibnamefont {Gompper}}, \ and\ \bibinfo {author} {\bibfnamefont {J.}~\bibnamefont {Elgeti}},\ }\bibfield  {title} {\enquote {\bibinfo {title} {Human sperm steer with second harmonics of the flagellar beat},}\ }\href@noop {} {\bibfield  {journal} {\bibinfo  {journal} {Nature communications}\ }\textbf {\bibinfo {volume} {8}},\ \bibinfo {pages} {1415} (\bibinfo {year} {2017})}\BibitemShut {NoStop}%
	\bibitem [{\citenamefont {Verasztó}\ \emph {et~al.}(2017)\citenamefont {Verasztó}, \citenamefont {Ueda}, \citenamefont {Bezares-Calderón}, \citenamefont {Panzera}, \citenamefont {Williams}, \citenamefont {Shahidi},\ and\ \citenamefont {Jékely}}]{Veraszt2017}%
	\BibitemOpen
	\bibfield  {author} {\bibinfo {author} {\bibfnamefont {C.}~\bibnamefont {Verasztó}}, \bibinfo {author} {\bibfnamefont {N.}~\bibnamefont {Ueda}}, \bibinfo {author} {\bibfnamefont {L.~A.}\ \bibnamefont {Bezares-Calderón}}, \bibinfo {author} {\bibfnamefont {A.}~\bibnamefont {Panzera}}, \bibinfo {author} {\bibfnamefont {E.~A.}\ \bibnamefont {Williams}}, \bibinfo {author} {\bibfnamefont {R.}~\bibnamefont {Shahidi}}, \ and\ \bibinfo {author} {\bibfnamefont {G.}~\bibnamefont {Jékely}},\ }\bibfield  {title} {\enquote {\bibinfo {title} {Ciliomotor circuitry underlying whole-body coordination of ciliary activity in the platynereis larva},}\ }\href {\doibase 10.7554/eLife.26000} {\bibfield  {journal} {\bibinfo  {journal} {eLife}\ }\textbf {\bibinfo {volume} {6}} (\bibinfo {year} {2017}),\ 10.7554/eLife.26000}\BibitemShut {NoStop}%
	\bibitem [{\citenamefont {Cavalier-Smith}(2013)}]{Cavalier-Smith2013}%
	\BibitemOpen
	\bibfield  {author} {\bibinfo {author} {\bibfnamefont {T.}~\bibnamefont {Cavalier-Smith}},\ }\bibfield  {title} {\enquote {\bibinfo {title} {Early evolution of eukaryote feeding modes, cell structural diversity, and classification of the protozoan phyla loukozoa, sulcozoa, and choanozoa},}\ }\href {\doibase 10.1016/j.ejop.2012.06.001} {\bibfield  {journal} {\bibinfo  {journal} {European Journal of Protistology}\ }\textbf {\bibinfo {volume} {49}},\ \bibinfo {pages} {115--178} (\bibinfo {year} {2013})}\BibitemShut {NoStop}%
	\bibitem [{\citenamefont {Gong}\ \emph {et~al.}(2021)\citenamefont {Gong}, \citenamefont {Rode}, \citenamefont {Gompper}, \citenamefont {Kaupp}, \citenamefont {Elgeti}, \citenamefont {Friedrich},\ and\ \citenamefont {Alvarez}}]{gong2021reconstruction}%
	\BibitemOpen
	\bibfield  {author} {\bibinfo {author} {\bibfnamefont {A.}~\bibnamefont {Gong}}, \bibinfo {author} {\bibfnamefont {S.}~\bibnamefont {Rode}}, \bibinfo {author} {\bibfnamefont {G.}~\bibnamefont {Gompper}}, \bibinfo {author} {\bibfnamefont {U.~B.}\ \bibnamefont {Kaupp}}, \bibinfo {author} {\bibfnamefont {J.}~\bibnamefont {Elgeti}}, \bibinfo {author} {\bibfnamefont {B.}~\bibnamefont {Friedrich}}, \ and\ \bibinfo {author} {\bibfnamefont {L.}~\bibnamefont {Alvarez}},\ }\bibfield  {title} {\enquote {\bibinfo {title} {Reconstruction of the three-dimensional beat pattern underlying swimming behaviors of sperm},}\ }\href@noop {} {\bibfield  {journal} {\bibinfo  {journal} {The European Physical Journal E}\ }\textbf {\bibinfo {volume} {44}},\ \bibinfo {pages} {87} (\bibinfo {year} {2021})}\BibitemShut {NoStop}%
	\bibitem [{\citenamefont {Cammann}\ \emph {et~al.}(2025{\natexlab{b}})\citenamefont {Cammann}, \citenamefont {Laeverenz-Schlogelhofer}, \citenamefont {Wan},\ and\ \citenamefont {Mazza}}]{cammann2025form}%
	\BibitemOpen
	\bibfield  {author} {\bibinfo {author} {\bibfnamefont {J.}~\bibnamefont {Cammann}}, \bibinfo {author} {\bibfnamefont {H.}~\bibnamefont {Laeverenz-Schlogelhofer}}, \bibinfo {author} {\bibfnamefont {K.~Y.}\ \bibnamefont {Wan}}, \ and\ \bibinfo {author} {\bibfnamefont {M.~G.}\ \bibnamefont {Mazza}},\ }\bibfield  {title} {\enquote {\bibinfo {title} {Form and function in biological filaments: a physicist’s review},}\ }\href@noop {} {\bibfield  {journal} {\bibinfo  {journal} {Philosophical Transactions A}\ }\textbf {\bibinfo {volume} {383}},\ \bibinfo {pages} {20240253} (\bibinfo {year} {2025}{\natexlab{b}})}\BibitemShut {NoStop}%
	\bibitem [{\citenamefont {Poon}, \citenamefont {J{\'e}kely},\ and\ \citenamefont {Wan}(2025)}]{poon2025dynamics}%
	\BibitemOpen
	\bibfield  {author} {\bibinfo {author} {\bibfnamefont {R.~N.}\ \bibnamefont {Poon}}, \bibinfo {author} {\bibfnamefont {G.}~\bibnamefont {J{\'e}kely}}, \ and\ \bibinfo {author} {\bibfnamefont {K.~Y.}\ \bibnamefont {Wan}},\ }\bibfield  {title} {\enquote {\bibinfo {title} {Dynamics and emergence of metachronal waves in the ciliary band of a metazoan larva},}\ }\href@noop {} {\bibfield  {journal} {\bibinfo  {journal} {Science Advances}\ }\textbf {\bibinfo {volume} {11}},\ \bibinfo {pages} {eadw4067} (\bibinfo {year} {2025})}\BibitemShut {NoStop}%
	\bibitem [{\citenamefont {Gueron}\ \emph {et~al.}(1997)\citenamefont {Gueron}, \citenamefont {Levit-Gurevich}, \citenamefont {Liron},\ and\ \citenamefont {Blum}}]{Gueron1997}%
	\BibitemOpen
	\bibfield  {author} {\bibinfo {author} {\bibfnamefont {S.}~\bibnamefont {Gueron}}, \bibinfo {author} {\bibfnamefont {K.}~\bibnamefont {Levit-Gurevich}}, \bibinfo {author} {\bibfnamefont {N.}~\bibnamefont {Liron}}, \ and\ \bibinfo {author} {\bibfnamefont {J.~J.}\ \bibnamefont {Blum}},\ }\bibfield  {title} {\enquote {\bibinfo {title} {Cilia internal mechanism and metachronal coordination as the result of hydrodynamical coupling},}\ }\href {\doibase 10.1073/pnas.94.12.6001} {\bibfield  {journal} {\bibinfo  {journal} {Proceedings of the National Academy of Sciences of the United States of America}\ }\textbf {\bibinfo {volume} {94}},\ \bibinfo {pages} {6001--6006} (\bibinfo {year} {1997})}\BibitemShut {NoStop}%
	\bibitem [{\citenamefont {Elgeti}\ and\ \citenamefont {Gompper}(2013{\natexlab{a}})}]{Elgeti2013}%
	\BibitemOpen
	\bibfield  {author} {\bibinfo {author} {\bibfnamefont {J.}~\bibnamefont {Elgeti}}\ and\ \bibinfo {author} {\bibfnamefont {G.}~\bibnamefont {Gompper}},\ }\bibfield  {title} {\enquote {\bibinfo {title} {Emergence of metachronal waves in cilia arrays},}\ }\href {\doibase 10.1073/pnas.1218869110} {\bibfield  {journal} {\bibinfo  {journal} {Proceedings of the National Academy of Sciences of the United States of America}\ }\textbf {\bibinfo {volume} {110}},\ \bibinfo {pages} {4470--4475} (\bibinfo {year} {2013}{\natexlab{a}})}\BibitemShut {NoStop}%
	\bibitem [{\citenamefont {Faubel}\ \emph {et~al.}(2016)\citenamefont {Faubel}, \citenamefont {Westendorf}, \citenamefont {Bodenschatz},\ and\ \citenamefont {Eichele}}]{Faubel2016}%
	\BibitemOpen
	\bibfield  {author} {\bibinfo {author} {\bibfnamefont {R.}~\bibnamefont {Faubel}}, \bibinfo {author} {\bibfnamefont {C.}~\bibnamefont {Westendorf}}, \bibinfo {author} {\bibfnamefont {E.}~\bibnamefont {Bodenschatz}}, \ and\ \bibinfo {author} {\bibfnamefont {G.}~\bibnamefont {Eichele}},\ }\bibfield  {title} {\enquote {\bibinfo {title} {Cilia-based flow network in the brain ventricles},}\ }\href {\doibase 10.1126/science.aae0450} {\bibfield  {journal} {\bibinfo  {journal} {Science}\ }\textbf {\bibinfo {volume} {353}},\ \bibinfo {pages} {176--178} (\bibinfo {year} {2016})}\BibitemShut {NoStop}%
	\bibitem [{\citenamefont {Meunier}\ and\ \citenamefont {Azimzadeh}(2016)}]{Meunier2016}%
	\BibitemOpen
	\bibfield  {author} {\bibinfo {author} {\bibfnamefont {A.}~\bibnamefont {Meunier}}\ and\ \bibinfo {author} {\bibfnamefont {J.}~\bibnamefont {Azimzadeh}},\ }\bibfield  {title} {\enquote {\bibinfo {title} {Multiciliated cells in animals},}\ }\href {\doibase 10.1101/cshperspect.a028233} {\bibfield  {journal} {\bibinfo  {journal} {Cold Spring Harbor Perspectives in Biology}\ }\textbf {\bibinfo {volume} {8}},\ \bibinfo {pages} {a028233} (\bibinfo {year} {2016})}\BibitemShut {NoStop}%
	\bibitem [{\citenamefont {Brooks}\ and\ \citenamefont {Wallingford}(2014)}]{Brooks2014}%
	\BibitemOpen
	\bibfield  {author} {\bibinfo {author} {\bibfnamefont {E.~R.}\ \bibnamefont {Brooks}}\ and\ \bibinfo {author} {\bibfnamefont {J.~B.}\ \bibnamefont {Wallingford}},\ }\bibfield  {title} {\enquote {\bibinfo {title} {Multiciliated cells},}\ }\href {\doibase 10.1016/j.cub.2014.08.047} {\bibfield  {journal} {\bibinfo  {journal} {Current Biology}\ }\textbf {\bibinfo {volume} {24}},\ \bibinfo {pages} {R973--R982} (\bibinfo {year} {2014})}\BibitemShut {NoStop}%
	\bibitem [{\citenamefont {Poon}\ \emph {et~al.}(2023)\citenamefont {Poon}, \citenamefont {Westwood}, \citenamefont {Laeverenz-Schlogelhofer}, \citenamefont {Brodrick}, \citenamefont {Craggs}, \citenamefont {Keaveny}, \citenamefont {Jékely},\ and\ \citenamefont {Wan}}]{Poon2023}%
	\BibitemOpen
	\bibfield  {author} {\bibinfo {author} {\bibfnamefont {R.~N.}\ \bibnamefont {Poon}}, \bibinfo {author} {\bibfnamefont {T.~A.}\ \bibnamefont {Westwood}}, \bibinfo {author} {\bibfnamefont {H.}~\bibnamefont {Laeverenz-Schlogelhofer}}, \bibinfo {author} {\bibfnamefont {E.}~\bibnamefont {Brodrick}}, \bibinfo {author} {\bibfnamefont {J.}~\bibnamefont {Craggs}}, \bibinfo {author} {\bibfnamefont {E.~E.}\ \bibnamefont {Keaveny}}, \bibinfo {author} {\bibfnamefont {G.}~\bibnamefont {Jékely}}, \ and\ \bibinfo {author} {\bibfnamefont {K.~Y.}\ \bibnamefont {Wan}},\ }\bibfield  {title} {\enquote {\bibinfo {title} {Ciliary propulsion and metachronal coordination in reef coral larvae},}\ }\href {\doibase 10.1103/PhysRevResearch.5.L042037} {\bibfield  {journal} {\bibinfo  {journal} {Physical Review Research}\ }\textbf {\bibinfo {volume} {5}},\ \bibinfo {pages} {L042037} (\bibinfo {year} {2023})}\BibitemShut {NoStop}%
	\bibitem [{\citenamefont {Yadav}\ \emph {et~al.}(2024)\citenamefont {Yadav}, \citenamefont {Khatri}, \citenamefont {Soni}, \citenamefont {Khetan},\ and\ \citenamefont {Athale}}]{yadav2024wave}%
	\BibitemOpen
	\bibfield  {author} {\bibinfo {author} {\bibfnamefont {S.~A.}\ \bibnamefont {Yadav}}, \bibinfo {author} {\bibfnamefont {D.}~\bibnamefont {Khatri}}, \bibinfo {author} {\bibfnamefont {A.}~\bibnamefont {Soni}}, \bibinfo {author} {\bibfnamefont {N.}~\bibnamefont {Khetan}}, \ and\ \bibinfo {author} {\bibfnamefont {C.~A.}\ \bibnamefont {Athale}},\ }\bibfield  {title} {\enquote {\bibinfo {title} {Wave-like oscillations of clamped microtubules driven by collective dynein transport},}\ }\href@noop {} {\bibfield  {journal} {\bibinfo  {journal} {Biophysical Journal}\ }\textbf {\bibinfo {volume} {123}},\ \bibinfo {pages} {509--524} (\bibinfo {year} {2024})}\BibitemShut {NoStop}%
	\bibitem [{\citenamefont {Moreau}\ \emph {et~al.}(2024)\citenamefont {Moreau}, \citenamefont {Walker}, \citenamefont {Poon}, \citenamefont {Soto}, \citenamefont {Goldman}, \citenamefont {Gaffney},\ and\ \citenamefont {Wan}}]{moreau2024minimal}%
	\BibitemOpen
	\bibfield  {author} {\bibinfo {author} {\bibfnamefont {C.}~\bibnamefont {Moreau}}, \bibinfo {author} {\bibfnamefont {B.~J.}\ \bibnamefont {Walker}}, \bibinfo {author} {\bibfnamefont {R.~N.}\ \bibnamefont {Poon}}, \bibinfo {author} {\bibfnamefont {D.}~\bibnamefont {Soto}}, \bibinfo {author} {\bibfnamefont {D.~I.}\ \bibnamefont {Goldman}}, \bibinfo {author} {\bibfnamefont {E.~A.}\ \bibnamefont {Gaffney}}, \ and\ \bibinfo {author} {\bibfnamefont {K.~Y.}\ \bibnamefont {Wan}},\ }\bibfield  {title} {\enquote {\bibinfo {title} {Minimal design of a synthetic cilium},}\ }\href@noop {} {\bibfield  {journal} {\bibinfo  {journal} {Physical Review Research}\ }\textbf {\bibinfo {volume} {6}},\ \bibinfo {pages} {L042061} (\bibinfo {year} {2024})}\BibitemShut {NoStop}%
	\bibitem [{\citenamefont {Tiwari}, \citenamefont {Parmananda},\ and\ \citenamefont {Chelakkot}(2020)}]{tiwari2020periodic}%
	\BibitemOpen
	\bibfield  {author} {\bibinfo {author} {\bibfnamefont {I.}~\bibnamefont {Tiwari}}, \bibinfo {author} {\bibfnamefont {P.}~\bibnamefont {Parmananda}}, \ and\ \bibinfo {author} {\bibfnamefont {R.}~\bibnamefont {Chelakkot}},\ }\bibfield  {title} {\enquote {\bibinfo {title} {Periodic oscillations in a string of camphor infused disks},}\ }\href@noop {} {\bibfield  {journal} {\bibinfo  {journal} {Soft Matter}\ }\textbf {\bibinfo {volume} {16}},\ \bibinfo {pages} {10334--10344} (\bibinfo {year} {2020})}\BibitemShut {NoStop}%
	\bibitem [{\citenamefont {Nishiguchi}\ \emph {et~al.}(2018)\citenamefont {Nishiguchi}, \citenamefont {Iwasawa}, \citenamefont {Jiang},\ and\ \citenamefont {Sano}}]{nishiguchi2018flagellar}%
	\BibitemOpen
	\bibfield  {author} {\bibinfo {author} {\bibfnamefont {D.}~\bibnamefont {Nishiguchi}}, \bibinfo {author} {\bibfnamefont {J.}~\bibnamefont {Iwasawa}}, \bibinfo {author} {\bibfnamefont {H.-R.}\ \bibnamefont {Jiang}}, \ and\ \bibinfo {author} {\bibfnamefont {M.}~\bibnamefont {Sano}},\ }\bibfield  {title} {\enquote {\bibinfo {title} {Flagellar dynamics of chains of active janus particles fueled by an ac electric field},}\ }\href@noop {} {\bibfield  {journal} {\bibinfo  {journal} {New Journal of Physics}\ }\textbf {\bibinfo {volume} {20}},\ \bibinfo {pages} {015002} (\bibinfo {year} {2018})}\BibitemShut {NoStop}%
	\bibitem [{\citenamefont {Zheng}\ \emph {et~al.}(2023)\citenamefont {Zheng}, \citenamefont {Brandenbourger}, \citenamefont {Robinet}, \citenamefont {Schall}, \citenamefont {Lerner},\ and\ \citenamefont {Coulais}}]{zheng2023self}%
	\BibitemOpen
	\bibfield  {author} {\bibinfo {author} {\bibfnamefont {E.}~\bibnamefont {Zheng}}, \bibinfo {author} {\bibfnamefont {M.}~\bibnamefont {Brandenbourger}}, \bibinfo {author} {\bibfnamefont {L.}~\bibnamefont {Robinet}}, \bibinfo {author} {\bibfnamefont {P.}~\bibnamefont {Schall}}, \bibinfo {author} {\bibfnamefont {E.}~\bibnamefont {Lerner}}, \ and\ \bibinfo {author} {\bibfnamefont {C.}~\bibnamefont {Coulais}},\ }\bibfield  {title} {\enquote {\bibinfo {title} {Self-oscillation and synchronization transitions in elastoactive structures},}\ }\href@noop {} {\bibfield  {journal} {\bibinfo  {journal} {Physical Review Letters}\ }\textbf {\bibinfo {volume} {130}},\ \bibinfo {pages} {178202} (\bibinfo {year} {2023})}\BibitemShut {NoStop}%
	\bibitem [{\citenamefont {Xu}\ \emph {et~al.}(2024)\citenamefont {Xu}, \citenamefont {Qin}, \citenamefont {Tang}, \citenamefont {Gao}, \citenamefont {Zhou}, \citenamefont {Chen}, \citenamefont {Zhang},\ and\ \citenamefont {Tian}}]{xu2024constrained}%
	\BibitemOpen
	\bibfield  {author} {\bibinfo {author} {\bibfnamefont {T.-l.}\ \bibnamefont {Xu}}, \bibinfo {author} {\bibfnamefont {C.-r.}\ \bibnamefont {Qin}}, \bibinfo {author} {\bibfnamefont {B.}~\bibnamefont {Tang}}, \bibinfo {author} {\bibfnamefont {J.-c.}\ \bibnamefont {Gao}}, \bibinfo {author} {\bibfnamefont {J.}~\bibnamefont {Zhou}}, \bibinfo {author} {\bibfnamefont {K.}~\bibnamefont {Chen}}, \bibinfo {author} {\bibfnamefont {T.~H.}\ \bibnamefont {Zhang}}, \ and\ \bibinfo {author} {\bibfnamefont {W.-d.}\ \bibnamefont {Tian}},\ }\bibfield  {title} {\enquote {\bibinfo {title} {Constrained motion of self-propelling eccentric disks linked by a spring},}\ }\href@noop {} {\bibfield  {journal} {\bibinfo  {journal} {The Journal of Chemical Physics}\ }\textbf {\bibinfo {volume} {161}} (\bibinfo {year} {2024})}\BibitemShut {NoStop}%
	\bibitem [{\citenamefont {Dreyfus}\ \emph {et~al.}(2005)\citenamefont {Dreyfus}, \citenamefont {Baudry}, \citenamefont {Roper}, \citenamefont {Fermigier}, \citenamefont {Stone},\ and\ \citenamefont {Bibette}}]{Dreyfus2005}%
	\BibitemOpen
	\bibfield  {author} {\bibinfo {author} {\bibfnamefont {R.}~\bibnamefont {Dreyfus}}, \bibinfo {author} {\bibfnamefont {J.}~\bibnamefont {Baudry}}, \bibinfo {author} {\bibfnamefont {M.~L.}\ \bibnamefont {Roper}}, \bibinfo {author} {\bibfnamefont {M.}~\bibnamefont {Fermigier}}, \bibinfo {author} {\bibfnamefont {H.~A.}\ \bibnamefont {Stone}}, \ and\ \bibinfo {author} {\bibfnamefont {J.}~\bibnamefont {Bibette}},\ }\bibfield  {title} {\enquote {\bibinfo {title} {Microscopic artificial swimmers},}\ }\href {\doibase 10.1038/nature04090} {\bibfield  {journal} {\bibinfo  {journal} {Nature 2005 437:7060}\ }\textbf {\bibinfo {volume} {437}},\ \bibinfo {pages} {862--865} (\bibinfo {year} {2005})}\BibitemShut {NoStop}%
	\bibitem [{\citenamefont {Alvarez}\ \emph {et~al.}(2014)\citenamefont {Alvarez}, \citenamefont {Friedrich}, \citenamefont {Gompper},\ and\ \citenamefont {Kaupp}}]{alvarez2014computational}%
	\BibitemOpen
	\bibfield  {author} {\bibinfo {author} {\bibfnamefont {L.}~\bibnamefont {Alvarez}}, \bibinfo {author} {\bibfnamefont {B.~M.}\ \bibnamefont {Friedrich}}, \bibinfo {author} {\bibfnamefont {G.}~\bibnamefont {Gompper}}, \ and\ \bibinfo {author} {\bibfnamefont {U.~B.}\ \bibnamefont {Kaupp}},\ }\bibfield  {title} {\enquote {\bibinfo {title} {The computational sperm cell},}\ }\href@noop {} {\bibfield  {journal} {\bibinfo  {journal} {Trends in cell biology}\ }\textbf {\bibinfo {volume} {24}},\ \bibinfo {pages} {198--207} (\bibinfo {year} {2014})}\BibitemShut {NoStop}%
	\bibitem [{\citenamefont {Caprini}\ \emph {et~al.}(2025)\citenamefont {Caprini}, \citenamefont {Abdoli}, \citenamefont {Marconi},\ and\ \citenamefont {Löwen}}]{Caprini2025spontaneous}%
	\BibitemOpen
	\bibfield  {author} {\bibinfo {author} {\bibfnamefont {L.}~\bibnamefont {Caprini}}, \bibinfo {author} {\bibfnamefont {I.}~\bibnamefont {Abdoli}}, \bibinfo {author} {\bibfnamefont {U.~M.~B.}\ \bibnamefont {Marconi}}, \ and\ \bibinfo {author} {\bibfnamefont {H.}~\bibnamefont {Löwen}},\ }\bibfield  {title} {\enquote {\bibinfo {title} {Spontaneous self-wrapping in chiral active polymers},}\ }\href {\doibase 10.1016/j.newton.2025.100253} {\bibfield  {journal} {\bibinfo  {journal} {Newton}\ }\textbf {\bibinfo {volume} {1}},\ \bibinfo {pages} {100253} (\bibinfo {year} {2025})}\BibitemShut {NoStop}%
	\bibitem [{\citenamefont {Anand}(2024)}]{anand2024computer}%
	\BibitemOpen
	\bibfield  {author} {\bibinfo {author} {\bibfnamefont {S.~K.}\ \bibnamefont {Anand}},\ }\bibfield  {title} {\enquote {\bibinfo {title} {A computer simulation study of a chiral active ring polymer},}\ }\href@noop {} {\bibfield  {journal} {\bibinfo  {journal} {The Journal of Chemical Physics}\ }\textbf {\bibinfo {volume} {161}} (\bibinfo {year} {2024})}\BibitemShut {NoStop}%
	\bibitem [{\citenamefont {Winkler}\ and\ \citenamefont {Gompper}(2020{\natexlab{b}})}]{winkler2020physics}%
	\BibitemOpen
	\bibfield  {author} {\bibinfo {author} {\bibfnamefont {R.~G.}\ \bibnamefont {Winkler}}\ and\ \bibinfo {author} {\bibfnamefont {G.}~\bibnamefont {Gompper}},\ }\bibfield  {title} {\enquote {\bibinfo {title} {The physics of active polymers and filaments},}\ }\href@noop {} {\bibfield  {journal} {\bibinfo  {journal} {The journal of chemical physics}\ }\textbf {\bibinfo {volume} {153}} (\bibinfo {year} {2020}{\natexlab{b}})}\BibitemShut {NoStop}%
	\bibitem [{\citenamefont {Eisenstecken}, \citenamefont {Gompper},\ and\ \citenamefont {Winkler}(2016)}]{eisenstecken2016conformational}%
	\BibitemOpen
	\bibfield  {author} {\bibinfo {author} {\bibfnamefont {T.}~\bibnamefont {Eisenstecken}}, \bibinfo {author} {\bibfnamefont {G.}~\bibnamefont {Gompper}}, \ and\ \bibinfo {author} {\bibfnamefont {R.~G.}\ \bibnamefont {Winkler}},\ }\bibfield  {title} {\enquote {\bibinfo {title} {Conformational properties of active semiflexible polymers},}\ }\href@noop {} {\bibfield  {journal} {\bibinfo  {journal} {Polymers}\ }\textbf {\bibinfo {volume} {8}},\ \bibinfo {pages} {304} (\bibinfo {year} {2016})}\BibitemShut {NoStop}%
	\bibitem [{\citenamefont {Kaiser}\ and\ \citenamefont {L{\"o}wen}(2014)}]{kaiser2014unusual}%
	\BibitemOpen
	\bibfield  {author} {\bibinfo {author} {\bibfnamefont {A.}~\bibnamefont {Kaiser}}\ and\ \bibinfo {author} {\bibfnamefont {H.}~\bibnamefont {L{\"o}wen}},\ }\bibfield  {title} {\enquote {\bibinfo {title} {Unusual swelling of a polymer in a bacterial bath},}\ }\href@noop {} {\bibfield  {journal} {\bibinfo  {journal} {The Journal of chemical physics}\ }\textbf {\bibinfo {volume} {141}} (\bibinfo {year} {2014})}\BibitemShut {NoStop}%
	\bibitem [{\citenamefont {Ghosh}\ and\ \citenamefont {Gov}(2014)}]{ghosh2014dynamics}%
	\BibitemOpen
	\bibfield  {author} {\bibinfo {author} {\bibfnamefont {A.}~\bibnamefont {Ghosh}}\ and\ \bibinfo {author} {\bibfnamefont {N.~S.}\ \bibnamefont {Gov}},\ }\bibfield  {title} {\enquote {\bibinfo {title} {Dynamics of active semiflexible polymers},}\ }\href@noop {} {\bibfield  {journal} {\bibinfo  {journal} {Biophysical journal}\ }\textbf {\bibinfo {volume} {107}},\ \bibinfo {pages} {1065--1073} (\bibinfo {year} {2014})}\BibitemShut {NoStop}%
	\bibitem [{\citenamefont {Ma}\ \emph {et~al.}(2014)\citenamefont {Ma}, \citenamefont {Klindt}, \citenamefont {Riedel-Kruse}, \citenamefont {Jülicher},\ and\ \citenamefont {Friedrich}}]{Ma2014}%
	\BibitemOpen
	\bibfield  {author} {\bibinfo {author} {\bibfnamefont {R.}~\bibnamefont {Ma}}, \bibinfo {author} {\bibfnamefont {G.~S.}\ \bibnamefont {Klindt}}, \bibinfo {author} {\bibfnamefont {I.~H.}\ \bibnamefont {Riedel-Kruse}}, \bibinfo {author} {\bibfnamefont {F.}~\bibnamefont {Jülicher}}, \ and\ \bibinfo {author} {\bibfnamefont {B.~M.}\ \bibnamefont {Friedrich}},\ }\bibfield  {title} {\enquote {\bibinfo {title} {Active phase and amplitude fluctuations of flagellar beating},}\ }\href {\doibase 10.1103/PhysRevLett.113.048101} {\bibfield  {journal} {\bibinfo  {journal} {Physical Review Letters}\ }\textbf {\bibinfo {volume} {113}},\ \bibinfo {pages} {048101} (\bibinfo {year} {2014})}\BibitemShut {NoStop}%
	\bibitem [{\citenamefont {Ganai}, \citenamefont {Sengupta},\ and\ \citenamefont {Menon}(2014)}]{ganai2014chromosome}%
	\BibitemOpen
	\bibfield  {author} {\bibinfo {author} {\bibfnamefont {N.}~\bibnamefont {Ganai}}, \bibinfo {author} {\bibfnamefont {S.}~\bibnamefont {Sengupta}}, \ and\ \bibinfo {author} {\bibfnamefont {G.~I.}\ \bibnamefont {Menon}},\ }\bibfield  {title} {\enquote {\bibinfo {title} {Chromosome positioning from activity-based segregation},}\ }\href@noop {} {\bibfield  {journal} {\bibinfo  {journal} {Nucleic acids research}\ }\textbf {\bibinfo {volume} {42}},\ \bibinfo {pages} {4145--4159} (\bibinfo {year} {2014})}\BibitemShut {NoStop}%
	\bibitem [{\citenamefont {Anand}\ and\ \citenamefont {Singh}(2020)}]{anand2020conformation}%
	\BibitemOpen
	\bibfield  {author} {\bibinfo {author} {\bibfnamefont {S.~K.}\ \bibnamefont {Anand}}\ and\ \bibinfo {author} {\bibfnamefont {S.~P.}\ \bibnamefont {Singh}},\ }\bibfield  {title} {\enquote {\bibinfo {title} {Conformation and dynamics of a self-avoiding active flexible polymer},}\ }\href@noop {} {\bibfield  {journal} {\bibinfo  {journal} {Physical Review E}\ }\textbf {\bibinfo {volume} {101}},\ \bibinfo {pages} {030501} (\bibinfo {year} {2020})}\BibitemShut {NoStop}%
	\bibitem [{\citenamefont {Heeremans}\ \emph {et~al.}(2022)\citenamefont {Heeremans}, \citenamefont {Deblais}, \citenamefont {Bonn},\ and\ \citenamefont {Woutersen}}]{heeremans2022chromatographic}%
	\BibitemOpen
	\bibfield  {author} {\bibinfo {author} {\bibfnamefont {T.}~\bibnamefont {Heeremans}}, \bibinfo {author} {\bibfnamefont {A.}~\bibnamefont {Deblais}}, \bibinfo {author} {\bibfnamefont {D.}~\bibnamefont {Bonn}}, \ and\ \bibinfo {author} {\bibfnamefont {S.}~\bibnamefont {Woutersen}},\ }\bibfield  {title} {\enquote {\bibinfo {title} {Chromatographic separation of active polymer--like worm mixtures by contour length and activity},}\ }\href@noop {} {\bibfield  {journal} {\bibinfo  {journal} {Science Advances}\ }\textbf {\bibinfo {volume} {8}},\ \bibinfo {pages} {eabj7918} (\bibinfo {year} {2022})}\BibitemShut {NoStop}%
	\bibitem [{\citenamefont {Biswas}\ \emph {et~al.}(2017)\citenamefont {Biswas}, \citenamefont {Manna}, \citenamefont {Laskar}, \citenamefont {Kumar}, \citenamefont {Adhikari},\ and\ \citenamefont {Kumaraswamy}}]{biswas2017linking}%
	\BibitemOpen
	\bibfield  {author} {\bibinfo {author} {\bibfnamefont {B.}~\bibnamefont {Biswas}}, \bibinfo {author} {\bibfnamefont {R.~K.}\ \bibnamefont {Manna}}, \bibinfo {author} {\bibfnamefont {A.}~\bibnamefont {Laskar}}, \bibinfo {author} {\bibfnamefont {P.~S.}\ \bibnamefont {Kumar}}, \bibinfo {author} {\bibfnamefont {R.}~\bibnamefont {Adhikari}}, \ and\ \bibinfo {author} {\bibfnamefont {G.}~\bibnamefont {Kumaraswamy}},\ }\bibfield  {title} {\enquote {\bibinfo {title} {Linking catalyst-coated isotropic colloids into “active” flexible chains enhances their diffusivity},}\ }\href@noop {} {\bibfield  {journal} {\bibinfo  {journal} {ACS nano}\ }\textbf {\bibinfo {volume} {11}},\ \bibinfo {pages} {10025--10031} (\bibinfo {year} {2017})}\BibitemShut {NoStop}%
	\bibitem [{\citenamefont {Maurya}, \citenamefont {Anand},\ and\ \citenamefont {Singh}(2025)}]{maurya2025characteristic}%
	\BibitemOpen
	\bibfield  {author} {\bibinfo {author} {\bibfnamefont {P.}~\bibnamefont {Maurya}}, \bibinfo {author} {\bibfnamefont {S.}~\bibnamefont {Anand}}, \ and\ \bibinfo {author} {\bibfnamefont {S.~P.}\ \bibnamefont {Singh}},\ }\bibfield  {title} {\enquote {\bibinfo {title} {Characteristic features of an active polar filament pushing a load},}\ }\href@noop {} {\bibfield  {journal} {\bibinfo  {journal} {SciPost Physics}\ }\textbf {\bibinfo {volume} {18}},\ \bibinfo {pages} {189} (\bibinfo {year} {2025})}\BibitemShut {NoStop}%
	\bibitem [{\citenamefont {Vliegenthart}\ \emph {et~al.}(2020)\citenamefont {Vliegenthart}, \citenamefont {Ravichandran}, \citenamefont {Ripoll}, \citenamefont {Auth},\ and\ \citenamefont {Gompper}}]{vliegenthart2020filamentous}%
	\BibitemOpen
	\bibfield  {author} {\bibinfo {author} {\bibfnamefont {G.~A.}\ \bibnamefont {Vliegenthart}}, \bibinfo {author} {\bibfnamefont {A.}~\bibnamefont {Ravichandran}}, \bibinfo {author} {\bibfnamefont {M.}~\bibnamefont {Ripoll}}, \bibinfo {author} {\bibfnamefont {T.}~\bibnamefont {Auth}}, \ and\ \bibinfo {author} {\bibfnamefont {G.}~\bibnamefont {Gompper}},\ }\bibfield  {title} {\enquote {\bibinfo {title} {Filamentous active matter: Band formation, bending, buckling, and defects},}\ }\href@noop {} {\bibfield  {journal} {\bibinfo  {journal} {Science advances}\ }\textbf {\bibinfo {volume} {6}},\ \bibinfo {pages} {eaaw9975} (\bibinfo {year} {2020})}\BibitemShut {NoStop}%
	\bibitem [{\citenamefont {Anand}(2026)}]{anand2026polymer}%
	\BibitemOpen
	\bibfield  {author} {\bibinfo {author} {\bibfnamefont {S.~K.}\ \bibnamefont {Anand}},\ }\bibfield  {title} {\enquote {\bibinfo {title} {Polymer rigidity controls conformational response to deformation-dependent nonreciprocal interactions},}\ }\href@noop {} {\bibfield  {journal} {\bibinfo  {journal} {arXiv preprint arXiv:2611.15183}\ } (\bibinfo {year} {2026})}\BibitemShut {NoStop}%
	\bibitem [{\citenamefont {Isele-Holder}, \citenamefont {Elgeti},\ and\ \citenamefont {Gompper}(2015)}]{isele2015self}%
	\BibitemOpen
	\bibfield  {author} {\bibinfo {author} {\bibfnamefont {R.~E.}\ \bibnamefont {Isele-Holder}}, \bibinfo {author} {\bibfnamefont {J.}~\bibnamefont {Elgeti}}, \ and\ \bibinfo {author} {\bibfnamefont {G.}~\bibnamefont {Gompper}},\ }\bibfield  {title} {\enquote {\bibinfo {title} {Self-propelled worm-like filaments: spontaneous spiral formation, structure, and dynamics},}\ }\href@noop {} {\bibfield  {journal} {\bibinfo  {journal} {Soft matter}\ }\textbf {\bibinfo {volume} {11}},\ \bibinfo {pages} {7181--7190} (\bibinfo {year} {2015})}\BibitemShut {NoStop}%
	\bibitem [{\citenamefont {Anand}\ and\ \citenamefont {Singh}(2018)}]{anand2018structure}%
	\BibitemOpen
	\bibfield  {author} {\bibinfo {author} {\bibfnamefont {S.~K.}\ \bibnamefont {Anand}}\ and\ \bibinfo {author} {\bibfnamefont {S.~P.}\ \bibnamefont {Singh}},\ }\bibfield  {title} {\enquote {\bibinfo {title} {Structure and dynamics of a self-propelled semiflexible filament},}\ }\href@noop {} {\bibfield  {journal} {\bibinfo  {journal} {Physical Review E}\ }\textbf {\bibinfo {volume} {98}},\ \bibinfo {pages} {042501} (\bibinfo {year} {2018})}\BibitemShut {NoStop}%
	\bibitem [{\citenamefont {Anand}, \citenamefont {Chelakkot},\ and\ \citenamefont {Singh}(2019)}]{anand2019beating}%
	\BibitemOpen
	\bibfield  {author} {\bibinfo {author} {\bibfnamefont {S.~K.}\ \bibnamefont {Anand}}, \bibinfo {author} {\bibfnamefont {R.}~\bibnamefont {Chelakkot}}, \ and\ \bibinfo {author} {\bibfnamefont {S.~P.}\ \bibnamefont {Singh}},\ }\bibfield  {title} {\enquote {\bibinfo {title} {Beating to rotational transition of a clamped active ribbon-like filament},}\ }\href@noop {} {\bibfield  {journal} {\bibinfo  {journal} {Soft matter}\ }\textbf {\bibinfo {volume} {15}},\ \bibinfo {pages} {7926--7933} (\bibinfo {year} {2019})}\BibitemShut {NoStop}%
	\bibitem [{\citenamefont {Chelakkot}\ \emph {et~al.}(2014)\citenamefont {Chelakkot}, \citenamefont {Gopinath}, \citenamefont {Mahadevan},\ and\ \citenamefont {Hagan}}]{chelakkot2014flagellar}%
	\BibitemOpen
	\bibfield  {author} {\bibinfo {author} {\bibfnamefont {R.}~\bibnamefont {Chelakkot}}, \bibinfo {author} {\bibfnamefont {A.}~\bibnamefont {Gopinath}}, \bibinfo {author} {\bibfnamefont {L.}~\bibnamefont {Mahadevan}}, \ and\ \bibinfo {author} {\bibfnamefont {M.~F.}\ \bibnamefont {Hagan}},\ }\bibfield  {title} {\enquote {\bibinfo {title} {Flagellar dynamics of a connected chain of active, polar, brownian particles},}\ }\href@noop {} {\bibfield  {journal} {\bibinfo  {journal} {Journal of The Royal Society Interface}\ }\textbf {\bibinfo {volume} {11}},\ \bibinfo {pages} {20130884} (\bibinfo {year} {2014})}\BibitemShut {NoStop}%
	\bibitem [{\citenamefont {Fatehiboroujeni}, \citenamefont {Gopinath},\ and\ \citenamefont {Goyal}(2018)}]{fatehiboroujeni2018nonlinear}%
	\BibitemOpen
	\bibfield  {author} {\bibinfo {author} {\bibfnamefont {S.}~\bibnamefont {Fatehiboroujeni}}, \bibinfo {author} {\bibfnamefont {A.}~\bibnamefont {Gopinath}}, \ and\ \bibinfo {author} {\bibfnamefont {S.}~\bibnamefont {Goyal}},\ }\bibfield  {title} {\enquote {\bibinfo {title} {Nonlinear oscillations induced by follower forces in prestressed clamped rods subjected to drag},}\ }\href@noop {} {\bibfield  {journal} {\bibinfo  {journal} {Journal of Computational and Nonlinear Dynamics}\ }\textbf {\bibinfo {volume} {13}},\ \bibinfo {pages} {121005} (\bibinfo {year} {2018})}\BibitemShut {NoStop}%
	\bibitem [{\citenamefont {Philipps}, \citenamefont {Gompper},\ and\ \citenamefont {Winkler}(2022)}]{philipps2022tangentially}%
	\BibitemOpen
	\bibfield  {author} {\bibinfo {author} {\bibfnamefont {C.~A.}\ \bibnamefont {Philipps}}, \bibinfo {author} {\bibfnamefont {G.}~\bibnamefont {Gompper}}, \ and\ \bibinfo {author} {\bibfnamefont {R.~G.}\ \bibnamefont {Winkler}},\ }\bibfield  {title} {\enquote {\bibinfo {title} {Tangentially driven active polar linear polymers—an analytical study},}\ }\href@noop {} {\bibfield  {journal} {\bibinfo  {journal} {The Journal of Chemical Physics}\ }\textbf {\bibinfo {volume} {157}} (\bibinfo {year} {2022})}\BibitemShut {NoStop}%
	\bibitem [{\citenamefont {Saintillan}, \citenamefont {Shelley},\ and\ \citenamefont {Zidovska}(2018)}]{saintillan2018extensile}%
	\BibitemOpen
	\bibfield  {author} {\bibinfo {author} {\bibfnamefont {D.}~\bibnamefont {Saintillan}}, \bibinfo {author} {\bibfnamefont {M.~J.}\ \bibnamefont {Shelley}}, \ and\ \bibinfo {author} {\bibfnamefont {A.}~\bibnamefont {Zidovska}},\ }\bibfield  {title} {\enquote {\bibinfo {title} {Extensile motor activity drives coherent motions in a model of interphase chromatin},}\ }\href@noop {} {\bibfield  {journal} {\bibinfo  {journal} {Proceedings of the National Academy of Sciences}\ }\textbf {\bibinfo {volume} {115}},\ \bibinfo {pages} {11442--11447} (\bibinfo {year} {2018})}\BibitemShut {NoStop}%
	\bibitem [{\citenamefont {Elgeti}\ and\ \citenamefont {Gompper}(2013{\natexlab{b}})}]{elgeti2013emergence}%
	\BibitemOpen
	\bibfield  {author} {\bibinfo {author} {\bibfnamefont {J.}~\bibnamefont {Elgeti}}\ and\ \bibinfo {author} {\bibfnamefont {G.}~\bibnamefont {Gompper}},\ }\bibfield  {title} {\enquote {\bibinfo {title} {Emergence of metachronal waves in cilia arrays},}\ }\href@noop {} {\bibfield  {journal} {\bibinfo  {journal} {Proceedings of the National Academy of Sciences}\ }\textbf {\bibinfo {volume} {110}},\ \bibinfo {pages} {4470--4475} (\bibinfo {year} {2013}{\natexlab{b}})}\BibitemShut {NoStop}%
	\bibitem [{\citenamefont {Chelakkot}, \citenamefont {Hagan},\ and\ \citenamefont {Gopinath}(2021)}]{chelakkot2021synchronized}%
	\BibitemOpen
	\bibfield  {author} {\bibinfo {author} {\bibfnamefont {R.}~\bibnamefont {Chelakkot}}, \bibinfo {author} {\bibfnamefont {M.~F.}\ \bibnamefont {Hagan}}, \ and\ \bibinfo {author} {\bibfnamefont {A.}~\bibnamefont {Gopinath}},\ }\bibfield  {title} {\enquote {\bibinfo {title} {Synchronized oscillations, traveling waves, and jammed clusters induced by steric interactions in active filament arrays},}\ }\href@noop {} {\bibfield  {journal} {\bibinfo  {journal} {Soft matter}\ }\textbf {\bibinfo {volume} {17}},\ \bibinfo {pages} {1091--1104} (\bibinfo {year} {2021})}\BibitemShut {NoStop}%
	\bibitem [{\citenamefont {Kharayat}\ \emph {et~al.}(2025)\citenamefont {Kharayat}, \citenamefont {Purohit}, \citenamefont {Mahadevan}, \citenamefont {Gopinath},\ and\ \citenamefont {Chelakkot}}]{kharayat2025kinetically}%
	\BibitemOpen
	\bibfield  {author} {\bibinfo {author} {\bibfnamefont {S.}~\bibnamefont {Kharayat}}, \bibinfo {author} {\bibfnamefont {P.~K.}\ \bibnamefont {Purohit}}, \bibinfo {author} {\bibfnamefont {L.}~\bibnamefont {Mahadevan}}, \bibinfo {author} {\bibfnamefont {A.}~\bibnamefont {Gopinath}}, \ and\ \bibinfo {author} {\bibfnamefont {R.}~\bibnamefont {Chelakkot}},\ }\bibfield  {title} {\enquote {\bibinfo {title} {Kinetically arrested periodic clusters in active filament arrays},}\ }\href@noop {} {\bibfield  {journal} {\bibinfo  {journal} {Soft Matter}\ }\textbf {\bibinfo {volume} {21}},\ \bibinfo {pages} {4078--4092} (\bibinfo {year} {2025})}\BibitemShut {NoStop}%
	\bibitem [{\citenamefont {Chakrabarti}\ and\ \citenamefont {Saintillan}(2019)}]{chakrabarti2019spontaneous}%
	\BibitemOpen
	\bibfield  {author} {\bibinfo {author} {\bibfnamefont {B.}~\bibnamefont {Chakrabarti}}\ and\ \bibinfo {author} {\bibfnamefont {D.}~\bibnamefont {Saintillan}},\ }\bibfield  {title} {\enquote {\bibinfo {title} {Spontaneous oscillations, beating patterns, and hydrodynamics of active microfilaments},}\ }\href@noop {} {\bibfield  {journal} {\bibinfo  {journal} {Physical Review Fluids}\ }\textbf {\bibinfo {volume} {4}},\ \bibinfo {pages} {043102} (\bibinfo {year} {2019})}\BibitemShut {NoStop}%
	\bibitem [{\citenamefont {Pearl}, \citenamefont {Hoffmann},\ and\ \citenamefont {Mahadevan}(2026)}]{pearl2026posture}%
	\BibitemOpen
	\bibfield  {author} {\bibinfo {author} {\bibfnamefont {A.}~\bibnamefont {Pearl}}, \bibinfo {author} {\bibfnamefont {L.~A.}\ \bibnamefont {Hoffmann}}, \ and\ \bibinfo {author} {\bibfnamefont {L.}~\bibnamefont {Mahadevan}},\ }\bibfield  {title} {\enquote {\bibinfo {title} {Posture selection in active elastic filaments},}\ }\href@noop {} {\bibfield  {journal} {\bibinfo  {journal} {arXiv preprint arXiv:2609.17924}\ } (\bibinfo {year} {2026})}\BibitemShut {NoStop}%
	\bibitem [{\citenamefont {Clarke}, \citenamefont {Hwang},\ and\ \citenamefont {Keaveny}(2025)}]{clarke2025structural}%
	\BibitemOpen
	\bibfield  {author} {\bibinfo {author} {\bibfnamefont {B.}~\bibnamefont {Clarke}}, \bibinfo {author} {\bibfnamefont {Y.}~\bibnamefont {Hwang}}, \ and\ \bibinfo {author} {\bibfnamefont {E.~E.}\ \bibnamefont {Keaveny}},\ }\bibfield  {title} {\enquote {\bibinfo {title} {Structural anisotropy stabilises asymmetric beating in instability driven filaments},}\ }\href@noop {} {\bibfield  {journal} {\bibinfo  {journal} {arXiv preprint arXiv:2502.17140}\ } (\bibinfo {year} {2025})}\BibitemShut {NoStop}%
	\bibitem [{\citenamefont {Han}\ and\ \citenamefont {Peskin}(2018)}]{han2018spontaneous}%
	\BibitemOpen
	\bibfield  {author} {\bibinfo {author} {\bibfnamefont {J.}~\bibnamefont {Han}}\ and\ \bibinfo {author} {\bibfnamefont {C.~S.}\ \bibnamefont {Peskin}},\ }\bibfield  {title} {\enquote {\bibinfo {title} {Spontaneous oscillation and fluid--structure interaction of cilia},}\ }\href@noop {} {\bibfield  {journal} {\bibinfo  {journal} {Proceedings of the National Academy of Sciences}\ }\textbf {\bibinfo {volume} {115}},\ \bibinfo {pages} {4417--4422} (\bibinfo {year} {2018})}\BibitemShut {NoStop}%
	\bibitem [{\citenamefont {Clarke}, \citenamefont {Hwang},\ and\ \citenamefont {Keaveny}(2024)}]{clarke2024bifurcations}%
	\BibitemOpen
	\bibfield  {author} {\bibinfo {author} {\bibfnamefont {B.}~\bibnamefont {Clarke}}, \bibinfo {author} {\bibfnamefont {Y.}~\bibnamefont {Hwang}}, \ and\ \bibinfo {author} {\bibfnamefont {E.~E.}\ \bibnamefont {Keaveny}},\ }\bibfield  {title} {\enquote {\bibinfo {title} {Bifurcations and nonlinear dynamics of the follower force model for active filaments},}\ }\href@noop {} {\bibfield  {journal} {\bibinfo  {journal} {Physical Review Fluids}\ }\textbf {\bibinfo {volume} {9}},\ \bibinfo {pages} {073101} (\bibinfo {year} {2024})}\BibitemShut {NoStop}%
	\bibitem [{\citenamefont {Sartori}\ \emph {et~al.}(2016)\citenamefont {Sartori}, \citenamefont {Geyer}, \citenamefont {Scholich}, \citenamefont {J{\"u}licher},\ and\ \citenamefont {Howard}}]{sartori2016dynamic}%
	\BibitemOpen
	\bibfield  {author} {\bibinfo {author} {\bibfnamefont {P.}~\bibnamefont {Sartori}}, \bibinfo {author} {\bibfnamefont {V.~F.}\ \bibnamefont {Geyer}}, \bibinfo {author} {\bibfnamefont {A.}~\bibnamefont {Scholich}}, \bibinfo {author} {\bibfnamefont {F.}~\bibnamefont {J{\"u}licher}}, \ and\ \bibinfo {author} {\bibfnamefont {J.}~\bibnamefont {Howard}},\ }\bibfield  {title} {\enquote {\bibinfo {title} {Dynamic curvature regulation accounts for the symmetric and asymmetric beats of chlamydomonas flagella},}\ }\href@noop {} {\bibfield  {journal} {\bibinfo  {journal} {Elife}\ }\textbf {\bibinfo {volume} {5}},\ \bibinfo {pages} {e13258} (\bibinfo {year} {2016})}\BibitemShut {NoStop}%
	\bibitem [{\citenamefont {Ding}\ \emph {et~al.}(2014)\citenamefont {Ding}, \citenamefont {Nawroth}, \citenamefont {McFall-Ngai},\ and\ \citenamefont {Kanso}}]{Ding2014}%
	\BibitemOpen
	\bibfield  {author} {\bibinfo {author} {\bibfnamefont {Y.}~\bibnamefont {Ding}}, \bibinfo {author} {\bibfnamefont {J.~C.}\ \bibnamefont {Nawroth}}, \bibinfo {author} {\bibfnamefont {M.~J.}\ \bibnamefont {McFall-Ngai}}, \ and\ \bibinfo {author} {\bibfnamefont {E.}~\bibnamefont {Kanso}},\ }\bibfield  {title} {\enquote {\bibinfo {title} {Mixing and transport by ciliary carpets: a numerical study},}\ }\href {\doibase 10.1017/jfm.2014.36} {\bibfield  {journal} {\bibinfo  {journal} {Journal of Fluid Mechanics}\ }\textbf {\bibinfo {volume} {743}},\ \bibinfo {pages} {124--140} (\bibinfo {year} {2014})}\BibitemShut {NoStop}%
	\bibitem [{\citenamefont {Woodhams}, \citenamefont {Shen},\ and\ \citenamefont {Bayly}(2022)}]{woodhams2022generation}%
	\BibitemOpen
	\bibfield  {author} {\bibinfo {author} {\bibfnamefont {L.~G.}\ \bibnamefont {Woodhams}}, \bibinfo {author} {\bibfnamefont {Y.}~\bibnamefont {Shen}}, \ and\ \bibinfo {author} {\bibfnamefont {P.~V.}\ \bibnamefont {Bayly}},\ }\bibfield  {title} {\enquote {\bibinfo {title} {Generation of ciliary beating by steady dynein activity: the effects of inter-filament coupling in multi-filament models},}\ }\href@noop {} {\bibfield  {journal} {\bibinfo  {journal} {Journal of the Royal Society Interface}\ }\textbf {\bibinfo {volume} {19}} (\bibinfo {year} {2022})}\BibitemShut {NoStop}%
	\bibitem [{\citenamefont {Anand}(2025)}]{anand2025spiral}%
	\BibitemOpen
	\bibfield  {author} {\bibinfo {author} {\bibfnamefont {S.~K.}\ \bibnamefont {Anand}},\ }\bibfield  {title} {\enquote {\bibinfo {title} {Spiral folding of a flexible chain of chiral active particles},}\ }\href@noop {} {\bibfield  {journal} {\bibinfo  {journal} {Journal of Physics: Condensed Matter}\ }\textbf {\bibinfo {volume} {37}},\ \bibinfo {pages} {185101} (\bibinfo {year} {2025})}\BibitemShut {NoStop}%
	\bibitem [{\citenamefont {Anand}\ and\ \citenamefont {Franosch}(2026)}]{anand2026selfalignment}%
	\BibitemOpen
	\bibfield  {author} {\bibinfo {author} {\bibfnamefont {S.~K.}\ \bibnamefont {Anand}}\ and\ \bibinfo {author} {\bibfnamefont {T.}~\bibnamefont {Franosch}},\ }\bibfield  {title} {\enquote {\bibinfo {title} {Self-alignment unwraps the spiraling of a chiral active brownian polymer},}\ }\href {\doibase 10.1063/5.0356190} {\bibfield  {journal} {\bibinfo  {journal} {The Journal of Chemical Physics}\ }\textbf {\bibinfo {volume} {165}},\ \bibinfo {pages} {184903} (\bibinfo {year} {2026})}\BibitemShut {NoStop}%
	\bibitem [{\citenamefont {Jolliffe}(2006)}]{Jolliffe2006}%
	\BibitemOpen
	\bibfield  {author} {\bibinfo {author} {\bibfnamefont {I.}~\bibnamefont {Jolliffe}},\ }\bibfield  {title} {\enquote {\bibinfo {title} {Principal component analysis},}\ }\href {\doibase 10.1002/0470013192.bsa501} {\bibfield  {journal} {\bibinfo  {journal} {Encyclopedia of Statistics in Behavioral Science: Everitt Behavioral}\ ,\ \bibinfo {pages} {1--5}} (\bibinfo {year} {2006})}\BibitemShut {NoStop}%
	\bibitem [{\citenamefont {Werner}\ \emph {et~al.}(2014)\citenamefont {Werner}, \citenamefont {Rink}, \citenamefont {Riedel-Kruse},\ and\ \citenamefont {Friedrich}}]{Werner2014}%
	\BibitemOpen
	\bibfield  {author} {\bibinfo {author} {\bibfnamefont {S.}~\bibnamefont {Werner}}, \bibinfo {author} {\bibfnamefont {J.~C.}\ \bibnamefont {Rink}}, \bibinfo {author} {\bibfnamefont {I.~H.}\ \bibnamefont {Riedel-Kruse}}, \ and\ \bibinfo {author} {\bibfnamefont {B.~M.}\ \bibnamefont {Friedrich}},\ }\bibfield  {title} {\enquote {\bibinfo {title} {Shape mode analysis exposes movement patterns in biology: Flagella and flatworms as case studies},}\ }\href {\doibase 10.1371/journal.pone.0113083} {\bibfield  {journal} {\bibinfo  {journal} {PLOS ONE}\ }\textbf {\bibinfo {volume} {9}},\ \bibinfo {pages} {e113083} (\bibinfo {year} {2014})}\BibitemShut {NoStop}%
	\bibitem [{\citenamefont {Stephens}\ \emph {et~al.}(2008)\citenamefont {Stephens}, \citenamefont {Johnson-Kerner}, \citenamefont {Bialek},\ and\ \citenamefont {Ryu}}]{Stephens2008}%
	\BibitemOpen
	\bibfield  {author} {\bibinfo {author} {\bibfnamefont {G.~J.}\ \bibnamefont {Stephens}}, \bibinfo {author} {\bibfnamefont {B.}~\bibnamefont {Johnson-Kerner}}, \bibinfo {author} {\bibfnamefont {W.}~\bibnamefont {Bialek}}, \ and\ \bibinfo {author} {\bibfnamefont {W.~S.}\ \bibnamefont {Ryu}},\ }\bibfield  {title} {\enquote {\bibinfo {title} {Dimensionality and dynamics in the behavior of c. elegans},}\ }\href {\doibase 10.1371/journal.pcbi.1000028} {\bibfield  {journal} {\bibinfo  {journal} {PLOS Computational Biology}\ }\textbf {\bibinfo {volume} {4}},\ \bibinfo {pages} {e1000028} (\bibinfo {year} {2008})}\BibitemShut {NoStop}%
	\bibitem [{not()}]{note1}%
	\BibitemOpen
	\href@noop {} {}\bibinfo {note} {See Supplemental Material at URL-will-be-inserted-by-publisher.}\BibitemShut {Stop}%
	\bibitem [{\citenamefont {Ito}, \citenamefont {Omori},\ and\ \citenamefont {Ishikawa}(2019)}]{Ito2019}%
	\BibitemOpen
	\bibfield  {author} {\bibinfo {author} {\bibfnamefont {H.}~\bibnamefont {Ito}}, \bibinfo {author} {\bibfnamefont {T.}~\bibnamefont {Omori}}, \ and\ \bibinfo {author} {\bibfnamefont {T.}~\bibnamefont {Ishikawa}},\ }\bibfield  {title} {\enquote {\bibinfo {title} {Swimming mediated by ciliary beating: comparison with a squirmer model},}\ }\href {\doibase 10.1017/jfm.2019.490} {\bibfield  {journal} {\bibinfo  {journal} {Journal of Fluid Mechanics}\ }\textbf {\bibinfo {volume} {874}},\ \bibinfo {pages} {774--796} (\bibinfo {year} {2019})}\BibitemShut {NoStop}%
	\bibitem [{\citenamefont {Cortese}\ and\ \citenamefont {Wan}(2021)}]{cortese2021control}%
	\BibitemOpen
	\bibfield  {author} {\bibinfo {author} {\bibfnamefont {D.}~\bibnamefont {Cortese}}\ and\ \bibinfo {author} {\bibfnamefont {K.~Y.}\ \bibnamefont {Wan}},\ }\bibfield  {title} {\enquote {\bibinfo {title} {Control of helical navigation by three-dimensional flagellar beating},}\ }\href@noop {} {\bibfield  {journal} {\bibinfo  {journal} {Physical Review Letters}\ }\textbf {\bibinfo {volume} {126}},\ \bibinfo {pages} {088003} (\bibinfo {year} {2021})}\BibitemShut {NoStop}%
	\bibitem [{\citenamefont {Guo}\ \emph {et~al.}(2021)\citenamefont {Guo}, \citenamefont {Man}, \citenamefont {Wan},\ and\ \citenamefont {Kanso}}]{guo2021intracellular}%
	\BibitemOpen
	\bibfield  {author} {\bibinfo {author} {\bibfnamefont {H.}~\bibnamefont {Guo}}, \bibinfo {author} {\bibfnamefont {Y.}~\bibnamefont {Man}}, \bibinfo {author} {\bibfnamefont {K.~Y.}\ \bibnamefont {Wan}}, \ and\ \bibinfo {author} {\bibfnamefont {E.}~\bibnamefont {Kanso}},\ }\bibfield  {title} {\enquote {\bibinfo {title} {Intracellular coupling modulates biflagellar synchrony},}\ }\href@noop {} {\bibfield  {journal} {\bibinfo  {journal} {Journal of The Royal Society Interface}\ }\textbf {\bibinfo {volume} {18}},\ \bibinfo {pages} {20200660} (\bibinfo {year} {2021})}\BibitemShut {NoStop}%
	\bibitem [{\citenamefont {Vilfan}\ \emph {et~al.}(2019)\citenamefont {Vilfan}, \citenamefont {Subramani}, \citenamefont {Bodenschatz}, \citenamefont {Golestanian},\ and\ \citenamefont {Guido}}]{vilfan2019flagella}%
	\BibitemOpen
	\bibfield  {author} {\bibinfo {author} {\bibfnamefont {A.}~\bibnamefont {Vilfan}}, \bibinfo {author} {\bibfnamefont {S.}~\bibnamefont {Subramani}}, \bibinfo {author} {\bibfnamefont {E.}~\bibnamefont {Bodenschatz}}, \bibinfo {author} {\bibfnamefont {R.}~\bibnamefont {Golestanian}}, \ and\ \bibinfo {author} {\bibfnamefont {I.}~\bibnamefont {Guido}},\ }\bibfield  {title} {\enquote {\bibinfo {title} {Flagella-like beating of a single microtubule},}\ }\href@noop {} {\bibfield  {journal} {\bibinfo  {journal} {Nano letters}\ }\textbf {\bibinfo {volume} {19}},\ \bibinfo {pages} {3359--3363} (\bibinfo {year} {2019})}\BibitemShut {NoStop}%
	\bibitem [{\citenamefont {Ravichandran}\ \emph {et~al.}(2017)\citenamefont {Ravichandran}, \citenamefont {Vliegenthart}, \citenamefont {Saggiorato}, \citenamefont {Auth},\ and\ \citenamefont {Gompper}}]{ravichandran2017enhanced}%
	\BibitemOpen
	\bibfield  {author} {\bibinfo {author} {\bibfnamefont {A.}~\bibnamefont {Ravichandran}}, \bibinfo {author} {\bibfnamefont {G.~A.}\ \bibnamefont {Vliegenthart}}, \bibinfo {author} {\bibfnamefont {G.}~\bibnamefont {Saggiorato}}, \bibinfo {author} {\bibfnamefont {T.}~\bibnamefont {Auth}}, \ and\ \bibinfo {author} {\bibfnamefont {G.}~\bibnamefont {Gompper}},\ }\bibfield  {title} {\enquote {\bibinfo {title} {Enhanced dynamics of confined cytoskeletal filaments driven by asymmetric motors},}\ }\href@noop {} {\bibfield  {journal} {\bibinfo  {journal} {Biophysical journal}\ }\textbf {\bibinfo {volume} {113}},\ \bibinfo {pages} {1121--1132} (\bibinfo {year} {2017})}\BibitemShut {NoStop}%
	\bibitem [{\citenamefont {Zidovska}, \citenamefont {Weitz},\ and\ \citenamefont {Mitchison}(2013)}]{zidovska2013micron}%
	\BibitemOpen
	\bibfield  {author} {\bibinfo {author} {\bibfnamefont {A.}~\bibnamefont {Zidovska}}, \bibinfo {author} {\bibfnamefont {D.~A.}\ \bibnamefont {Weitz}}, \ and\ \bibinfo {author} {\bibfnamefont {T.~J.}\ \bibnamefont {Mitchison}},\ }\bibfield  {title} {\enquote {\bibinfo {title} {Micron-scale coherence in interphase chromatin dynamics},}\ }\href@noop {} {\bibfield  {journal} {\bibinfo  {journal} {Proceedings of the National Academy of Sciences}\ }\textbf {\bibinfo {volume} {110}},\ \bibinfo {pages} {15555--15560} (\bibinfo {year} {2013})}\BibitemShut {NoStop}%
	\bibitem [{\citenamefont {Wan}\ and\ \citenamefont {Jékely}(2020)}]{Wan2020}%
	\BibitemOpen
	\bibfield  {author} {\bibinfo {author} {\bibfnamefont {K.~Y.}\ \bibnamefont {Wan}}\ and\ \bibinfo {author} {\bibfnamefont {G.}~\bibnamefont {Jékely}},\ }\bibfield  {title} {\enquote {\bibinfo {title} {On the unity and diversity of cilia},}\ }\href {\doibase 10.1098/rstb.2019.0148} {\bibfield  {journal} {\bibinfo  {journal} {Philosophical Transactions of the Royal Society B: Biological Sciences}\ }\textbf {\bibinfo {volume} {375}} (\bibinfo {year} {2020}),\ 10.1098/rstb.2019.0148}\BibitemShut {NoStop}%
	\bibitem [{\citenamefont {Pooley}, \citenamefont {Alexander},\ and\ \citenamefont {Yeomans}(2007)}]{Pooley2007}%
	\BibitemOpen
	\bibfield  {author} {\bibinfo {author} {\bibfnamefont {C.~M.}\ \bibnamefont {Pooley}}, \bibinfo {author} {\bibfnamefont {G.~P.}\ \bibnamefont {Alexander}}, \ and\ \bibinfo {author} {\bibfnamefont {J.~M.}\ \bibnamefont {Yeomans}},\ }\bibfield  {title} {\enquote {\bibinfo {title} {Hydrodynamic interaction between two swimmers at low reynolds number},}\ }\href {\doibase 10.1103/PhysRevLett.99.228103} {\bibfield  {journal} {\bibinfo  {journal} {Physical Review Letters}\ }\textbf {\bibinfo {volume} {99}},\ \bibinfo {pages} {228103} (\bibinfo {year} {2007})}\BibitemShut {NoStop}%
	\bibitem [{\citenamefont {Yang}, \citenamefont {Elgeti},\ and\ \citenamefont {Gompper}(2008)}]{Yang2008}%
	\BibitemOpen
	\bibfield  {author} {\bibinfo {author} {\bibfnamefont {Y.}~\bibnamefont {Yang}}, \bibinfo {author} {\bibfnamefont {J.}~\bibnamefont {Elgeti}}, \ and\ \bibinfo {author} {\bibfnamefont {G.}~\bibnamefont {Gompper}},\ }\bibfield  {title} {\enquote {\bibinfo {title} {Cooperation of sperm in two dimensions: Synchronization, attraction, and aggregation through hydrodynamic interactions},}\ }\href {\doibase 10.1103/PhysRevE.78.061903} {\bibfield  {journal} {\bibinfo  {journal} {Physical Review E - Statistical, Nonlinear, and Soft Matter Physics}\ }\textbf {\bibinfo {volume} {78}},\ \bibinfo {pages} {061903} (\bibinfo {year} {2008})}\BibitemShut {NoStop}%
	\bibitem [{\citenamefont {Brumley}\ \emph {et~al.}(2014)\citenamefont {Brumley}, \citenamefont {Wan}, \citenamefont {Polin},\ and\ \citenamefont {Goldstein}}]{Brumley2014}%
	\BibitemOpen
	\bibfield  {author} {\bibinfo {author} {\bibfnamefont {D.~R.}\ \bibnamefont {Brumley}}, \bibinfo {author} {\bibfnamefont {K.~Y.}\ \bibnamefont {Wan}}, \bibinfo {author} {\bibfnamefont {M.}~\bibnamefont {Polin}}, \ and\ \bibinfo {author} {\bibfnamefont {R.~E.}\ \bibnamefont {Goldstein}},\ }\bibfield  {title} {\enquote {\bibinfo {title} {Flagellar synchronization through direct hydrodynamic interactions},}\ }\href {\doibase 10.7554/eLife.02750.001} {\bibfield  {journal} {\bibinfo  {journal} {eLife}\ }\textbf {\bibinfo {volume} {2014}} (\bibinfo {year} {2014}),\ 10.7554/eLife.02750.001}\BibitemShut {NoStop}%
	\bibitem [{\citenamefont {Rode}, \citenamefont {Elgeti},\ and\ \citenamefont {Gompper}(2021)}]{rode2021multi}%
	\BibitemOpen
	\bibfield  {author} {\bibinfo {author} {\bibfnamefont {S.}~\bibnamefont {Rode}}, \bibinfo {author} {\bibfnamefont {J.}~\bibnamefont {Elgeti}}, \ and\ \bibinfo {author} {\bibfnamefont {G.}~\bibnamefont {Gompper}},\ }\bibfield  {title} {\enquote {\bibinfo {title} {Multi-ciliated microswimmers--metachronal coordination and helical swimming},}\ }\href@noop {} {\bibfield  {journal} {\bibinfo  {journal} {The European Physical Journal E}\ }\textbf {\bibinfo {volume} {44}},\ \bibinfo {pages} {76} (\bibinfo {year} {2021})}\BibitemShut {NoStop}%
\end{thebibliography}
\end{document}